\documentclass[11pt]{article}

\usepackage[a4paper,margin=1in]{geometry}

\usepackage{graphicx}
\usepackage{amsmath,amsfonts,amssymb}
\usepackage{amsthm}
\usepackage{braket}
\usepackage{xcolor}
\usepackage{comment}
\usepackage[hidelinks]{hyperref}
\usepackage{appendix}
\usepackage{tikz}
\usepackage{authblk}
\usepackage{booktabs, tabularx, makecell}

\usetikzlibrary{positioning}

\newtheorem{lemma}{Lemma}
\usepackage{booktabs}
\numberwithin{equation}{section} 
\usepackage{float}

\DeclareMathOperator{\Tr}{Tr}

\title{Statistical Mechanics of Quantum Weight Enumerator Polynomials: Spin Mapping I.}

\author[1,2]{Pierce Wickenden}
\author[1]{Julianna Kelley}
\author[3,4]{Brad Lackey}
\author[1,2]{ChunJun Cao}

\affil[1]{Department of Physics, Virginia Tech, Blacksburg, VA, USA}
\affil[2]{Virginia Tech Center for Quantum Information Science and Engineering, Blacksburg, VA 24061, USA}
\affil[3]{Microsoft Quantum, Redmond, WA 98052, USA}
\affil[4]{Department of Physics, University of Washington, Seattle, WA 98195, USA}
\date{}

\begin{document}

\maketitle

\begin{abstract}
 We show that stabilizer code quantum weight enumerator polynomials can be mapped to classical statistical mechanics partition functions. We provide a general procedure for mapping the Shor-Laflamme, double, and complete weight enumerators based on the tensor enumerator formalism which converts the enumerators to partition functions of classical spin Hamiltonians with local gauge constraints. Using the mapping, enumerators of one dimensional systems can be computed efficiently and analytically using transfer matrix methods. As examples, we show that enumerators of the GHZ state and the Choi-Jamiolkowski dual of iceberg codes can be written as 1d Ising models. The 1d cluster state is mapped to the 1d $\mathbb{Z}_2$ gauge theory where the Wilson line can be identified with Pauli flow in the corresponding tensor network. In two dimensional systems, we determine the precise spin models of the toric/surface code double, Shor-Laflamme, and complete enumerators. The first corresponds to two decoupled 2d Ising models while the last two map to the symmetric eight-vertex models where the 2d Ising models are coupled. Building on the well-known analytic solutions of these spin models, we provide the analytic solution of the toric code double enumerator and its low weight expansion series. We then examine the 2d cluster states and find that their enumerators can be mapped to (coupled) plaquette models with external fields. We provide the low weight series expansion for up to size $20\times 20$ using tensor networks. Finally, we show that coset enumerators of Pauli errors with non-trivial syndromes map to Hamiltonians with disorder, completing the connection with the other well-known  statistical mechanics mappings for quantum error correcting codes \cite{Dennis_2002,Bombin_2012,Chubb_2021}.

\end{abstract}

\newpage 

\tableofcontents

\newpage

\section{Introduction}

 Quantum weight enumerator polynomials are important coding-theoretic objects that encapsulate crucial information about quantum error correcting codes such as their distance, logical error rate, and weight distributions of logical operators \cite{shor1996quantummacwilliamsidentities,rains1996quantumweightenumerators}. Generalizations of these objects also encode the response of a code under general single-qubit i.i.d. error channels, such as coherent and biased noise channels, and are important for producing coding theoretic bounds, optimal decoders, and code capacity thresholds \cite{cao2024quantumlegoexpansionpack}. Therefore, the derivation of these objects is important for code characterization, and can be especially powerful in the low noise regime where the analytical expression of logical error rate can help sidestep the expensive sampling cost \cite{Beverland:2025fow,Bravyi_2013}. Shor-Laflamme enumerators \cite{shor1996quantummacwilliamsidentities}, also known as sector lengths \cite{Miller_2023,Vallee:2026ywo}, and their higher genus extensions \cite{cao2024quantumlegoexpansionpack} have also been shown to characterize entanglement structure and non-stabilizerness, or magic, of quantum states.

Obtaining the enumerators is generally difficult for large codes where it is shown to be at least \#P complete \cite{cao2024quantumlegoexpansionpack}. Nevertheless, for states and codes with structure, it is possible to compute them much more efficiently, occasionally with closed form expressions of graph states with particular structures. Works such as  \cite{Miller_2023,Vallee:2026ywo} approach this problem combinatorially, where sector lengths of GHZ states, Dicke states, absolutely maximally entangled states, and certain graph states have been obtained. In particular, \cite{Vallee:2026ywo} uses transfer matrices plus analytic combinatorics to examine graph states with recursively defined structures. Recently, an alternative method based on tensor networks was also proposed, capable of extending the computation numerically to topological codes and holographic codes of hundreds of qubits \cite{cao2024quantumlegoexpansionpack}. Although the tensor network method applies generally, its computational complexity can grow rapidly when the network is difficult to contract, which is generically subexponential for systems beyond one spatial dimension and hence limiting the size to at most a few hundred in explicit computations and possibly worse for more general qLDPC codes \cite{cao2024quantumlegoexpansionpack,pato2026hyperoptimizedquantumlegocontraction}.

However, some of these tensor networks, especially ones with translational symmetries, may in fact be contracted analytically and expressed as partition functions of statistical mechanics models. This allows one to obtain either closed form solutions for the enumerator polynomials or more convenient forms where more efficient sampling techniques apply, providing a powerful alternative for extracting weight enumerators.

The idea of mapping quantum codes and error probabilities to stat mech partition functions is not new; it was introduced first by \cite{Dennis_2002} and later generalized by \cite{Bombin_2012,Chubb_2021}. There, the models and phase diagrams are used to analyze code capacity thresholds where the models are averaged over different coupling strengths that correspond to the coset enumerators of different syndromes in a code. Hints of these formal connections have also long been realized in classical coding theory literature \cite{greene1976weight,Fortuin:1971dw,Welsh_1993,welsh2000,sokal2005multivariate} where the enumerators can be connected to the partition functions of Ising and Potts models often re-expressed in terms of Tutte polynomials. However, these connections are often implicit. Moreover, the connection between quantum weight enumerators and statistical mechanics has not been made formally to the best of our knowledge.  

More broadly, developing more robust connections between statistical mechanics and (quantum) codes may also expose properties that are otherwise opaque in the conventional coding-theoretic perspective while permitting mature machineries developed for codes to be used for the study of statistical mechanics. Therefore, we aim to solidify the connections between weight enumerators,  statistical mechanics, and how they relate to familiar physical concepts such as dualities (part II) and conformal field theory (part III) in a series of works. 

In part I of this work, we introduce a statistical mechanics mapping that converts enumerator tensor networks of stabilizer codes to classical spin partition functions. The contraction of the enumerator tensor network is expressed as summing over the different states in a classical Hamiltonian with local constraints. For codes and states with translational symmetries, these Hamiltonians are often well-structured. This allows us to obtain analytical solutions of weight enumerator polynomials when the spin system is soluble. In contrast with the conventional statistical mechanics mappings \cite{Dennis_2002,Bombin_2012,Chubb_2021}, a weight enumerator captures the set of errors with the same syndrome, hence their corresponding spin Hamiltonians are disorder-free, making some of them soluble. 

We provide an exact analytical solution for the toric code double enumerator by mapping it to a product of 2d Ising partition functions. An eight-vertex model is obtained for its complete and Shor-Laflamme enumerators. Though the model's behavior in the thermodynamic limit is known, we are not able to derive its exact solution at arbitrary but finite $N$. A similar 2d Ising model with external field on the boundary is required to describe the enumerator of the surface code. Because external fields are only present on the boundary, its double enumerators can be converted to a planar Ising model where efficient simulation is possible \cite{efficentexactplanarising} and has been demonstrated by \cite{malsagov2017analyticalexpressionsfinitesize2d} for up to a million spins. These results extend the previous-best enumerator solutions of the toric code obtained using tensor network methods which are in the low hundreds in terms of qubit count.

Turning to the enumerator, or sector length, of states, we recover the known GHZ state enumerator as a pedagogical example by mapping it to a 1d Ising model partition function, which can then be solved by the transfer matrix method. We also obtain its complete enumerator in the same way. Similar techniques are also applicable to codes whose tensor network descriptions are Matrix-Product-State-like (MPS), where the closed form expressions of enumerators can be efficiently obtained through transfer matrix multiplications. This resembles the result by \cite{Vallee:2026ywo}, though they have approached it from a different perspective. As a proof of principle, we also derive the 1d cluster state and gauge-fixed iceberg code enumerators, where the former is mappable to a classical $\mathbb{Z}_2$ gauge theory in 1 dimension. 

For the 2d cluster state, we show that its sector length distribution is given by a coupled plaquette model. We also derive the statistical mechanics models for double and complete enumerators in some of these systems, which are of interest for biased noise analysis. For all 2d systems which we could not solve analytically at arbitrary size, we provide some results computed with enumerator tensor networks or with Wang-Landau sampling \cite{Wang_2001} at a fixed size.

\begin{table}[t]
\centering
\small
\begin{tabular}{@{}llll@{}}
\toprule
\textbf{State/Code} & \textbf{Enum.} & \textbf{Spin Model} & \textbf{Solvability} \\
\midrule
$n$-Qubit GHZ State
& D     & 1d Ising model ($Z$ weights) &  Analytical \\
 & SL, C & Local spin interaction chain &  Analytical \\
\addlinespace
1d Cluster State     & SL, C & Classical $\mathbb{Z}_2$ gauge theory &  Analytical \\
\addlinespace
 Toric Code       & D     & 2d Ising model &  Analytical  \\
                 & SL, C & Symmetric 8-vertex model & TN/Sampling \\
\addlinespace
Rotated Surface Code       & D     & 2d Ising model with boundary field &  Polynomial time \\
                 & SL, C & Symmetric 8-vertex model & TN/Sampling  \\
\addlinespace
2d Cluster State      & D, SL     & Coupled plaquette model  &  TN/Sampling \\
\bottomrule
\end{tabular}
\caption{Mappings for Shor-Laflamme (SL), complete (C) and double (D) enumerators. The $n$-qubit GHZ and 1d cluster states are evaluated with transfer matrices for SL, C, and D. The toric code D is computed by the 2d Ising low temperature expansion \cite{beale} and rotated surface code D is exactly solvable in polynomial time~\cite{efficentexactplanarising} at fixed temperature. For the toric/surface SL, C and 2d cluster state SL, tensor network contractions \cite{cao2024quantumlegoexpansionpack} or statistical mechanics sampling based techniques \cite{Wang_2001} can be performed to compute enumerators.}  

\label{tab:enumerators}
\end{table}

The remainder of this paper is organized as follows. In Section \ref{sec2}, we review background on quantum lego (QL) \cite{cao2022quantumlego} and quantum weight enumerator polynomials \cite{rains1996quantumweightenumerators}, which can be constructed via a tensor-network-based approach \cite{cao2024quantumlegoexpansionpack, cao2023quantumweightenumeratorstensor}. In Section \ref{sec3}, we introduce the statistical mechanics mapping, beginning with simple illustrative examples before proceeding to a general construction. In Sections \ref{sec4} and \ref{section:topcodes}, we apply these techniques directly to 1d and 2d tensor networks, respectively. In Section \ref{sec6}, we show that coset enumerators provide the connection to the well-known disordered statistical mechanics models for quantum error correcting codes \cite{Dennis_2002,Bombin_2012,Chubb_2021}. We then conclude and look ahead to the subsequent parts II and III in this series in Section \ref{sec7}.

\section{Preliminaries}
\label{sec2}
 We begin by reviewing weight enumerator polynomials and the QL enumerator formalism. 

\subsection{Scalar Enumerators}

The single-qubit Pauli group acting on the Hilbert space $ \mathcal{H}_2 \cong \mathbb{C}^2 $ is defined as
\begin{equation}
    \mathcal{P}^1 = \{i^kX^{a_1} Z^{a_2} \vert \text{ } k \in \mathbb{Z}/4\mathbb{Z},\text{ } \vec{a}=(a_1, a_2) \in \mathbb{Z}_2 \times \mathbb{Z}_2 \}.
    \label{eq: pauligp}
\end{equation}
Throughout this paper, we work modulo phases which we denote by the quotient, $\mathcal{P}$:
\begin{equation}
    \mathcal{P}=\mathcal{P}^1/\{ \pm 1, \pm i\}, \label{eq:pauligpmodphases}
\end{equation}
where, acting on basis states $\ket{j}$ where $j \in \{0,1\}$, the group is generated by
\begin{equation}
    Z\ket{j} = (-1)^j\ket{j} \text{ and } X\ket{j} = \ket{(j+1) \bmod 2}
    \label{eq:pauligens}
\end{equation}
with $XZ = -ZX$.  Tensoring such single qubit Paulis gives an error
basis on $\mathcal{H}^{\otimes n}$:
\begin{equation}
    \mathcal{P}^n = \{P_1 \otimes \cdots \otimes P_n : P_j \in \mathcal{P}\},
    \label{eq:paulibasis}
\end{equation}
where the (Hamming) weight of $P = P_1 \otimes \cdots \otimes P_n$ is the number of non-identity factors,
\begin{equation}
    \operatorname{wt}(P) = |\{r : P_r \neq I\}|.
    \label{eq:slwts}
\end{equation}
Writing $\mathcal{P}^n[d]$ as the set of weight-$d$ Pauli operators, the Shor-Laflamme (SL) weight enumerator polynomials can be defined for an $[[n,k]]$ quantum error correcting stabilizer code \cite{gottesman1997stabilizercodesquantumerror} as
\begin{align}
A(V_1, V_2; z) &=  \frac{1}{2^{2k}} \sum_{P \in \mathcal{P}^n[d]} \operatorname{Tr}(P V_{1}) \operatorname{Tr}(P V_{2}) \, z^{\operatorname{wt}(P)}, \label{eq:A-SL} \\
B(V_1, V_2; z) &= \frac{1}{2^{k}} \sum_{P \in \mathcal{P}^n[d]}  \operatorname{Tr}(P V_{1} P V_{2}) \, z^{\operatorname{wt}(P)}, \label{eq:B-SL}
\end{align}
for a pair of Hermitian operators, $V_1$ and $ V_2$. In this work, we specialize to $V_1 = V_2 = \Pi_{\mathcal{C}}$ which is the projector onto the aforementioned stabilizer code,
\begin{align}
\Pi_{\mathcal{C}} = \frac{1}{2^{n-k}} \sum_{S \in \mathcal{S}} S,
\label{eq:stabcodeprojector}
\end{align}
where $\mathcal{S} = \langle S_1, \dots, S_{n-k} \rangle$ is the stabilizer group. In this case, the coefficients $A_d$ and $B_d$ count stabilizer and normalizer elements of weight $d$, respectively, simplifying to the following: 
\begin{align}
A(z) &=\sum_{d=0}^n A_d z^d, \label{eq:Az-SL} \\
B(z) &=\sum_{d=0}^n B_d z^d. \label{eq:Bz-SL}
\end{align}
The weight enumerator polynomials are normalized if the following condition is satisfied:
\begin{equation}
    A_0=B_0=1, \label{eq:wtenumnorm}
\end{equation}
which is to say the weight distributions are tracked exactly, rather than up to some global multiplicative constant. Note, it is often convenient to work with the homogeneous form
\begin{align}
A(w,z) = w^n A(z/w) = \sum_{d=0}^n A_d \, w^{n-d} z^d,
\label{eq:AhomogSL}
\end{align}
and similarly for $B(w,z)$. 

A finer characterization of errors is provided by the complete weight enumerator, which distinguishes Pauli types. In the general form, these are defined:
\begin{align}
A(x,y,z) &= \sum_{d_x,d_y,d_z} A_{d_x,d_y,d_z}(V_1,V_2)\, x^{d_x} y^{d_y} z^{d_z}, \label{eq:A-Complete} \\
B(x,y,z) &= \sum_{d_x,d_y,d_z} B_{d_x,d_y,d_z}(V_1,V_2)\, x^{d_x} y^{d_y} z^{d_z}, \label{eq:B-Complete}
\end{align}
where
\begin{align}
A_{d_x,d_y,d_z}(V_1,V_2) &= \sum_{P \in \mathcal{P}[d_x,d_y,d_z]} \operatorname{Tr}(P V_1)\operatorname{Tr}(P V_2), \label{eq:Ad-Complete} \\
B_{d_x,d_y,d_z}(V_1,V_2) &= \sum_{P \in \mathcal{P}[d_x,d_y,d_z]} \operatorname{Tr}(P V_1 P V_2) \label{eq:B-Complete}.
\end{align}
For $Q \in  \mathcal{P}$, $d_Q=wt_Q(P)$ counts the Pauli-Q weight of $P$ for complete enumerators where
\begin{equation}
    \operatorname{wt}_Q(P) = |\{q : P_q = Q\}|.
    \label{eq:completewts}
\end{equation}
Therefore, $\mathcal{P}[d_x,d_y,d_z]$ denotes errors with $d_x$ $X$-components, $d_y$ $Y$-components, and $d_z$ $Z$-components. The homogeneous version is again analogous to before and is provided by 
\begin{align}
A(x,y,z,w) = \sum_{d_x,d_y,d_z} A_{d_x,d_y,d_z} \, x^{d_x} y^{d_y} z^{d_z} w^{n-d_x-d_y-d_z} \label{eq:Ahomogcomplete},
\end{align}
and similarly for $B$; note, the SL weight enumerator is recovered by $A(z) = A(z,z,z)$.

Another refinement is the double weight enumerator which can be used when bit-flip and phase-flip errors occur independently; this is particularly useful for CSS codes. In general, 
\begin{align}
A(x,z) &= \sum_{d_x,d_z} A_{d_x,d_z}(V_1,V_2)\, x^{d_x} z^{d_z} \label{eq:Adouble}, \\
B(x,z) &= \sum_{d_x,d_z} B_{d_x,d_z}(V_1,V_2)\, x^{d_x} z^{d_z} \label{eq:Bdouble},
\end{align}
where
\begin{align}
A_{d_x,d_z}(V_1,V_2) &= \sum_{P \in \mathcal{P}[d_x,d_z]} \operatorname{Tr}(P V_1)\operatorname{Tr}(P V_2) \label{eq:Addouble}, \\
B_{d_x,d_z}(V_1,V_2) &= \sum_{P \in \mathcal{P}[d_x,d_z]} \operatorname{Tr}(P V_1 P V_2) \label{eq:Bddouble}.
\end{align}
In this case, $d_x,d_z = wt_{x,z}(P)$ counts the $X$ and $Z$ weights where
\begin{align}
    \text{wt}_X(P) &= |\{j : P_j=X^a Z^{a'}  \text{ where } a\neq 0 \}|, \label{eq:xdoublewts} \\
    \text{wt}_Z(P) &= |\{j : P_j=X^a Z^{a'} \text{ where } a' \neq 0 \}| \label{eq:zdoublewts},
\end{align}
and hence $\mathcal{P}[d_x,d_z]$ denotes errors with $X$-weight $d_x$ and $Z$-weight $d_z$, with $Y$ contributing to both; again, the homogeneous form is
\begin{align}
A(x,y,z,w) = \sum_{d_x,d_z} A_{d_x,d_z} \, w^{n-d_z} x^{d_x} y^{n-d_x} z^{d_z}, 
\label{eq:Ahomogdouble}
\end{align}
and similarly for $B$. It is worth emphasizing again that when $V_1 = V_2 = \Pi_{\mathcal{C}}$ are given by the projection onto a stabilizer code subspace, the $A$ and $B$ coefficients count stabilizer and normalizer elements, respectively. 

Notably, the $A$ and $B$ type scalar and tensor enumerators are generally dual to each other via the MacWilliams identities \cite{shor1996quantummacwilliamsidentities,cao2023quantumweightenumeratorstensor}; we will explore these dualities in depth in part II of the series.

\subsection{Quantum Lego and Tensor Enumerators}
A brute force computation of the quantum weight enumerator polynomial  is \#P complete. However, if a code has useful structure, then one can sometimes achieve significant speedup by breaking up the projection operator, $\Pi_{\mathcal C}$, as observed in the definitions of our weight enumerator polynomials into smaller projectors, solving the easier subproblems individually at lower cost, then putting them back together. This is achieved by the quantum lego formalism \cite{cao2022quantumlego}, wherein complex codes can be constructed from smaller tensor building blocks that correspond to small quantum codes. Each such small component code has a weight enumerator which one hopes to glue together to reproduce the weight enumerator polynomials of large codes. See \cite{cao2024quantumlegoexpansionpack,pato2026hyperoptimizedquantumlegocontraction} for details.

The relevant enumerators of the smaller codes we will glue together are called tensor enumerators. These are objects whose components are polynomials that capture the more spatially resolved weight distribution of a code. To understand them, it is instructive to first consider an example built from the GHZ state \cite{greenberger2007goingbellstheorem}: 
\begin{equation}
    \ket{\text{GHZ}} = \frac{1}{\sqrt{2}} \left( \ket{000} + \ket{111} \right). \label{eq:ghzstate}
\end{equation}
To compute the tensor enumerator, $M$, for the GHZ state we recall its stabilizer group \( \mathcal{S}\subset \mathcal{P}^3 \), an abelian subgroup of the Pauli group on three qubits, which contains the group elements:
\begin{align}
    \mathcal{S} &=\{ III,\ XXX,\ ZZI,\ IZZ,\ -YYX,\ -XYY,\ ZIZ,\ -YXY \} \label{eq:ghzstabs}.
\end{align}

\begin{figure}[h]
    \centering
    \includegraphics[width=0.3\textwidth]{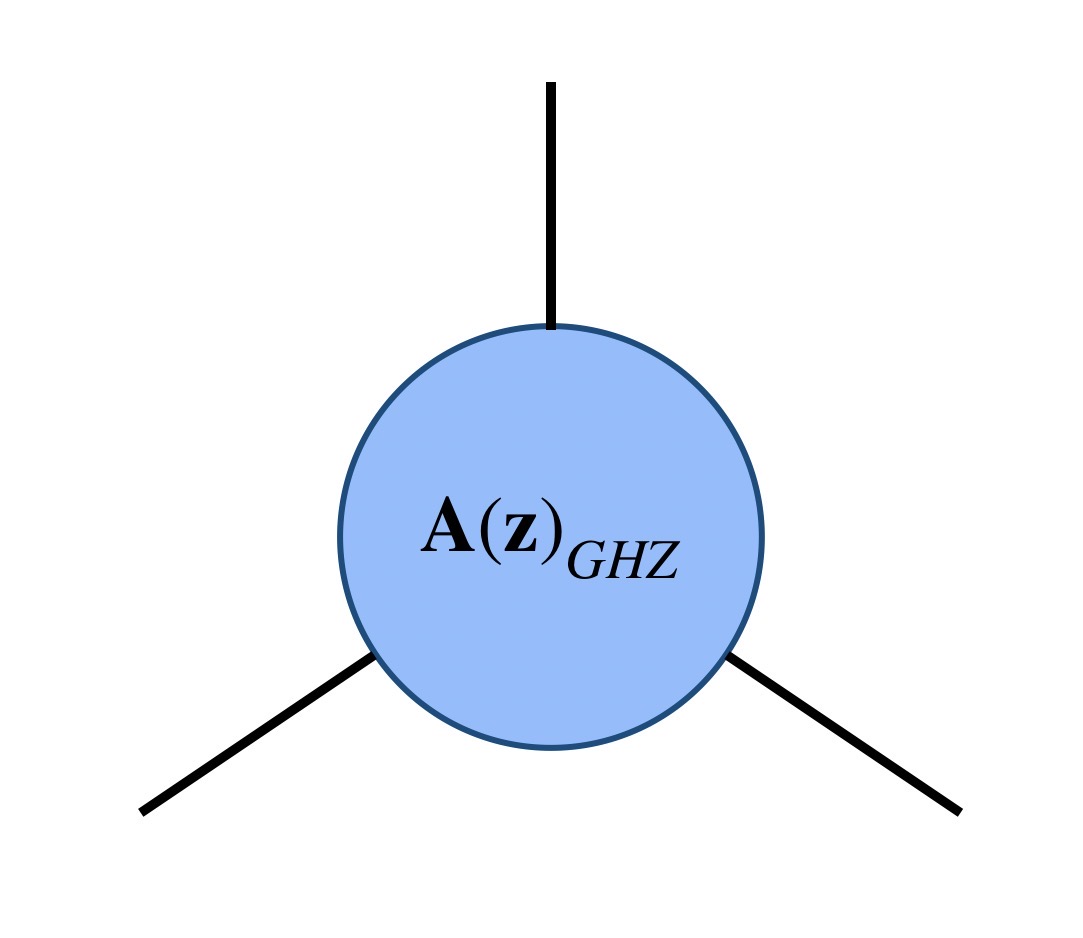}
    \caption{Rank three $A(z)$ tensor enumerator for the GHZ state.}
    \label{fig:ghzA}
\end{figure}

We can represent the stabilizer distribution of $\mathcal{S}$ as a tensor with up to three dangling legs (or tensor indices) labeled by the elements in a set $J$. For instance, if $J=\{1,2,3\}$, a rank-3 tensor enumerator $A^{j_{1}, j_{2}, j_{3}}(z)=A_{d}^{j_{1}, j_{2}, j_{3}}z^d$ of the GHZ state can be represented by a node with 3 legs where each leg corresponds to the position of a physical qubit in the state (Figure \ref{fig:ghzA}). Here we use the Einstein summation convention where repeated indices are summed. The indices $j_i=0,1,2,3$ represent the Pauli operators $I, X, Y, Z$ respectively that have support on the $i$-th qubit. Therefore, we see that defining the tensor
\begin{equation}
    A^{000}_0=A^{033}_0= A^{111}_0= A^{122}_0= A^{212}_0= A^{221}_0= A^{330}_0=A^{303}_0=1 \label{eq:AGHZrank3comp}
\end{equation}
and $0$ otherwise is equivalent to listing the stabilizer elements. Here, we use an index $d=wt(P_{J^c})=0,1$ to capture the Hamming weight of the stabilizer operator when restricted to $J^c$. Since $J^c=\emptyset$, we set $d=0$ throughout.
This is nothing but a mapping of the stabilizer elements onto tensor elements where the support and type of the stabilizers are now given by the tensor indices and the value of each coefficient a degree zero polynomial.

Very often, we don't need information this refined. For instance, if we want to keep track of the type and support of the stabilizer elements on the first two qubits, but only the weight information on the third, then one can perform a ``modified trace'' operation that contracts the 3rd open leg resulting in a rank two tensor with $J=\{1,2\}$ whose components $A(z)^{j_{1}, j_{2}}=A_{d}^{j_{1}, j_{2}}z^d$ where the coefficients $A_{d}^{j_{1}, j_{2}}$ are
\begin{equation}
    A_{0}^{00}=1,A_{1}^{03}=1, A_{1}^{11}=1, A_{1}^{12}=1, A_{1}^{21}=1, A_{1}^{22}=1, A_{0}^{33}=1, A_{1}^{30}=1, \label{eq:AGHZrank3comp}
\end{equation}
and $0$ otherwise. Here $d=wt(P_{J^c})=0,1$ is no longer trivial as it is capturing the Hamming weight of the stabilizer support on $J^c=\{3\}$. Then the tensor enumerator is nothing but a matrix that can be expressed as follows:
\begin{equation}
\mathbf{A}(z)=A^{j_{1}, j_{2}}(z) =
\begin{pmatrix}
1 & 0 & 0 & z \\
0 & z & z & 0 \\
0 & z & z & 0 \\
z & 0 & 0 & 1 
\end{pmatrix}.
\label{eqn:GHZrank2tensor}
\end{equation}

Next, if we further trace away the 2nd qubit and only track the support and type of qubit 1, but Hamming weight for the rest, then we have $J=\{1\}$ and obtain a rank one tensor $A^{j_1}(z) = A^{j_1}_d z^d$ whose components are 
\begin{equation}
    A_{0}^{0}=1, A_{2}^{0}=1, A_{2}^{1}=2, A_{2}^{2}=2, A_{1}^{3}=2, \label{eq:AGHZrank3comp}
\end{equation}
or more simply expressed as a vector:
\begin{equation}
    \mathbf{A}(z)=(1+z^2, 2z^2, 2z^2,2z)=A^{j_1}(z), \label{eq:GHZrank1tensor}
\end{equation}
making the polynomial coefficient view explicit. The first component $1+z^2$ of this rank-one tensor enumerator (also known as a vector enumerator) is then a weight distribution of the subset of stabilizer elements that act as $I$ on the first qubit. The polynomial then states that there are two such stabilizers. The term $1$ means that there is one element that has weight $0$ on qubits 2 and 3, and $z^2$ means that the other element has weight two acting on qubits 2 and 3.

Lastly, taking $J=\emptyset $, the empty set, we then simply recover a scalar which is the weight enumerator polynomial of the GHZ state:
\begin{equation}
    A(z)=1+3z^2+4z^3 \label{eq:GHZscalarSLenum}.
\end{equation}
If we instead considered the complete enumerator, this polynomial would take the form:
\begin{equation}
    A(x,y,z)=1+3z^2+3xy^2+x^3, \label{eq:GHZscalarcompenum}
\end{equation}
and the double enumerator:
\begin{equation}
    A(x,z)=1+x^3+3z^2+3x^3z^2. \label{eq:GHZscalardouble}
\end{equation}
With these examples worked out, we now provide the general definitions for tensor enumerators.

Beginning with a rank one tensor (vector) enumerator, it takes the following form:
\begin{equation}
     \mathbf{A}(z)=\sum_{d=0}^n \sum_{j=0}^{3} A^j_{d} (z)\mathbf{\hat e}_{j}
     \label{eq:generakrank1tensorenum}
\end{equation}
and similarly for $\mathbf{B}(z)$, where $\{\hat{\mathbf{e}}_j\}$ is taken to be some vector basis. Importantly, $A_{d}^j$ $(B_{d}^j)$ corresponds to the number of stabilizer (normalizer) elements whose Pauli substring has weight $d$ on all $n-1$ qubits except the one that is labeled by the open index $j$, where $j=0,1,2,3$ corresponds to $I,X,Y,Z$. To extend this to a higher rank tensor, say of rank $m$, we will simply leave $m$ legs open resulting in the expression:
\begin{equation}
    \mathbf{A}(z)=\sum_{d=0}^n  \sum_{j_1,\dots j_m=0}^3 A_{d}^{j_{1},...,j_{m}} (z)\mathbf{\hat e}_{j_{1}}\otimes...\otimes \mathbf{\hat e}_{j_{m}} \label{eq:generaltensorenum},
\end{equation}
where $J=\{1,...,m\}$ denotes the set of open legs; this again extends in the same manner for $\mathbf{B}(z)$. As we have already mentioned, the same argument applies for complete and double enumerators  but with refined weight functions. Explicitly, we will have 

\begin{align}
    A^{(J)}(z) = A^{(J)}_dz^d \rightarrow 
    \begin{cases}
         A^{(J)}_{d_xd_yd_z} x^{d_{x}}y^{d_{y}}z^{d_{z}}\quad &\mathrm{complete~enumerator}\\
          A^{(J)}_{d_x d_z} x^{d_{x}}z^{d_{z}}\quad &\mathrm{double~enumerator}
    \end{cases} \label{eq:double/completegen}
\end{align}
where $d_Q=wt_Q(P)$ counts the Pauli-Q weight of $P$ for complete enumerators and $d_x,d_z = wt_{x,z}(P)$ counts the $X$ and $Z$ weights. In both cases, ${J}$ is the set of open legs, as described above.

In terms of the more general formulation of tensor enumerators where we have not yet restricted to $V_1 = V_2 = \Pi_{\mathcal{C}}$, we include the general definitions for completeness \cite{cao2023quantumweightenumeratorstensor}: 
\begin{align}
A_d^{(J)}(E,\bar{E};V_1,V_2)
&=
\sum_{F \in \mathcal{E}^{n-m}[d]}
\operatorname{Tr}\!\left((E \otimes_J F) V_1\right)
\operatorname{Tr}\!\left((\bar{E}^\dagger \otimes_J F^\dagger) V_2\right), \label{eq:generalAtensorcomp}\\
B_d^{(J)}(E,\bar{E};V_1,V_2)
&=
\sum_{F \in \mathcal{E}^{n-m}[d]}
\operatorname{Tr}\!\left((E \otimes_J F) V_1 (\bar{E}^\dagger \otimes_J F^\dagger) V_2\right) \label{eq:generalBtensorcomp}.
\end{align}
The set $J = \{1,\ldots,m\}$ denotes the set of $m$ qubits/locations and $\otimes_J$ denotes the tensor product of a length-$m$ Pauli string $E$ interlaced with a Pauli string $F$ of length $n-m$ at the positions specified by $J$. The set $\mathcal{E}^{n-m}[d]$ denotes Pauli operators $F$ on $n-m$ sites with weight $d$. If $V_1=V_2=\Pi_{\mathcal{C}}$ for a Pauli stabilizer code of distance $d \geq 2$, it is sufficient to study the reduced tensor enumerators by setting $E = \bar{E}$ and $V_1 = V_2 = \Pi_{\mathcal{C}}$ \cite{cao2023quantumweightenumeratorstensor}, arriving at the coefficients
\begin{align}
A_d^{(J)}(E;\Pi) \;\to\; A_d^{j_1 \cdots j_m},
\qquad
B_d^{(J)}(E;\Pi) \;\to\; B_d^{j_1 \cdots j_m},
\end{align}
which we used for the GHZ state example.

Now that we understand the tensor enumerators, we can view each of them as a lego piece in order to build the enumerator for the entire tensor network. As such, it is important we understand how we trace together these tensors; this follows from the theorem that states tensor components of these enumerators transform under the trace as follows:
\begin{equation}
    A^{j_{l+1},...,j_{i}, r_{l+1},...,r_{k}}(z)=\sum_{j_{1}, j_{2},...,j_{l} } A^{j_{1},j_{2},...,j_{l},j_{l+1},...,j_{i}}(z)A^{j_{1},j_{2},...,j_{l},r_{l+1},...,r_{k}}(z) \label{eq:tensorenumtrace},
\end{equation}
and an analogous expression for the $B$ polynomial up to normalization. Hence, just as we can use QL to construct codes using tensor network contractions, we can do the same with tensor enumerators allowing us to compute weight enumerator polynomials for large codes; numerically, these computations can be performed using an interactive tool: ``PlanqTN" \cite{pato2026hyperoptimizedquantumlegocontraction}, which is a web-based application that utilizes QL tensor network contractions to compute weight enumerator polynomials in a flexible and highly intuitive manner.

\begin{figure}[H]
    \centering
    \includegraphics[width=0.8\textwidth]{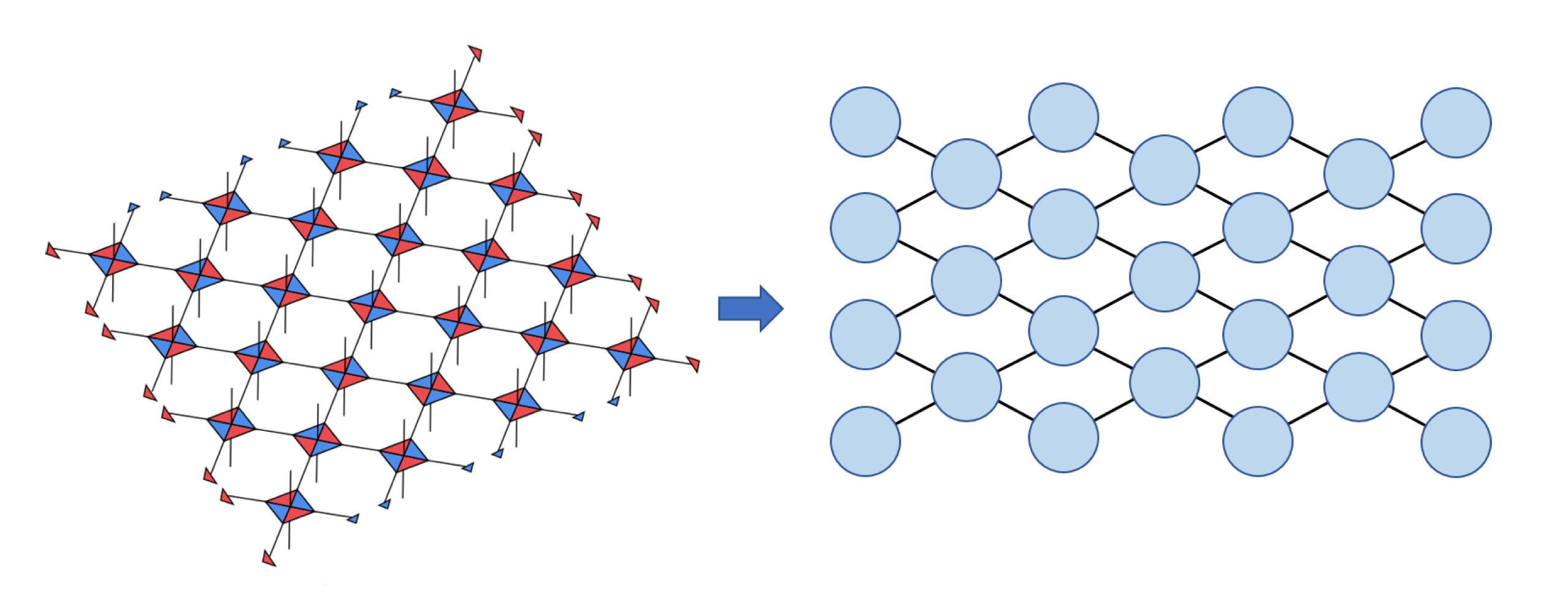}
    \caption{Surface code QL construction (left) built from the $[[5,1,2]]$ tensor, $\ket{0}$, and $\ket{+}$ states (red and blue triangles)  and the corresponding tensor weight enumerator polynomial (right).}
    \label{surfacecodewep}
\end{figure}

For example, on the left side of Figure \ref{surfacecodewep} we have the surface code QL construction built out of $[[5,1,2]]$ CSS codes (bicolor tensors with 6 legs) along with $\ket{0}$ and $\ket{+}$ states (red and blue triangles) whereas on the right, we have the corresponding weight enumerator polynomial contraction as explained in \cite{cao2024quantumlegoexpansionpack} producing $A(z)$ of the same surface code. Notice that the physical or logical legs on the left diagram (pointing up or down) are absent on the right diagram as they are folded into the degree information of the polynomials or are eliminated by selecting the trivial logical coset. A similar procedure follows for $B(z)$ but the dual $B$-type tensors are used for contraction. This procedure is general and forms the basis from which our statistical mechanics mapping will be derived. More specifically, as we will show, each tensor will correspond to a term in our spin model Hamiltonian which will be constrained by its neighboring tensor enumerators. 

More generally, any Pauli stabilizer code can be broken into smaller building blocks of 2-qubit repetition codes and single qubit stabilizer codes in the quantum lego construction \cite{cao2022quantumlego, growingsparsequantumcodes}. Therefore, any stabilizer code can always be written as a tensor network with degree no more than 3 in the QL representation and its weight enumerator can also be written as a tensor network with the same graph topology. 

\section{Statistical Mechanics Mapping}
\label{sec3}
Now we would like to convert the tensor network of weight enumerators into a spin partition function. It is easy to motivate such a statistical mechanics mapping since each tensor index  to be contracted, i.e., an edge of the network, can be seen as a classical spin degree of freedom and each tensor (node) as a local constraint for the spins living on the edges incident to it. 

The resulting enumerator polynomial produced from summing over all the indices is then similar to a spin partition function that sums over all spin configurations. The coefficients $A_d$ and $B_d$ of the polynomial play the role of the density of states with $z^d$ playing the role of the Boltzmann factor. We will find that this partition function is similar to that of \cite{Chubb_2021} but at a fixed (trivial) syndrome except it is simpler as one need not consider disorder in the spin system.

\subsection{Motivating Example}
It is helpful to understand this correspondence through a simple example by first computing the weight enumerator of a GHZ state. Its enumerator is well-known and can be obtained from simple combinatorics; however, here we will use the QL-tensor enumerator approach to first convert it into a 1d Ising model partition function and then evaluate it. 

\subsubsection{Shor-Laflamme Enumerator}
\begin{figure}[h]
    \centering
    \includegraphics[width=0.95\textwidth]{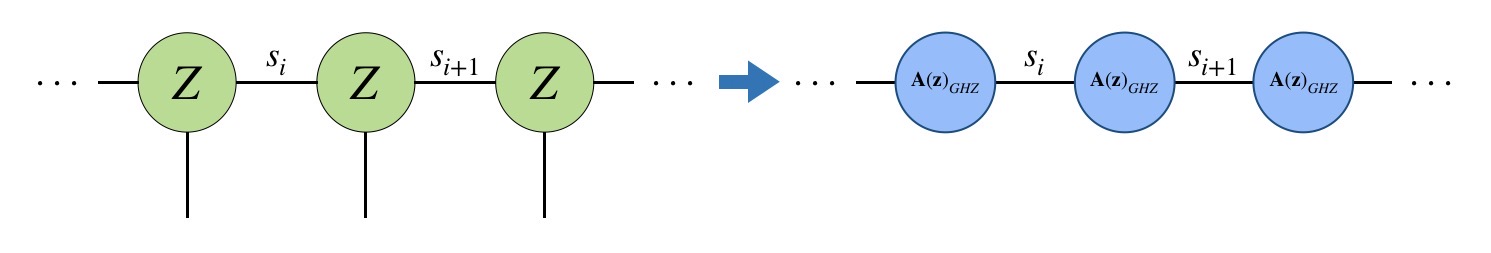}
    \caption{ Contraction of tensor enumerators for the GHZ state (right) derived from the green $Z$ spiders (left) to form the $N$-qubit GHZ state. Spins live on traced legs which are labeled $(s_{i}, s_{i+1})$, denoting the rows and columns of the rank two tensor. }
    \label{fig:ghzmps}
\end{figure}

First recall that an $N$ qubit GHZ state can be built by fusing the tensor of 3-qubit GHZ states together into a tensor network. In the ZX calculus language, we simply glue together $N$ degree-3 $Z$ spiders into a circle (Figure \ref{fig:ghzmps}) where each dangling leg represents a physical qubit.

In the same way, we can obtain its weight enumerator by contracting $N$ rank-2 tensor enumerators of the 3-qubit GHZ states (\ref{eqn:GHZrank2tensor}). 
Without loss of generality, we take legs one and three to be open resulting in the SL tensor enumerator in the basis labeled by $\{I,Z,X,Y\}$. We notice that the resulting tensor enumerator $M$ takes a block diagonal form with this labeling:

\begin{equation}
M(z)=A^{j_1 j_2}(z)=\begin{pmatrix}
1 & z \\
z & 1 
\end{pmatrix}
\oplus
\begin{pmatrix}
z & z \\
z & z
\end{pmatrix} = M_1\oplus M_2.
\label{eq:GHZtensordecomp}
\end{equation}
The first block captures the stabilizers with trivial $X$-weight on the open legs while the second block captures the stabilizers that have non-trivial $X$-weight on the open legs. The contraction of this tensor in Figure~\ref{fig:ghzmps} is a matrix product state (MPS) with polynomial tensor coefficients, and the tensor enumerator contraction is then simply reduced to 
\begin{equation}
    A(z)=\Tr[M(z)^N] = \Tr[M_1^N]+\Tr[M_2^N].
    \label{eqn:ghzAz}
\end{equation}

Since the tensor enumerator block decomposes, we can split the above into two independent problems each corresponding to the multiplication and trace of $2\times2$ matrices $M_1$ and $M_2$. It is instructive to focus on the first term of (\ref{eqn:ghzAz}) by recognizing that these can be thought of as the transfer matrix construction of a 1d Ising partition function. Assigning spins $s_{i}$ and $s_{i+1} = \pm 1$ to the traced legs one and three where $s_i$ labels the row and $s_{i+1}$ labels the column,
we observe that the matrix elements of $M_{1}$ can be parameterized in terms of the row and column spins, $s_{i}$ and $s_{i+1}.$ Hence, the element-wise mapping becomes 
\begin{equation}
     M_{1} \mapsto  M_{s_{i}, s_{i+1}} = z^{\frac{1}{2}(1-s_{i} s_{i+1})}.
     \label{eq:GHZM1mapping}
\end{equation} 

Now, we write this in a form so as to extract the Boltzmann weight,
\begin{equation}
    z^{(1-s_{i} s_{i+1})/2}=z^{1/2} e^{-\beta (-J s_i s_{i+1})}  ,
    \label{eq:olztmannwt}
\end{equation}
where $\beta:=-\log(z)$ and $J:=1/2$. Since $\beta=1/T$, fixing the Boltzmann constant $k_{B}=1$, then 
\begin{equation}
   z \in (0,1) \mapsto T \in (0,\infty).\label{eq:ztoTmapping}
\end{equation}
Under the mapping, the exponent corresponds to the familiar local Hamiltonian term:
\begin{equation}
    h_i(s_i, s_{i+1})=\frac{1}{2}(1-s_i s_{i+1}) \cong-Js_{i}s_{i+1}. \label{Hghzlocal}
\end{equation}
In this expression, we use $\cong$ to denote that we neglect the additive constant $1/2$ that results in the local normalization factor $z^{1/2}$; we will adopt this convention regularly moving forward.  Performing the trace (\ref{eq:tensorenumtrace}) using the periodic boundary condition, $j_{N+1}=j_{1}$, all tensor legs are contracted leaving us with the scalar enumerator now parameterized in terms of spins:
\begin{equation}
A(z) = \sum_{j_i}\prod_{i=1}^N A^{j_i, j_{i+1}}(z) =  \sum_{\{s_{i}\}} \prod_{i=1}^{N} M_{s_{i}s_{i+1}} (z)\label{eq:ghzbulk1tensorcontr}.
\end{equation}
Substituting (\ref{eq:GHZM1mapping}) and (\ref{eq:olztmannwt}) into (\ref{eq:ghzbulk1tensorcontr}), we obtain the following:
\begin{equation}
   \sum_{ \{s_{i} \}} \prod_{i=1}^{N} M_{s_{i}s_{i+1}} =z^{N/2} \sum_{\{s_{i}\}} \exp\left [ {\sum_{i=1}^N -\beta (-Js_is_{i+1})}\right ],
\label{eq:ghzbulk1tensorcomntarction}
\end{equation}
 where the Hamiltonian is the sum of all the local terms, $h_i$, previously defined: 
\begin{equation}
    H_1=\sum_{i=1}^N h_i=\frac{1}{2}\sum_{i=1}^N(1-s_{i}s_{i+1}) \cong   - J\sum_{i=1}^{N}s_i s_{i+1}. \label{eq:bulkHGHZ}
\end{equation}
Thus, the partition function can be evaluated via the standard transfer matrix method  where $K=\beta J$ is the usual coupling strength parameter:
\begin{align}
     Z(K)&=z^{N/2}\sum_{ \{s_{i} \}} \prod_{i=1}^N e^{K s_{i} s_{i+1}} \label{eq: bulkZGHZ}.
\end{align}

A similar argument applies to the second block diagonal matrix $M_{2}$, though with less structure. Again with $\beta=-\log(z)$, the mapping is simple:
\begin{equation}
    M_{s_{i}, s_{i+1}} \mapsto z = e^{-\beta(1)}, \label{eq:GHZM2mapping}
\end{equation}
since all matrix elements are equivalent. Hence, the Hamiltonian is a constant: 
\begin{equation}
    H_2=N, \label{eq:H2ghz}
\end{equation}
and evaluating this partition function is trivial. 

Bringing both results together, the SL enumerator for the $N$-qubit GHZ state with periodic boundary conditions is equal to the sum of both contributions:
\begin{equation}
    Z_{PBC}^{SL}=\frac{1}{2} \left [ (1+z)^N+(1-z)^N\right] +2^{N-1}z^{N}, \label{eq:GHZAenumPBC}
\end{equation}
where we introduced the global factor of $1/2$ to further normalize the resultant polynomial. It is clear that the first term enumerates the stabilizers consisting only of $I$ and $Z$ whereas the latter enumerates those consisting of $X$ and $Y$s. Recall, normalization here is defined according to (\ref{eq:wtenumnorm}). Physically, the need for this normalization factor can be understood from the $\mathbb{Z}_2$ symmetry  of the 1d Ising model, producing a global multiplicative factor of two. 

These computations agree with those performed in $\cite{Miller_2023}$ where they use a combinatorial approach
which resulted in the following equivalent solution, where $\delta_{k, \text{even}}=(1+(-1)^k)/2$:
\begin{equation}
    A_{k}^{\text{GHZ}_{N}}=\binom{N}{k}\delta_{k, \text{even}}+2^{N-1} \delta_{k,N}. \label{MillerGHZform}
\end{equation}

\subsubsection{Complete Enumerator}
In performing this computation, we tracked only the total weight when writing down our vector and tensor enumerators and hence computed the SL enumerator. However, we could have also tracked weights $X$ and $Y$  in addition to $Z$, resulting in the complete enumerator obtained from
\begin{equation}
M=
\begin{pmatrix}
1 & z \\
z & 1 
\end{pmatrix}
\oplus
\begin{pmatrix}
x & y \\
y & x
\end{pmatrix}. \label{eqn:tensorghzenumcomplete}
\end{equation}
While we already have solutions for $M_{1}$, all that is left is to evaluate $M_{2}$ which now includes numerous variables though the extension is straightforward. That is, we again derive our mapping assuming a monomial form which takes the following form:
\begin{align}
        M_{2} & \mapsto x^{\frac{1+s_{i} s_{i+1}}{2}}y^{\frac{1-s_{i} s_{i+1}}{2}} \label{eqn:tensorghzenumcompleteM2}.
\end{align} 
We now proceed like before defining a Hamiltonian with new $x,y$ couplings. For instance, one can check that the spin model can be expressed as follows:
\begin{equation}
    H \cong -\sum_{i=1}^N \left [ J_{x}  s_{i}s_{i+1}+J_{y} s_{i} s_{i+1}\right ] \label{eqn:Hbulkghzcomplete},
\end{equation}
up to the additive factor $\log(xy)^{N/2}$ where we defined $J_{x}:=-\log(x)/2$ and $J_{y}:=\log(y)/2$. Evaluating the partition function, now with $\beta:=-1$, and retaining the normalization factor:
\begin{align}
     Z&= e^{\frac{N}{2} \log(xy) }\sum_{ \{s_{i} \}} \prod_{i=1}^N e^{K_{x}  s_{i}s_{i+1}+K_{y} s_{i} s_{i+1}} \label{eq:Zbulkghzcomplete}
\end{align}
where $K_{x}=\beta J_x$ and $K_{y}=\beta J_{y}$. Hence, evaluating the normalized partition function we obtain:
\begin{align}
    Z_{PBC}^{C} &=\frac{1}{2} \left [ (1+z)^N+(1-z)^N+(x+y)^N+(x-y)^N \right] \label{eq:Zpbcghzcomplete}.
    %Z_{NPBC} &=\frac{1}{2} \left [ (1-z)^{N+3}+(1+z)^{N+3} +(x+y)^{N+3}+(x-y)^{N+3}\right] \label{eq:Znpbcghzcomplete}.
\end{align}
This demonstrates one of the benefits of the tensor enumerator framework in that it also allows us to extract the exact distribution of Pauli weights. Notice that by setting $x=y=z$, we recover the SL weight enumerator polynomials, showing agreement between both approaches.

In Appendix \ref{sec:openbcs}, we repeat this exercise in the case of open boundary conditions for both the SL and complete enumerators. The approach is similar except that vector enumerators are placed on the endpoints of the tensor contraction and must be mapped accordingly. When doing so, this results in a Hamiltonian written in terms of its bulk and boundary contributions:
\begin{equation}
    H=H_B+H_{\partial} .\label{eq:HbulkplusHboun}
\end{equation}
In this problem, the vector enumerator components are binomials as seen in (\ref{eq:GHZrank1tensor}) and so additional spin species must be introduced to obtain $H_{\partial}$. 

\subsection{Generalized Procedure}
\label{sec:genprocedure}

\begin{figure}[h]
    \centering
    \includegraphics[width=0.4 \textwidth]{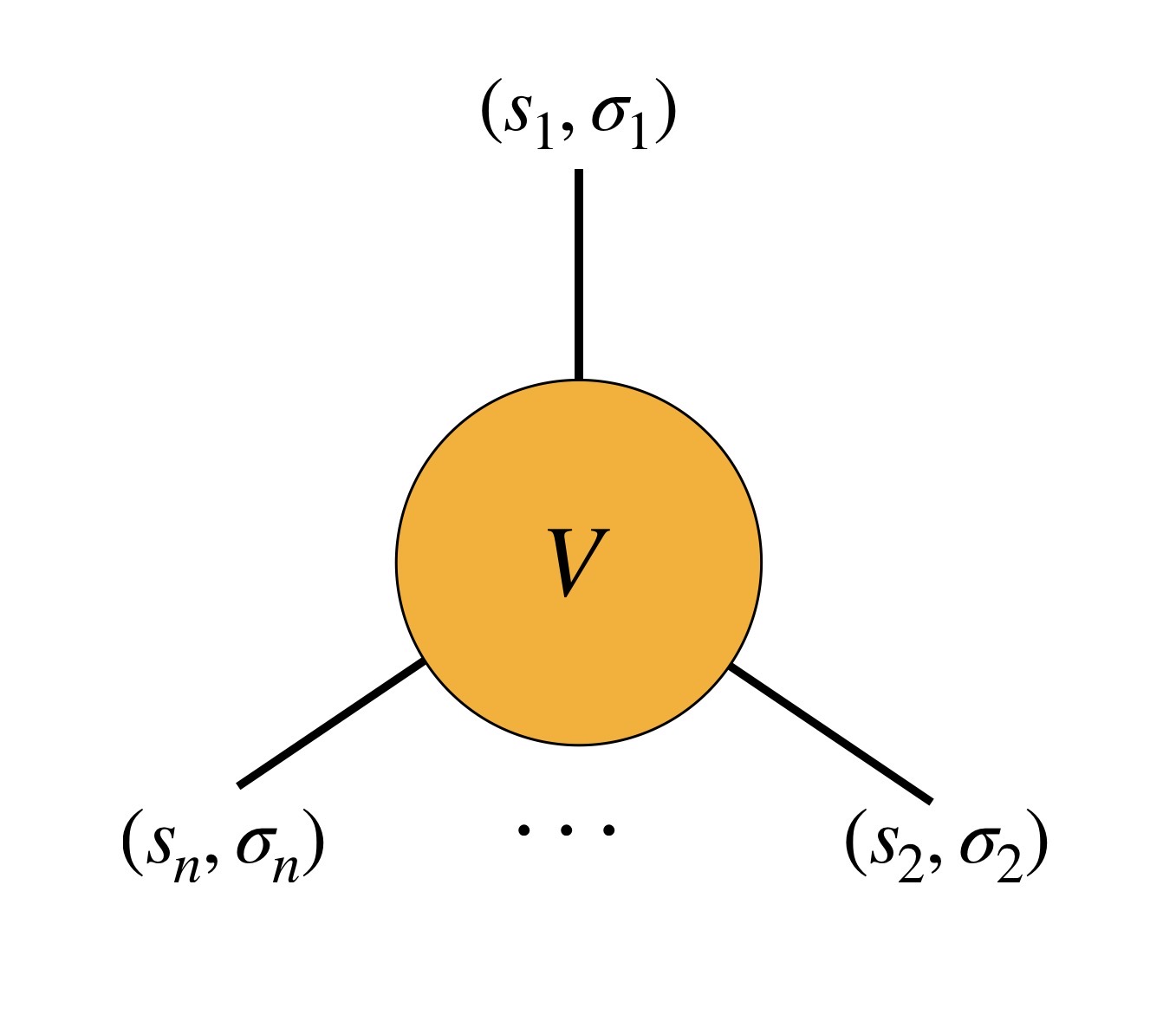}
    \caption{General spin placement for a rank-$n$ tensor, $V$.}
    \label{fig:ntensorspins}
\end{figure}

{
We now generalize the mapping procedure introduced above to all stabilizer tensor networks; to do so, we distill the approach into a five-step procedure. 

Starting with step 1, we begin by obtaining a tensor network representation of the code. In this paper, we achieve this through established means in QL or ZX calculus \cite{kissinger2022phasefreezxdiagramscss,cao2024quantumlegoexpansionpack,growingsparsequantumcodes}. In step 2, we convert the contracted indices of the enumerator tensor network into spins on a graph. To do so, we parameterize the four Pauli operators by a two-tuple of spins: $(s_{i}, \sigma_{i})$, which are to be placed on the $i$-th traced leg of the tensor. To understand this, consider again the single qubit Pauli group modulo phases (\ref{eq:pauligpmodphases}), that is written out explicitly: 
\begin{equation}
    \mathcal{P}=\{X^{a_1} Z^{a_2} \vert \text{ } \vec{a}=(a_1, a_2) \in \mathbb{Z}_2 \times \mathbb{Z}_2 \}.
\end{equation}
In terms of the TN bond dimension $\chi \cong \mathbb{Z}_{2} \times \mathbb{Z}_{2}$,  then  $ \vert \chi \vert =4$ corresponding to Pauli operators:
\begin{equation}
P_i\leftrightarrow \begin{cases} 
I & \text{if } \vec{a}_i = (0,0), \\ 
X & \text{if } \vec{a}_i = (1,0), \\ 
Z & \text{if } \vec{a}_i = (0,1), \\ 
Y & \text{if } \vec{a}_i = (1,1). 
\end{cases} \label{eq:paulirepcomp}
\end{equation}
To capture all four degrees of freedom on each tensor leg, we introduce the ordered pair of spins $(s_i, \sigma_i)$ to parameterize the qubit Pauli group representation where we adopt the convention:
\begin{equation}
(s_i, \sigma_i) \leftrightarrow 
\begin{cases} 
I & \text{if } (s_i, \sigma_i) = (1,1), \\ 
X & \text{if } (s_i, \sigma_i) = (-1,1), \\ 
Z & \text{if } (s_i, \sigma_i) = (1,-1), \\ 
Y & \text{if } (s_i, \sigma_i) = (-1,-1). 
\end{cases} \label{eq:paulirepcompspin}
\end{equation}
In other words, we have converted the Pauli weight into spins 
\begin{equation}
    (s_i, \sigma_i)=(1 - 2a_{1}, 1 - 2a_2)
\end{equation}
where $\vec{a}_i=(a_1,a_2)$ is such that spin up denotes identity, $I$, and spin down denotes an activated Pauli operator, $X$, $Z$, or $XZ=-iY$, mirroring (\ref{eq:paulirepcomp}). 
In general for a rank $n$ tensor enumerator, $\mathbf{V}(z)$, these legs will be parameterized in terms of spin $(s_{i}, \sigma_{i}),...,(s_{n}, \sigma_{n})$, respectively, as shown in Figure \ref{fig:ntensorspins}. In step 3, with the tensor network representation of the code and the ordered pair of spins placed on traced legs matching $\vert \chi \vert =4$, we make the mapping explicit:
\begin{equation}
    V_{{a_1}, ...,{a_n}}(z) \mapsto g (s_i,\sigma_i)z^{f(s_i,\sigma_i)}, \label{eq:gentensormapping}
\end{equation}
where $g(s_i,\sigma_i)$ is a gauge constraint to be solved, eliminating excess degrees of freedom. This term can be understood physically upon performing tensor contractions, resulting in the partition function with $\beta=-\log(z)$ and since $\beta =1/T$, then $z \in (0,1) \mapsto T \in (0, \infty) $:
\begin{equation}
    Z[H]=\sum_{ \{ s_i,\sigma_i\}}g(s_i, \sigma_i)e^{-\beta H}=\sum_{ \{ s_i,\sigma_i\}}e^{-\beta H \vert_{g(s_i, \sigma_i)}}.
\end{equation}
Now, it becomes clear that $g(s_i, \sigma_i)$ serves to constrain  the Hamiltonian, $H$, by imposing energy penalty contributions for tensor components equal to zero; that is, if $V_{a_1, ..., a_{n}}=0$ then $e^{- \beta H} \rightarrow 0$ to ensure that in the mapping, the zero terms get mapped to zero. Hence, upon solving the constraint, we obtain the updated effective spin model, denoted here as $ H \vert_{g(s_i, \sigma_i)}$.
In practice, upon performing the mapping in (\ref{eq:gentensormapping}), we first solve the constraint to obtain $f(s_{i},\sigma_{i}) \vert_{g(s_i,\sigma_i)}$; this provides the constrained mapping for one tensor in the TN. More explicitly, writing in terms of the Boltzmann factor, the local contribution is  
\begin{equation}
    z^{f(s_{i},\sigma_{i}) \vert_{g(s_i, \sigma_i)}}=e^{-\beta[ f(s_{i},\sigma_{i}) \vert_{g(s_i,\sigma_i)}] }=e^{-\beta[ h_{i}]} \label{eq:genlocaltensormapping}
\end{equation}
where we again use $h_{i}$ to denote a local term in the Hamiltonian. In step 4, we perform the tensor contractions and as a result, obtain the full Hamiltonian:
\begin{equation}
H \vert_{g(s_{i}, \sigma_{i})}=\sum_{i=1}^{N}f(s_{i}, \sigma_{i})\vert_{g(s_{i}, \sigma_{i})}. \label{eq: gentensormappingH}
\end{equation} 
Finally in step 5, all that remains is to compute the partition function: 
\begin{equation}
    Z[H]=\sum_{\{s_i,\sigma_i \}}e^{-\beta H \vert_{g(s_{i}, \sigma_{i})}},
\end{equation}
which, depending on the Hamiltonian structure,  might give rise to effective fields and spin couplings, which we will denote by $h$ (not to be confused with the local Hamiltonian term we have introduced for pedagogical purposes) and $K=\beta J$, respectively.  

In the above discussion, we have restricted to the simpler SL enumerator, however the same argument can be applied to the other enumerators from Section \ref{sec2}.  For complete enumerators, 
\begin{equation}
    z^{f(s_{i},\sigma_{i})} \rightarrow x^{f_x(s_{i},\sigma_{i})}y^{f_y(s_{i},\sigma_{i})}z^{f_z(s_{i},\sigma_{i})}
\end{equation}
where $f_x, f_y$ and $f_z$ are some spin parameterized functions for each type of weight, as we observed in the example (\ref{eqn:tensorghzenumcompleteM2}). For double enumerators of CSS codes, we independently perform the single variable mapping as shown in (\ref{eq:genlocaltensormapping}) for $X$ and $Z$ weights separately since 
\begin{equation}
    A(x,z)=A_X(x)A_Z(z),
\end{equation}
as described by (\ref{eq:Ahomogdouble}) in the case where the homogenized variables are set to one.

For brevity, we now distill the above five step procedure, in simple terms, for computing quantum weight enumerator polynomials from classical statistical mechanics:
\begin{enumerate}
  \item Write the tensor network representation of the code,
  \item Assign spins $(s_{i}, \sigma_{i})$ to all traced legs where spins take values $\pm 1$ to distinguish errors,
  \item Apply constraints for each tensor and write the local Hamiltonian term,
  \item Sum each term found above to obtain the total Hamiltonian,
  \item Compute the partition function. 
\end{enumerate}

\subsubsection{CSS Codes}
A critical step in the general procedure is writing the tensor network representation of a code. In this section, we provide a more explicit recipe for generating partition functions for CSS codes \cite{Calderbank_1996,stane1996}; this follows from the fact that it has been shown that all CSS codes can be written as a contraction of $Z$ and $X$ spiders, thereby admitting a tensor network representation \cite{growingsparsequantumcodes,kissinger2022phasefreezxdiagramscss}. We have observed this in the case of the GHZ state and we will soon observe this same fact in constructing the 1d and 2d cluster states. We now write the constraint functions for such building blocks, making step $3$ from the general procedure more explicit for CSS codes. 
\begin{lemma}
    All CSS codes can be written as a contraction of rank three $Z$ and $X$ spiders \cite{growingsparsequantumcodes,kissinger2022phasefreezxdiagramscss}; we label the legs of each tensor with indices $i,j,k$. In the statistical mechanics mapping, these tensors satisfy the following spin model constraints for $Z$ and $X$ spiders, respectively,
    \begin{align}
    \sigma_i \sigma_j \sigma_k &=1 \text{ and } s_i=s_j=s_k , \\
     s_i s_j s_k &=1 \text{ and } \sigma_i =\sigma_j =\sigma_k , 
    \end{align}
    for all $i,j$ where $(s_i, \sigma_i)$ is assigned to each traced tensor leg according to (\ref{eq:paulirepcompspin}).
    \label{lemma:cssconstraints}
\end{lemma}
\begin{proof}
    For rank three $Z$ spiders, the stabilizer group is $S_Z=\langle ZZI, IZZ, XXX \rangle $. For $\{I,Z\}$ type stabilizers, $(s_i,\sigma_i)=(1,\pm 1)$ hence $s_i=s_j=s_k$ and since $Z_i Z_{i+1}$ come in pairs, $\sigma_i \sigma_{j} \sigma_k=1$ seen directly from $\{ ZZI, IZZ, ZIZ\}$. On the other hand, for $\{X,Y\}$ type stabilizers, $(s_i,\sigma_i)=(-1,\pm 1)$ leading to the same conclusion as above except that now, the product condition follows from $Y$ operators coming in pairs: $\{ XXX, -YYX, -XYY, -YXY \}$. 

    The argument for the $X$ spider is the same under the interchange $X \leftrightarrow Z$, from applying a Hadamard tensor to each leg \cite{vandewetering2020zxcalculusworkingquantumcomputer}. Note, while we restrict to rank three, these constraints hold for any rank $Z$ and $X$ tensor, that is $\prod_{i=1}^n \sigma_i=1$ and $s_i=s_j$ for all $i,j$ in the former with the same type of extension in the latter for $n$-legged $X$ spiders.
\end{proof}
}

We now apply the framework we introduced to derive spin models for various quantum error-correcting states and codes. The partition functions of some models are exactly solvable, for which an analytical expression of the enumerator is given. For others, sampling or tensor-based approaches are used.

\section{One Dimensional Systems}
\label{sec4}

For any code that admits a 1d tensor network description with bounded bond dimension, it is straightforward to follow the TN enumerator technique whereby each tensor is converted into a rank-2 tensor enumerator, i.e., a matrix $M_a(z)$, and the tensor enumerator contraction corresponds to matrix multiplication. Depending on whether the boundary condition is open or periodic, vector multiplication or trace will be used to produce the final weight enumerator polynomial. That is
\begin{equation}
    A_\text{open}(z) = v_L^T \left [ \prod_{a=1}^N M_a(z) \right ] v_R\quad \mathrm{or}\quad A_\text{periodic}(z) = \Tr \left [ \prod_{a=1}^N M_a(z) \right ].
\end{equation}
The refined enumerators can be obtained similarly by going to $M$ that separates the Pauli weight type by other indeterminates like $x,y,$ and $z$.

For large but finite $N$ of practical interest, this can always be done using a symbolic package like Mathematica even in the absence of translational symmetries. A mapping back to the spin model is not necessary for computing the enumerators, though sometimes they are useful in revealing connections with physical systems and structures. For example, we soon demonstrate this for the 1d cluster state in Section \ref{sec:1dcluster}.

Note that the 1d tensor network contraction is precisely evaluated by the transfer matrix method and we see that some of the matrices are identical to those of \cite{Vallee:2026ywo} and thus the two methods will return the same result. How these transfer matrices are derived, however, comes from different processes. While \cite{Vallee:2026ywo} obtains them through the growth rule on graphs, our work relies on the tensor network description of (graph) states. Here, we also would like to focus on codes which are not graph states, as well as their double and complete enumerators which \cite{Vallee:2026ywo} does not discuss. We do not discuss other tensor networks/graphs in this work for the sake of simplicity, even though the same principle can be applied to other graphs of bounded width, trees, or hyperbolic tensor networks. 

For the rest of this section, we focus our attention to three examples, the GHZ state, the 1d $[[3N+2,N,2]]$ CSS codes, and the 1d cluster state, mostly for intuition building.

\subsection{GHZ Example Revisited}
%\CC{rework here to conform to the general procedure}
Following the procedure in Section \ref{sec:genprocedure}, we revisit the derivation of the SL tensor enumerator for the GHZ state from (\ref{eqn:tensorghzenumcomplete}). {First, let us recall the eight stabilizer elements from (\ref{eq:ghzstabs}):
\begin{align*}
    \mathcal{S} &=\{ III,\ XXX,\ ZZI,\ IZZ,\ -YYX,\ -XYY,\ ZIZ,\ -YXY \}.
\end{align*}
Considering first the $\{I, Z\}$ weights, we obtain the following four nonzero components:
\begin{align}
    M_{II}&=M_{ZZ}=1, \\
    M_{ZI}&=M_{IZ}=z.
\end{align}
Placing spins on the traced legs which are traced in an MPS manner, then
\begin{align}
    (s_i, \sigma_i, s_{i+1}, \sigma_{i+1})= 
    \begin{cases}
        (+1,+1,+1,+1) & \text{ } ; \quad   M_{II}, \\
        (+1,-1,+1,-1) & \text{ } ; \quad   M_{ZZ}, \\
        (+1,-1,+1,+1) & \text{ } ; \quad   M_{ZI}, \\
        (+1,+1,+1,-1) & \text{ } ; \quad   M_{IZ}. 
    \end{cases}
\end{align}
Hence, the constraint on the $\{I,Z\}$ weights can be written
\begin{equation}
    M_{\{I,Z\}}(z)=\frac{1}{2}(1+s_i s_{i+1})z^{(1+s_i)/2 \cdot(1-\sigma_i \sigma_{i+1})/2}.
\end{equation}
Moving to the $\{X,Y\}$ stabilizers, one applies the same approach:
\begin{align}
    M_{XX}&=M_{YX}=M_{XY}=M_{YY}=z.
\end{align}
Hence, the spin parameterization is characterized as follows:
\begin{align}
        (s_i, \sigma_i, s_{i+1}, \sigma_{i+1})= 
    \begin{cases}
        (-1,+1,-1,+1) & \text{ } ; \quad   M_{XX}, \\
        (-1,-1,-1,+1) & \text{ } ; \quad   M_{YX}, \\
        (-1,+1,-1,-1) & \text{ } ; \quad   M_{XY}, \\
        (-1,-1,-1,-1) & \text{ } ; \quad   M_{YY},
    \end{cases}
\end{align}
resulting in the following constrained tensor:
\begin{equation}
    M_{\{X,Y\}}(z)=\frac{1}{2}(1+s_i s_{i+1})z^{(1-s_i)/2}.
\end{equation}
Since the $\{I,Z\}$ and $\{X,Y\}$ sectors are independent, we simply take their product:
\begin{equation}
    M(z)=z^{(1+s)/2 \cdot(1-\sigma_i \sigma_{i+1})/2+(1-s)/2},
\end{equation}
where we have applied the constraint, $s_i=s_{i+1}:=s$. While this provides the systematic approach, one could take a small shortcut, mirroring the earlier motivating example.
}

Recall the tensor enumerator can be expressed in its full $4 \times 4$ form:
\begin{equation}
    M(z)=
\begin{pmatrix}
1 & z & 0 & 0 \\
z & 1 & 0 & 0 \\
0 & 0 & z & z \\
0 & 0 & z & z 
\end{pmatrix}, \label{ghz4x4tensorenum}
\end{equation}
where we label the rows of $M_{a_{i},a_{i+1}}$ by $(s_i, \sigma_i)$ and columns by $(s_{i+1}, \sigma_{i+1})$. Then, the basis is ordered by $\{ (1,1), (1,-1), (-1,1), (-1,-1) \}$ according to convention, recalling the basis is $\{I,Z,X,Y\}$ from expressing $M(z)$ in block diagonal form. With the basis and spins established, we now perform the mapping (\ref{eq:gentensormapping}). In this case, the tensor imposes the constraint 
\begin{equation}
    g(s_i, s_{i+1})=\delta_{s_i, s_{i+1}}.
\end{equation}
One can verify it by observing that the first block has $s_i=s_{i+1}=1$ and the second block has $s_i=s_{i+1}=-1$. From here, we can just apply the constraint by choosing to work with $s_i=s_{i+1}:=s$. When $s=1$, we get $z^{(1-\sigma_i \sigma_{i+1})/2}$ and when $s=-1$, the result is simply $z^1$. Combining these cases into $z^{f(s, \sigma_i,\sigma_{i+1})}$, $f(s, \sigma_i,\sigma_{i+1})$ takes the form:
\begin{equation}
    f(s, \sigma_i,\sigma_{i+1})=\frac{1}{2}(1+s) \cdot \frac{1}{2}(1-\sigma_i \sigma_{i+1})+\frac{1}{2}(1-s)\cdot 1 \label{eq:ghzmappingfucntion},
\end{equation}
where we have just introduced the factor $(1\pm s)/2$ that collapses to the two cases above when $s=\pm 1$. Then, the non-decoupled Hamiltonian takes the following form: 
\begin{equation}
    H \cong -\sum_{i=1}^N[ hs+J_1 \sigma_i\sigma_{i+1}+J_2  \sigma_i s \sigma_{i+1}] \label{ghz4x4spinmodel}
\end{equation}
having written in the standard form up to additive constant $3N/4$ where $h=J_1=J_2 :=1/4$ and $\beta=-\log(z)$. Now, we have obtained the spin model for the GHZ state and hence:
\begin{equation}
    Z[H]=e^{\frac{3N}{4}\log(z)}\sum_{\{s,\sigma\}} \prod_{i=1}^{N}e^{hs+K_1 \sigma_i \sigma_{i+1}+K_2  \sigma_i s \sigma_{i+1}}, \label{ghz4x4Z}
\end{equation}
with updated $h= K_{1}=K_{2}=-\log(z)/4$. 

For clean analytical solutions of the partition function, see Appendix \ref{sec:openbcs} where we rely on the block diagonal tensor enumerator structure; this results in two decoupled Hamiltonians. We then evaluate the partition function and provide closed form expressions for both the SL and complete enumerators when applying both periodic and open boundary conditions. 

\subsection{String of $[[5,1,2]]$ Tensors}
\label{sec512}
\begin{figure}
    \centering
    \includegraphics[width=0.5\linewidth]{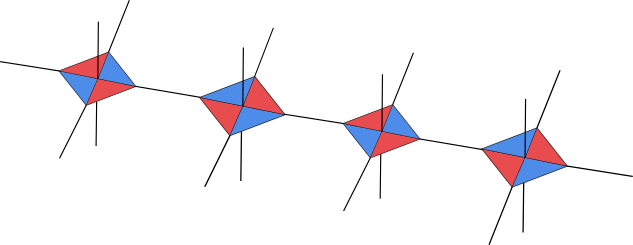}
    \caption{An $N=4$ string of $[[5,1,2]]$ tensors contracted into a 1d tensor network, producing a $[[14,4,2]]$ code. The top-pointing legs correspond to logical legs and the rest are physical legs. Graphically, the exchange of $X\rightarrow Z$ corresponds to swapping the red and blue colors in the tensor network. However, this simply corresponds to a reshuffling of the physical qubits which does not change the stabilizer weight distribution.}
    \label{fig:512string}
\end{figure}

To start, we consider the $[[5,1,2]]$ code which has the following stabilizer generators:
\begin{equation}
    \mathcal{S} = \langle ZZZII, IIZZZ, XIXXI, IXXIX  \rangle. \label{eq:512stabs}
\end{equation}
For added context, one of the reasons we consider this code in particular here is that to derive the spin models for the topological codes in later sections, we will solve the constraints of this $[[5,1,2]]$ code and use this to derive the spin models of the toric and rotated surface codes, as shown on the left side of Figure \ref{surfacecodewep}. Before studying this more complicated model, we will first study the individual legos themselves, namely the $[[5,1,2]]$ tensors, contracted in an MPS-like manner (Figure~\ref{fig:512string}). 

If $N$ such tensor nodes are contracted with open boundary conditions, this produces a class of $[[3N+2,N,2]]$ codes which is a Choi-Jamiolkowski dual of the $[[2N+2, 2N,2]]$ iceberg codes by re-identifying some physical legs as logical legs using a QL move defined in \cite{cao2022quantumlego}.
 
In this example, we consider its double enumerator. For a CSS code, the $Z$ and $X$ weight distributions are independent. This implies that the statistical mechanics model of the double enumerator will be a decoupled spin model with Hamiltonian $H=H_Z+H_X$, hence 
\begin{equation}
    Z=\sum_{\{s,\sigma \}} \exp(-\beta H(s,\sigma)) = \sum_{\{s'\}} \exp(-\beta H_Z(s'))\sum_{\{\sigma'\}} \exp(-\beta H_X(\sigma')) = Z_Z\times  Z_X.
\end{equation}
Then $ Z_Z$ enumerates the stabilizer distribution of the $Z$ stabilizers in $\mathcal{S}_Z=\langle ZZZII, IIZZZ\rangle$ whereas $ Z_X$ enumerates those in $\mathcal{S}_X=\langle XIXXI, IXXIX\rangle$.

As it suffices to treat the $Z$ and $X$ stabilizers separately, here we focus on the Hamiltonian $H_Z$ generated by the $Z$-type stabilizers. To do so, we leave two legs open on the tensor enumerator; we choose the first and fifth. Similar to the GHZ tensor enumerator, the CSS nature of the code allows us to express the tensor enumerator in a block diagonal form $M_Z\oplus M_X$, where
\begin{equation}
    M_{Z}(z)=\begin{pmatrix}
1 & z^2 \\
z^2 & z^2 
\end{pmatrix} \label{eqn:512M}.
\end{equation}
Again, the partition function decouples into the product of $M_Z$ and $M_X$ separately. Since we are only concerned with the form of $H_Z$ in this example, 
we perform the mapping for $M_{Z}$ up to additive constant, $3N/2$. 

For open boundary conditions, we need to consider boundary tensors which have rank 1. Taking the left and right endpoints to be vector enumerators that keep the fifth and the first legs open respectively, we have 
\begin{equation}
    v_L =  v_R=\begin{pmatrix}
        1+z^3\\
        z^2+z^3
    \end{pmatrix}.
\end{equation}
To express this as a boundary Hamiltonian, we introduce an additional spin, $\sigma$, to account for non-monomial terms; this serves as a general technique to perform mappings for non-monomial tensor components. In performing the mapping then, $H_{\partial}=f(s_1, \sigma_1)+f(s_n, \sigma_n)$ where
\begin{equation}
    f(s_i, \sigma_i)=\frac{3}{2}(1+\sigma_i)+\frac{1}{2}(1-s_i)(1-\sigma_i).
\end{equation}
Notice, summing over $\{\sigma \}$ where $v_{L,R}(s_i=1, s_i=-1)$ reproduces the correct vector. Then one can simply write the Hamiltonian summing over the two endpoint vectors: $f(s_1, \sigma_1)$ and $f(s_n, \sigma_n)$. For more details on open boundary condition mappings, see Appendix \ref{sec:openbcs}.

Therefore, the total partition function is
\begin{equation}
    Z_Z= v_L^T \left [ \prod_{i=1}^N M_i(z)\right ]v_R=\sum_{\{s,\sigma \}}\exp(-\beta(z) H_Z)
\end{equation}
where 
\begin{equation}
    H_Z=H_B+H_\partial,
\end{equation}
with
\begin{align}
    H_B&  \cong -\sum_{i=1}^N [h_{1}s_i+h_{2}s_{i+1}+Js_is_{i+1}] \label{eq:512H}.
\end{align}
To complete the mapping, we have $\beta:=-\log(z)$, $h_1=h_2=J:=1/2$ which simply reduces to an Ising model with external field contributions.

Notice that the code is symmetric up to physical swap operations under an exchange of $X\leftrightarrow Z$. Therefore, ${Z}_Z=Z_X$ with a simple replacement of $z\rightarrow x$ and the total double enumerator is completely solved by the above spin model. 

\subsection{1d Cluster State Complete Enumerator}
\label{sec:1dcluster}
\begin{figure}[h]
    \centering
    \includegraphics[width=0.6 \textwidth]{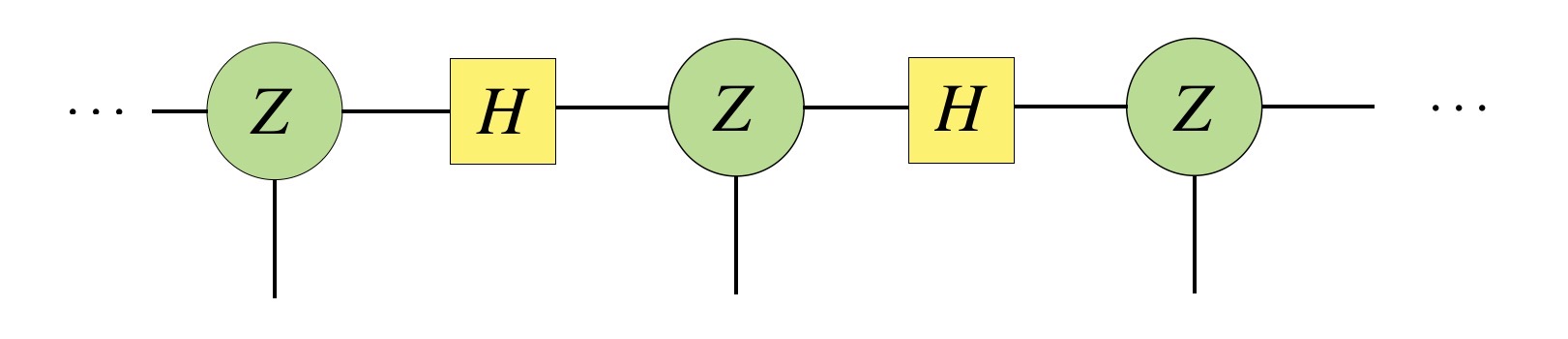}
    \caption{Contraction of tensor enumerators for the three qubit 1d cluster state, denoted by the green $Z$ spider and yellow Hadamard tensor on one of its legs, to form the $n$-qubit 1d cluster state. Spins live on traced legs so that the two shared legs are labeled $((s_{i}, \sigma_{i}),(s_{i+1}, \sigma_{i+1}))$ where we introduce a new spin species to have four degrees of freedom to track the Pauli operators which generalizes from the restricted case of the GHZ state.}
    \label{fig:1dclustermps}
\end{figure}

We now begin with computing the complete weight enumerator polynomial spin model for the 1d cluster state from the three qubit GHZ state. In practice, we write the encoding circuit for the 1d cluster state in terms of its tensor network representation and apply the previously developed tools, as shown in Figure \ref{fig:1dclustermps} where green tensors are $Z$ spiders and yellow tensors are Hadamards. However in this problem, the tensor enumerator no longer possesses block diagonal structure meaning that we must simultaneously track the four types of Pauli operators; to do so, we employ the  general procedure where we index the rows of the tensor enumerator by $(s_{i},\sigma_{i})$ and columns by $(s_{i+1}, \sigma_{i+1})$, using the fact that the tensor network is an MPS via the contraction scheme.

As shown in Figure \ref{fig:1dclustermps}, to compute the tensor network, we can apply the Hadamard tensor to leg three of the GHZ tensor resulting in the following tensor enumerator:
\begin{equation}
G=
\begin{pmatrix}
1 & z & 0 & 0 \\
0 & 0 & y & x \\
0 & 0 & x & y \\
z & 1 & 0 & 0 
\end{pmatrix}. \label{eq:G1dclustertensorenum}
\end{equation}
 Now, we perform the statistical mechanics mapping. While we no longer have a block diagonal matrix, we also have matrix elements equal to zero. To account for this, recall from Section ~\ref{sec:genprocedure} that we must solve for the constraint $g(s_i, \sigma_i)$. For the matrix $G$ above, the rows, $(s_{i}, \sigma_{i})$, and columns, $(s_{i+1}, \sigma_{i+1})$, are ordered by the basis elements $ \{(1,1), (1,-1), (-1,1), (-1,-1) \}$ due to applying the Hadamard operators on the traced tensor legs resulting in $HXH=Z$ and $HZH=X$. As a result, the gauge constraint becomes
 \begin{equation}
     g(s_{i}, \sigma_{i}, s_{i+1})=\frac{1}{2}(1+ \sigma_{i} s_{i} s_{i+1}), \label{eq:1Dclusterconstraint}
 \end{equation}
since $\sigma_{i}s_{i} s_{i+1}=1$ for all nonzero matrix elements. To apply this constraint, we employ $\sigma_{i}=s_{i} s_{i+1}$, hence everything can now be written in terms of one spin species, $\{s\}$:
\begin{align}
    H &= \sum_{i=1}^N \left[  f(\{s\}) \log(x) +  g(\{s\}) \log(y) +h(\{s\})\log(z) \right], \label{eq:Hcomplete1dcluster} 
\end{align}
where our updated one spin species functions take the following form:
\begin{align}
    f(s_{i}, s_{i+1}, s_{i+2})&=\frac{1}{4}(1-s_{i+1})  (1-s_{i} s_{i+1} s_{i+2}), \\
    g(s_{i}, s_{i+1}, s_{i+2}) &= \frac{1}{4}(1-s_{i+1})  (1+s_{i} s_{i+1} s_{i+2}), \\
    h(s_{i}, s_{i+1}, s_{i+2}) &= \frac{1}{4}(1+s_{i+1}) (1-s_{i} s_{i+1} s_{i+2}). \label{eq:1dclusterfghmaps}
\end{align}
Up to the additive constant $\log(xyz)^{N/4}$, writing in standard form reduces to
\begin{equation}
    H \cong\sum_{i=1}^N [hs_{i}+J_{1}s_is_{i+2}+J_{2}s_i s_{i+1} s_{i+2}] \label{eq:H1dclusterstate}
\end{equation}
with the effective field and two coupling constants:
\begin{align} 
    h&=\frac{1}{4}\log(z/xy), \label{eq:1dclusterconstants0} \\
    J_{1} &= \frac{1}{4} \log(x/yz) \label{eq:1dclusterconstants1}, \\
    J_{2} &= \frac{1}{4}\log(y/xz) . \label{eq:1dclusterconstants2}
\end{align}
Now that we have obtained the spin model for bulk contributions, all that remains is to evaluate the partition function. We can accomplish this using the three-spin interaction transfer matrix which can be verified with the above exact form Hamiltonian; note, with the gauge constraint applied, this differs slightly from $G$, though the two are related by a change of basis:
\begin{equation}
T_{(s_{i}, s_{i+1}),(s_{i+1}, s_{i+2})}=\begin{pmatrix}
1 & z & 0 & 0 \\
0 & 0 & x & y \\
z & 1 & 0 & 0 \\
0 & 0 & y & x 
\end{pmatrix}.
\end{equation}
In employing the gauge constraint, we can compute the weight enumerator in a straightforward manner by taking advantage of the MPS structure and periodic boundary condition: 
\begin{equation}
    Z_{PBC}=\operatorname{Tr}[T^N].
\end{equation}
Since this is just matrix multiplication, we can determine the complete weight enumerator polynomial numerically upon choosing any value of $N$. 

\subsubsection{Connection to $\mathbb{Z}_2$ Gauge Theory}
Previously, we applied the gauge constraint to compute the spin model for the 1d cluster state to reduce the number of effective degrees of freedom in the system. However, it is also illuminating to retain all associated variables.  To distinguish the original variables from the gauge transformed variables that will be introduced below, we introduce the spins \(\bar s_i\) and \(\bar\sigma_i\) and hence 
\begin{equation}
     \bar{H} \cong \sum_i
\left[
h \bar{s}_{i}
+J_1\bar s_i\bar s_{i+2}
+J_2\bar s_i\bar s_{i+1}\bar s_{i+2}
\right]
\end{equation}
where the constraint (\ref{eq:1Dclusterconstraint}) can be understood as a one-dimensional \(\mathbb Z_2\) Gauss law:
\begin{equation}
    \bar{\sigma}_{i} \bar{s}_{i} \bar{s}_{i+1}=1 \label{eq:gausslawbar}.
\end{equation}
In this interpretation, \(\bar\sigma_i\) is the matter degree of freedom, while \(\bar s_i\) is the gauge degree of freedom placed on the links located adjacent to matter spins, as described in \cite{kogut}. 

To make the gauge theory structure explicit, we reserve \(s_i\) and \(\sigma_i \) for the locally transformed quantities. Therefore, we define $\bar s_i=\sigma_{i-1}s_i\sigma_i$ such that under independent local transformations
\begin{equation}
    \sigma_i\mapsto g_i\sigma_i,
\qquad
s_i\mapsto g_{i-1}s_i g_i,
\qquad g_i=\pm1,
\end{equation}
the composite \(\bar s_i\) is invariant. Substituting these into the original spin Hamiltonian produces the local classical \(\mathbb Z_2\) gauge-invariant theory which we will denote as $\tilde H$:
 \begin{equation}
     \tilde H \cong \sum_i
\left[
h\,\sigma_{i-1}s_i\sigma_i+J_1
(\sigma_{i-1}s_i\sigma_i)
(\sigma_{i+1}s_{i+2}\sigma_{i+2})+J_2\,\sigma_{i-1}s_i s_{i+1}s_{i+2}\sigma_{i+2}
\right],
\end{equation}
where now all terms are invariant under the local transformations written above. Notice that retaining all degrees of freedom, the redundancy can be seen simply from  $\bar s_i=\sigma_{i-1}s_i\sigma_i$:
\begin{align}
Z[\tilde H]
&=\sum_{\{\sigma\}}\sum_{\{s\}}
e^{-\beta\tilde H(\{\sigma_{i-1}s_i\sigma_i\})}
=\sum_{\{\sigma\}}\sum_{\{\bar s\}}
e^{-\beta\bar H(\bar s)}
=2^N Z[\bar H].
\label{eq:gauge-partition-function}
\end{align}
Moreover,
$
    \bar\sigma_i
=
\bar s_i\bar s_{i+1}
=
\sigma_{i-1}s_i s_{i+1}\sigma_{i+1}
$
satisfies the Gauss law constraint (\ref{eq:gausslawbar}) by definition,
\[
\bar\sigma_i\bar s_i\bar s_{i+1}=1,
\]
and also distinguishes the original matter degrees of freedom \(\bar\sigma_i\) from the redefined matter spin \(\sigma_i\), which transforms under the local gauge symmetry. To directly establish the equivalence with (\ref{eq:H1dclusterstate}), one chooses \(g_i=\sigma_i=\pm 1\) which fixes all matter fields to \(+1\), while the transformed connections become $s_i \mapsto \sigma_{i-1}s_i\sigma_i=\bar s_i.$ In this gauge, the above Hamiltonian reduces to
\begin{equation}
    \tilde H \big|_{g_i=\sigma_i}
\cong\sum_i
\left[
h s_i+J_1s_i s_{i+2}
+J_2s_i s_{i+1}s_{i+2}
\right]=H.
\end{equation}

\begin{figure}[h]
    \centering
    \includegraphics[width=0.85\textwidth]{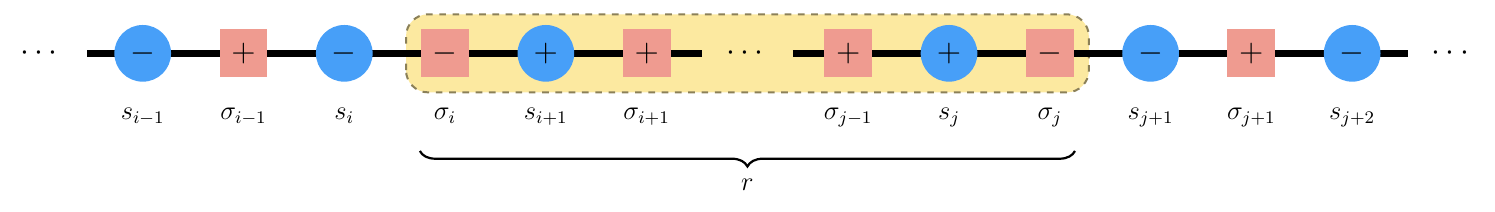}
    \caption{The gauge constraint visualized from the perspective of a Wilson line. }
    \label{fig:spinconstraint}
\end{figure}

Now, we can introduce an observable associated with a string connecting two matter fields. For matter positions \(i<j\), the corresponding Wilson line is
\begin{equation}
    W_{ij}
=
\sigma_i
\left(\prod_{k=i+1}^{j}s_k\right)
\sigma_j
\end{equation}
where \(\sigma_i\) and \(\sigma_j\) are the matter fields at its endpoints with the product consisting of the gauge connections along the interval. In terms of our system, this observable follows from 
\begin{equation}
    \bar s_k=\sigma_{k-1}s_k\sigma_k
\end{equation}
and as a result in terms of our defined Hamiltonians, 
\begin{equation}
    (W_{ij})\vert_{\tilde H}
=
(\bar s_{i+1}\bar s_{i+2}\cdots\bar s_j )\vert_{\bar H}.
\end{equation} This provides a natural diagnostic for how $\bar H$ scales with the separation of two spins. Explicitly, consider  \(r=j-i\geq2\) where \(\bar s_{i+1},\ldots,\bar s_j=+1\), then the Gauss constraint gives
\[
\bar\sigma_i=\bar\sigma_j=-1,
\]
while \(\bar\sigma_k=+1\) between the endpoints; this is summarized in Figure \ref{fig:spinconstraint}. 

We compute the change in $\bar H$ between the string shown in Figure 7 and the initial string, which we will take to consist of $\bar s_i=-1$ (and hence $\bar\sigma_i=1$) for all $i$. To do so, this amounts to counting the changed terms in \(\bar H\). The field term contributes \(2hr\), as each of the \(r\) reversed spins changes its contribution from \(-h\) to \(+h\). The \(J_1\) term contributes \(-8J_1\) from the four next-nearest-neighbor products crossing the boundaries changing from \(+1\) to \(-1\). The \(J_2\) term contributes \(2J_2r\) since \(r\) three-spin products change from \(-1\) to \(+1\); these comprise the \(r-2\) interior \((+,+,+)\) triples and the two outer boundary triples \((-,-,+)\) and \((+,-,-)\). Consequently, using (\ref{eq:1dclusterconstants0})-(\ref{eq:1dclusterconstants2}):
\begin{equation}
    \Delta\bar H(r)=2(h+J_2)r-8J_1=r\log \left ( 1/x \right ) +2\log \left (yz/x \right ),
\end{equation}
and since $x\in(0,1)$ is fixed, $\Delta\bar H$ increases linearly as a function of the string length: $\Delta\bar H(r)\propto r$. 

We now turn our attention to reviewing a core principle from QL for analyzing stabilizer symmetries in tensor networks called operator flow, as it has a natural connection with the physically intuitive quantities in the Hamiltonian. In QL, the Pauli stabilizers of each tensor node can be understood as a junction rule of operator flow. Specifically, recall Figure \ref{fig:1dclustermps} and the stabilizer generators of the GHZ state (\ref{eq:ghzstabs}):
$$
\mathcal{S} = \langle ZZI, IZZ, XXX \rangle.
$$
We label the three legs of the tensor in accordance with the support of the stabilizer operators, just as we had done when reviewing tensor enumerators. Then a single $Z$ acting on the first leg is the same as a single $Z$ acting on the 2nd leg by using the fact that $ZZI$ is a symmetry of the GHZ state. In the same way, a $Z$ going into leg 2 can be pushed out in leg $3$ using the $IZZ$ symmetry. Finally, $X$ entering any leg will come out from the other two legs by applying the $XXX$ symmetry.

A similar junction rule of the Hadamard tensor can be derived. Because $XH=HZ$, $YH=HY$, and $ZH=HX$ where we have used $H^{\dagger}=H$, this action can be understood as pushing the Pauli operator into a tensor from the left and another Pauli comes out on the right following the junction rules $X\rightarrow Z, Y\rightarrow Y, Z\rightarrow X$. 

\begin{figure}[h]
    \centering
    \includegraphics[width=0.8\textwidth]{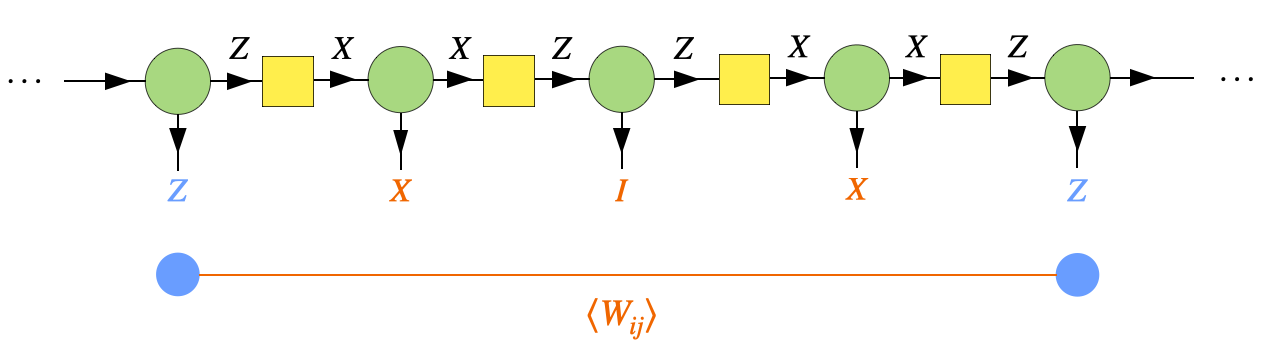}
    \caption{The operator flow can be understood intuitively by pushing Pauli operators through the different tensors and onto the corresponding legs; the longer the flow, the more physical $X$ gets ``pushed'' to the dangling legs, adding to the weight and hence energy of longer strings.  }
    \label{fig:1dclusterflow}
\end{figure}

When these junction rules are combined in the 1d cluster state tensor network, it gives rise to precisely the gauge constraint, $\sigma_i =s_i s_{i+1}$, via the tensor enumerator. Therefore, each Wilson line configuration in the spin model maps to precisely a distinct Pauli operator flow in the tensor network. %, we can understand the energy scaling simply by analyzing the flow of $X,Z$-operators in the tensor network. 
Consider the following operator flow (Figure \ref{fig:1dclusterflow}), which terminates at two endpoints with $Z$ operators on the physical qubits and has $XIX\dots IX$ patterns repeating $\ell$ times. This operator acting on the dangling legs precisely corresponds to a stabilizer of the 1d cluster state. Its flow now maps to a Wilson line of length $\ell$ where the $Z$ activation in the stabilizer corresponds to the matter/charge degrees of freedom and the connection mediated by the gauge field is mapped to the repeating $X$ and $I$ operators.

Recall from our earlier mapping that variable $z$ in the polynomial is mapped to the Boltzmann factor, therefore the stabilizer weight $d$, i.e. the power of $z$, has a natural interpretation as energy in the spin Hamiltonian. Hence a longer operator flow gives rise to a stabilizer with a higher $X$-weight, and therefore a higher energy. In the same way, the number of stabilizers of weight $\ell$ precisely maps to the number of Wilson line configurations that have the same energy and $A_d$ maps to the density of states in the partition function. 

\section{Two Dimensional Systems}
\label{section:topcodes}

So far, our analysis has been restricted to states and codes admitting MPS-like tensor networks; this has been useful from a pedagogical standpoint due to the simplicity in the mapping. However, performing the mapping for codes generally involves a more intricate tensor network structure. To account for these more general cases, we resort to the aforementioned procedure put forth earlier which we now apply to two-dimensional systems. 
\subsection{Toric Code and (Rotated) Surface Codes}

In the following, we perform this procedure for the PEPS-like tensor-network representation of the toric and rotated surface code \cite{bravyi1998quantumcodeslatticeboundary, Kitaev} double and complete enumerators.

\begin{figure}[H]
    \centering
    \includegraphics[width=0.5 \textwidth]{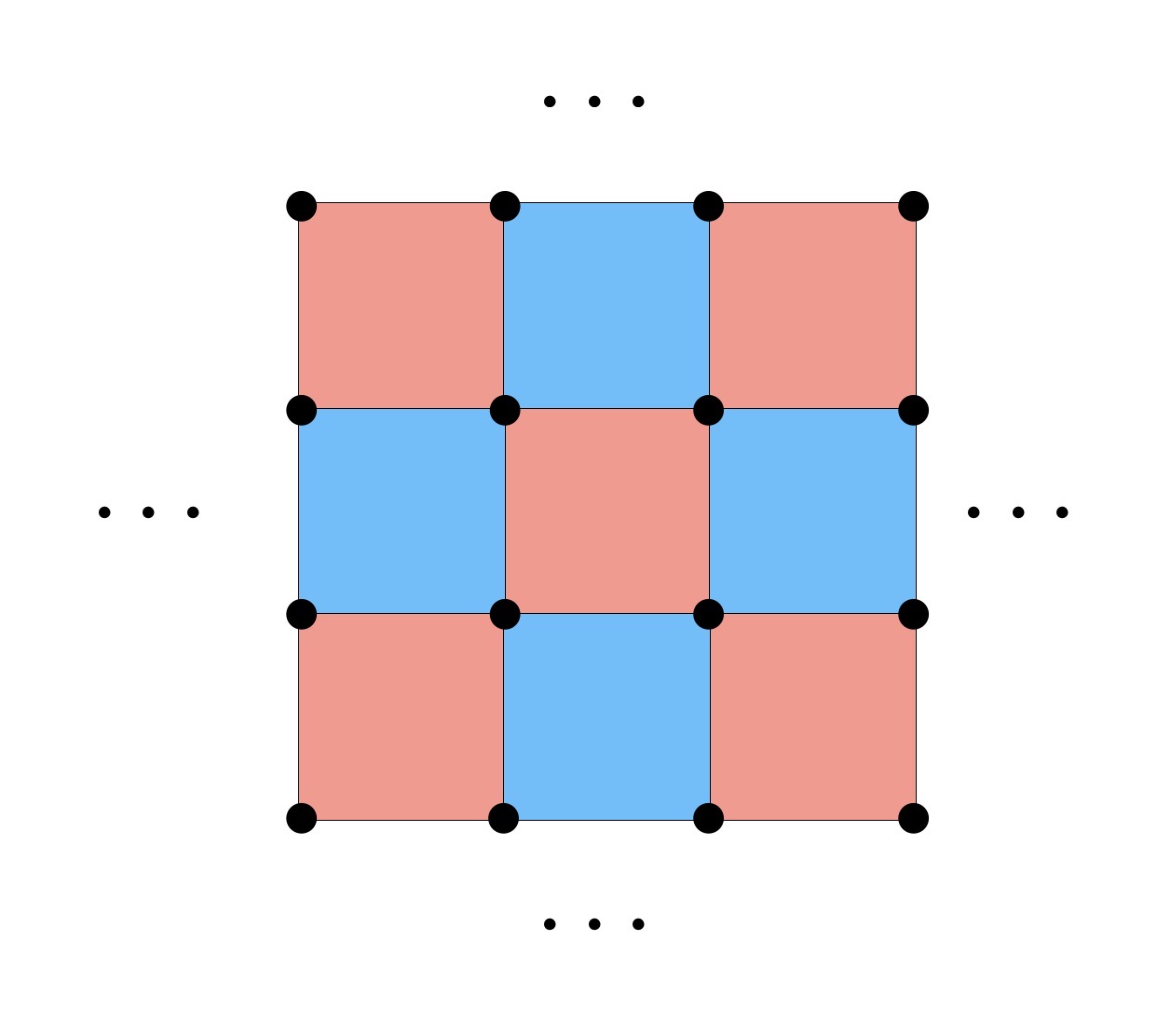}
    \caption{The toric/surface code consists of weight-4 checks acting on the vertices of the colored plaquettes. One can define sublattices $A$ and $B$ by assigning a spin to each red and blue plaquette respectively. Sublattice $A$ (red) for $Z$ stabilizers and $B$ (blue) for $X$ stabilizers independently make up the lattices for both double enumerators while $A \cup B$ makes up the full enumerator. }
    \label{surftor}
\end{figure}

Setting up the problem, we follow the approach in \cite{cao2022quantumlego}. All details can be found in their Appendix G, but here we outline the necessary core construction. We first use the $[[5,1,2]]$ code as a building block tensor, as discussed in the introduction, and shown in the left-hand side of Figure \ref{surfacecodewep}. Using the Choi-state as the encoding tensor, recalling this means that all legs are treated as physical, we promote the upward leg of each tensor in Figure \ref{surfacecodewep} to be a logical leg and as a result, the tensor now represents a $[[5,1,2]]$ code. Tracing these tensors together such that the code has localized stabilizer generators that also act non-trivially on dangling (non-traced) physical legs, we obtain $Z$ and $X$ type stabilizers.  Concretely, these are represented in Figure \ref{surfacecodewep} by the loops consisting of inward facing red and blue triangles, respectively, where the simplest of which are $Z^{\otimes 4}$ and $X^{\otimes 4}$. In this manner, stabilizers are organized as a union of two sublattices $A \cup B$ where sublattice $A$ (red) denotes the $Z$ stabilizers and sublattice $B$ (blue) denotes the $X$ stabilizers as shown in
Figure \ref{surftor} which is equivalent to the toric or rotated surface code, subject to the periodic or planar boundary conditions, respectively. Note, we define these two lattices since they will play a role once we map this system to a classical spin model. We now begin with the double enumerator before moving to the complete and SL enumerators. 

\subsubsection{Double Enumerators}
\label{sec:doubleenumtc}

We will first compute the double enumerator which amounts to restricting focus to sublattice $A$ or $B$ separately. As a result, the partition function equals 
\begin{equation}
    Z=Z[H_X]     Z[H_Z], \label{eq:Dzprod}
\end{equation}
which is just the product of the enumerator for the $X$ weights and $Z$ weights. Thereby, the problem of computing the double enumerator reduces to that of solving the partition function corresponding to the spin model of lattices $A$ and $B$ independently.

Without loss of generality, we focus on the $Z$ weights where recall the stabilizer group for the $Z$ type generators of the $[[5,1,2]]$ code takes the following form from (\ref{eq:512stabs}):
\begin{equation*}
    \mathcal{S}_{Z}= \langle  ZZZII, IIZZZ \rangle = \{ IIIII, ZZZII, IIZZZ, ZZIZZ \}. 
\end{equation*}
To enforce the necessary aforementioned tiling orientation, we leave the first, second, fourth, and fifth legs open which correspond to the legs that will be traced to form the $Z$ plaquettes:
\begin{align}
    A_{0000}&=A_{1111}=1, \\
    A_{1100} &=A_{0011}= z. \label{eq:512tensorconstarint}
\end{align}
For the spin parameterization, we will use the labeling $(s_{\alpha}, s_{\beta}, s_{\gamma}, s_{\delta})$ where the Greek indices denote these spins live on the edges of the plaquette. Then analyzing the quadruplet of spins, the mapping must take the form:
\begin{equation}
  A_{\alpha \beta \gamma \delta} \mapsto \frac{1}{4}(1+s_{\alpha} s_{\beta})(1+s_{\gamma} s_{\delta})z^{\frac{1}{2}(1-s_{\alpha}{ s_{\gamma})}}. \label{eq:512zconstraint}  
\end{equation}
Solving this constraint, $s_{\alpha} = s_{\beta}$ and $s_{\gamma} =s_{\delta}$, and identifying $\sigma_{i}:=s_{\beta} s_{\delta}$, the mapping simplifies: 
\begin{align}
 A_{i} \mapsto z^{\frac{1}{2}(1-\sigma_{i})}  &=
\begin{cases}
z & ; \text{ } \sigma_{i}=-1 \\
1  & ; \text{ } \sigma_{i}=1, 
\end{cases} \label{eq:constrained512tensor}
\end{align}
where we switch to Latin indices to denote that $\sigma_i$ is now placed on the plaquette. Since we consider $Z$ weights in this example, a $\sigma$ spin will be placed on each red plaquette in Figure \ref{surftor}. Hence, we have shown that what started as a rank four tensor with four spins on each edge has now reduced to one spin situated on each plaquette; notably, $A_{0000}=A_{1111}=1$ corresponds to $\sigma=1$ and $A_{1100}=A_{0011}=z$ to $\sigma=-1$. Making this more clear, we let $J_{z}=-\log{(z)}$:
\begin{equation}
  A_{i} \mapsto   e ^{ -J_{z}(1-\sigma_{i})/2}.
  \label{eq:constrained512tensorreduced}
\end{equation}
One must also consider the $X$ type tensors and while the components differ, the symmetry remains the same and in the end, the argument is identical for performing the mapping. 

{To summarize, the spin mapping algorithm from Section~\ref{sec:genprocedure} provided us with a constrained spin model with edge spins. Upon solving the gauge constraints of the edge spins, we obtained a spin model in terms of plaquette spins which in this code, divides into two complementary sets: the $X$ and $Z$ plaquette spins, respectively. Moving forward, it is more convenient to work directly with $X$ and $Z$ plaquette spins as we have demonstrated in the latter case, noting that the argument for the former $X$ plaquette spins is the same.}

Now that we understand the individual tensor enumerator, we must construct the larger PEPS-like tensor network. To do so, we continue working with the $Z$ stabilizers since the $X$ analysis is the same. As we will demonstrate shortly, the number of qubits involved depends on whether we are in the bulk or on the boundary plaquette. Tracing together the tensors into such a plaquette, we define $\eta_{i}$ to be the number of physical qubits on each plaquette:
\begin{equation}
    A_{i} \mapsto   e ^{ - \eta_{i} J_{z}(1-\sigma_{i})/2}.\label{eq:constrained512tensorreducedfixed}
\end{equation}
This can be understood again with help from Figure \ref{surfacecodewep} where for example, we focus on a $Z$ bulk plaquette. On the left-hand side, the plaquette has four downward physical legs corresponding to the physical qubits. On the right-hand side, we have the contraction of four rank four tensor enumerators into the plaquette; this is the object described by (\ref{eq:constrained512tensorreducedfixed}). In the case of the bulk plaquette, $\eta_{i}=4$ corresponding to the four physical qubits; that is, depending on whether the spin is activated or not, we obtain a weight four or zero stabilizer: $Z^{\otimes{4}}$ or $I^{\otimes{4}}$, respectively.

Naively, one might expect the Hamiltonian to take the form,
\begin{equation}
    H_{Z}= J_{z}\sum_{i} \eta_{i}\frac{1}{2}(1-\sigma_{i}).  \label{eq:proposedHZplaq}
\end{equation}
However, this does not take into account the fact that each corner of the plaquette adjacent to its neighboring plaquettes in the same sublattice, which we refer to as the edge $E$, shares the same qubit support. Hence, the initial Hamiltonian overcounts by a factor of two for each shared pair $\langle i,j \rangle  \in E$ as seen by Figure \ref{surftor} since for two activated plaquettes sharing an edge, $E$, then $Z^2=I$. To correct for this, we simply modify the Hamiltonian to avoid double counting: 
\begin{align}
H_{Z} & =\sum_{i} \eta_{i} \frac{1}{2}(1-\sigma_{i}) - 2\sum_{\langle i,j \rangle \in E  } \frac{1}{2}(1-\sigma_{i}) \frac{1}{2}(1-\sigma_{j}) \label{eq:fixedHZplaq}.
\end{align}

For the surface code, unlike the toric code where $\eta_{i}=4$ for all spins since they exclusively reside in the bulk, we do not fix $\eta_{i}$. Instead, one simply expands out the above expression:
\begin{equation}
    H_{Z}=\sum_{i} \frac{\eta_{i}}{2}-\sum_{i} \frac{\eta_{i}  \sigma_{i}}{2} -\frac{\lvert{E}\rvert}{2} +\frac{1}{2}\sum_{\langle i,j \rangle}{(\sigma_{i} + \sigma_{j})}-\frac{1}{2}\sum_{\langle i,j \rangle}{\sigma_{i} \sigma_{j}}. \label{eq:surfsimplif1}
\end{equation}
Focusing on the fourth term, we note that for any spin $\sigma_{i}$, it has $\text{deg}(i)$ neighboring spins $\sigma_{j}$ meaning we can rewrite the fourth term as a sum over $i$ rather than $\langle i,j \rangle$:
\begin{equation}
    \sum_{\langle i,j \rangle}{(\sigma_{i} + \sigma_{j})}=  \sum_{i}\deg{(i)} \sigma_{i}. \label{eq:degreesum}
\end{equation}
Further simplifying this term, we note the handshaking lemma from graph theory allows us to express the edges $\lvert{E}\rvert$ in terms of the vertex degree, stated explicitly:
\begin{equation}
    \sum_{i} \deg{(i)} = 2 \lvert{E}\rvert.  \label{eq:edgecount}
\end{equation}
Inserting both substitutions into the Hamiltonian, rewriting it in terms of $\deg(i)$, we obtain
\begin{equation}
    H_{Z}= \sum_{i} \left [ \frac{2 \eta_{i}-\deg(i)}{4} \right ]-\frac{1}{2}\sum_{\langle i,j \rangle}{\sigma_{i} \sigma_{j}}+\frac{1}{2}\sum_{i} [\deg(i)-\eta_{i} ] \sigma_{i}.  \label{eq:surfsimplif2}
\end{equation}
Making the following two identifications,
\begin{align}
    N &:= \sum_{i} \left [ \frac{2 \eta_{i}-\deg(i)}{4} \right ], \\
    h_{i} &:= \deg(i)-\eta_{i}, \label{eq:doublesurfaceident}
\end{align}
the Hamiltonian mirrors the 2d Ising model with external field on the boundary:
\begin{equation}
   H_{Z}= N-\frac{1}{2}\sum_{\langle i,j \rangle}{\sigma_{i} \sigma_{j}}+\frac{1}{2}\sum_{i} h_{i} \sigma_{i} \cong - \left [ \sum_{\langle i , j \rangle} J \sigma_i \sigma_j + \sum_i h_i' \sigma_i  \right ] , \label{eq:surfacedoubleH}
\end{equation}
with $J=1/2$ and $h_{i}'=-h_i/2 $ up to the additive factor of $N$. Notably, $h_{i} \neq 0$ if $ \deg(i) \neq \eta_{i} $, meaning the external field is present only for smooth boundaries. 

If we had proceeded with the toric code from the start, setting $\eta_i = 4$, we would begin with
\begin{equation}
    H_{Z}=2N-\frac{\lvert{E}\rvert}{2}-2\sum_{i}\sigma_{i}  +\frac{1}{2}\sum_{\langle i,j \rangle}{(\sigma_{i} + \sigma_{j})}-\frac{1}{2}\sum_{\langle i,j \rangle}{\sigma_{i} \sigma_{j}}.  \label{eq:toricsimplification1}
\end{equation}
Using the degree sum formula where $\text{deg}(i)=4$ since all spins are in the bulk and inserting into $H_{Z}$ and simplifying, we find the linear spin terms cancel leaving us with 
\begin{equation}
    H_{Z}=2N-\frac{\lvert{E}\rvert}{2}  -\frac{1}{2}\sum_{\langle i,j \rangle}{\sigma_{i} \sigma_{j}}. \label{eq:toricsimplification2}
\end{equation}
Again from the handshaking lemma, we now obtain $\lvert{E} \rvert /2=N$, hence the Hamiltonian mirrors the 2d Ising model in the absence of an external magnetic field:
\begin{equation}
    H_{Z}=N  -\frac{1}{2}\sum_{\langle i,j \rangle}{\sigma_{i} \sigma_{j}} \cong -J \sum_{\langle i,j \rangle}{\sigma_{i} \sigma_{j}}, \label{eq:toricdoubleH}
\end{equation}
 up to additive constant $N$ with $J=1/2$. The consistency of this result can be checked by focusing our attention to the surface code where we can recover the toric code spin model by setting all spins to be in the bulk, that is $\eta_{i}=4=\deg(i)$, in the rotated surface code Hamiltonian. Then, we recover $N=\sum_{i} 1$ and $h_{i}=0$, reducing to our toric code Hamiltonian. 
 
 As mentioned previously, the spin mapping for the $X$ weights, that is sublattice $B$ from Figure \ref{surftor}, follows the same argument as we have demonstrated above, resulting in
 \begin{align}
    H_{X}&=N  -\frac{1}{2}\sum_{\langle i,j \rangle}{\sigma_{i}' \sigma_{j}'} \cong -J \sum_{\langle i,j \rangle}{\sigma_{i}' \sigma_{j}'}, \label{eq:toricdoubleHx} \\
    H_{X} &= N-\frac{1}{2}\sum_{\langle i,j \rangle}{\sigma_{i}' \sigma_{j}'}+\frac{1}{2}\sum_{i} h_{i} \sigma'_{i} \cong - \left [ \sum_{\langle i , j \rangle} J' \sigma_i' \sigma_j' + \sum_i h_i' \sigma_i'  \right ] , \label{eq:surfacedoubleHx}
 \end{align}
 for the periodic and non-periodic boundary conditions, respectively, where $\sigma '$ denotes the spins located on the $X$ plaquettes.
 Finally, as mentioned before, to produce the double enumerator, we simply multiply the $Z$ and $X$ weight contributions as two separate partition functions (\ref{eq:Dzprod}):
\begin{equation*}
    Z=Z[H_X]Z[H_Z].
\end{equation*}

Recapping, we have shown that the toric code maps to the 2d Ising model with fully periodic boundary conditions and the rotated surface code also maps to the 2d Ising model, except now it has external field on two of the boundaries (corners and edges). Note that although we started from edge spins on a tensor network, applying the gauge constraint on closed loops takes us to the 2d Ising model where each check is a spin. This is identical to \cite{Chubb_2021,Dennis_2002} except the system has no disorder. 

In the case of the surface code mapping to a 2d Ising model with external field, since the field is only on the boundary, it can be rewritten as a planar Ising model without external field at the cost of introducing additional spins. As such, there exist polynomial time algorithms by which the partition functions at fixed temperature can be obtained exactly \cite{efficentexactplanarising}. For the toric code, we can obtain a closed form exact expression which is the subject of the next section.

\subsubsection{Low-Temperature Expansion}
\label{sec:lowtempexpan}

As demonstrated, the double enumerator for the toric code maps directly onto the 2d Ising model on a square lattice with periodic boundary conditions. This model is exactly solvable, most famously through Onsager’s solution \cite{onsager} and Kaufman’s transfer-matrix formulation \cite{kauffman}. However, they are not immediately suited for extracting explicit finite-size weight distributions.

To bridge this gap, we make use of the low-temperature expansion of the Ising partition function on a torus. In particular, Beale’s reformulation of Kaufman’s solution \cite{beale} expresses the partition function as an exact polynomial in the low-temperature variable, $x=e^{-2K}$,  with integer coefficients that directly count configurations at fixed energy above the ground state. This form is especially useful in our setting because it makes the combinatorial structure explicit: the coefficients of the expansion correspond precisely to the weight distribution of closed loop configurations, which in turn matches the stabilizer weight structure of the toric code making the statistical mechanics approximation exact in the coding theory setting insofar as computing the double weight enumerator polynomial. Thus, Beale’s formulation provides the natural bridge between the solution of the 2d Ising model and the computation of exact double weight enumerators in the finite size lattice rotated toric code. In the following, we first briefly recap the standard argument for the 2d Ising model and connect it with our derived solution for the toric code to obtain the exact result. Afterward, we provide an alternative viewpoint to the solution and specifically, the use of the low-temperature expansion.

To begin, we return to our previously derived double enumerator (\ref{eq:toricdoubleH}):
\begin{equation*}
    H=N-\frac{1}{2}\sum_{\langle i,j \rangle}{\sigma_{i} \sigma_{j}}, 
\end{equation*}
which upon evaluation of the partition function where $K=\beta J:=-\frac{1}{2} \log(z)$, results in
\begin{equation}
    Z(K)=e^{-2NK} \sum_{ \{\sigma \}} \exp{ \left [ -\beta \sum_{\langle i,j \rangle } (-J \sigma_i \sigma_{j}) \right ]} \label{eq:toricdouble2disingform}
\end{equation}
where we have factored out constants and rewritten in terms of the ordinary 2d Ising model. Following \cite{pathriaStatisticalMechanics2011}, the total number of bonds, $\tilde N$, can be decomposed into a sum of three types:
\begin{equation}
   \tilde N=\tilde N_{++}+\tilde N_{--}+\tilde N_{+-}, \label{eq:toricdoublebonds1} 
\end{equation}
where $\tilde N_{+-}$ denotes ``unlike" nearest neighbors, contrary to the first two terms. With  this notation, the energy can be written conveniently in terms of exclusively unlike neighbors:
\begin{align}
    H&=-J(\tilde N_{++}+\tilde N_{--}-\tilde N_{+-}) = -J\tilde N +2 J\tilde N_{+-}, \label{eq:toricdoublebonds2}
\end{align}
where the ground state occurs when $\tilde N_{+-}=0$ (when all spins are aligned). Denoting the unlike nearest neighbors by $r$, the partition function in the low-temperature expansion becomes 
\begin{equation}
    Z(K)=e^{(\tilde N-2N)K}\sum_{ r} m(r) e^{-2Kr}. \label{eq:lowtexpanZ}
\end{equation}
{This is the textbook 2d Ising low temperature expansion analysis from Pathria/Beale, except we have the extra $e^{-2NK}$ from our setup in (\ref{eq:toricdouble2disingform})} where $m(r)$ counts the number of distinct ways in which the $N$ spins in the lattice can be arranged so as to yield $r$ unlike nearest-neighbors. Additionally, since we employ toroidal boundary conditions on an $n \times m$ lattice, the number of spins (sites), $N$, and bonds, $\tilde N$, are equal to 
\begin{align}
    N &= nm, \\
    \tilde N &= 2nm, \label{eq:bondsNandtildeN}
\end{align}
which eliminates the global prefactor. Furthermore, from the toroidal boundary conditions, the domain walls form closed loops. In order to account for this, the number of unlike nearest neighbors is even where $r=2q$ for $q=\{0,1,.., n m\}$ and likewise defining $g_{q}:=m(2q)$. Lastly, noting $e^{-2K}=z$, this yields the following closed form expression:
\begin{equation}
    Z(K)= \sum_{ q=0}^{nm} g_{q}z^{2q}=Z_{1}+Z_{2}+Z_{3}+Z_{4}.  \label{eq:2disinglowtfinalsol}
\end{equation}
The functions $Z_1,...,Z_4$ are provided below and depend on whether $n$ is even or odd, respectively: 
\begin{align}
    Z_1 &= \frac{1}{2} \prod_{q=0}^{n/2-1} c_{2q+1}^2, \quad Z_1 = \frac{1}{2} c_n \prod_{q=0}^{(n-3)/2} c_{2q+1}^2, \\
    Z_2 &= \frac{1}{2} \prod_{q=0}^{n/2-1} s_{2q+1}^2, \quad  Z_2 = \frac{1}{2} s_n \prod_{q=0}^{(n-3)/2} s_{2q+1}^2, \\
    Z_3 &= \frac{1}{2} c_0 c_n \prod_{q=1}^{n/2-1} c_{2q}^2, \quad Z_3 = \frac{1}{2} c_0 \prod_{q=1}^{(n-1)/2} c_{2q}^2,  \\
    Z_4 &= \frac{1}{2} s_0 s_n \prod_{q=1}^{n/2-1} s_{2q}^2, \quad Z_4 = \frac{1}{2} s_0 \prod_{q=1}^{(n-1)/2} s_{2q}^2,
\end{align}
where the factors included in these products are equal to 
\begin{align}
    c_0 &= (1 - z)^m + (z(1 + z))^m,  \\
    s_0 &= (1 - z)^m - (z(1 + z))^m,  \\
    c_n &= (1 + z)^m + (z(1 - z))^m,  \\
    s_n &= (1 + z)^m - (z(1 - z))^m,  \\
    c_q^2 &= \frac{1}{2^{m-1}} \left[ \sum_{j=0}^{\lfloor m/2 \rfloor} \frac{m! (\alpha_q^2 - \beta^2)^j \alpha_q^{m-2j}}{(2j)!(m-2j)!} + \beta^m \right],  \\
    s_q^2 &= \frac{1}{2^{m-1}} \left[ \sum_{j=0}^{\lfloor m/2 \rfloor} \frac{m! (\alpha_q^2 - \beta^2)^j \alpha_q^{m-2j}}{(2j)!(m-2j)!} - \beta^m \right], \\
    \beta &= 2z(1 - z^2),  \\
    \alpha_q &= (1 + z^2)^2 - \beta \cos\left(\frac{\pi q}{n}\right).
\end{align}
Note, $\lfloor m/2 \rfloor$ represents the floor function, indicating the greatest integer not exceeding $m$. For more details, we refer the interested reader to \cite{beale} where the evaluation of this partition function can be found, along with Mathematica code.

Indeed, this is the exact solution to the toric code double enumerator but in working through the standard 2d Ising argument here, a natural question arises that we touched on at the beginning: why consider the low-temperature expansion? With a rewriting of our toric code double enumerator Hamiltonian, the reason becomes clear. To do so, we begin with (\ref{eq:toricdoubleH}):
$$
H = N - \frac12 \sum_{\langle i,j\rangle} \sigma_i \sigma_j
$$
but noting that $N=\tilde N /2$ and $\tilde N = \sum_{\langle i,j\rangle} 1$, or alternatively just inserting $N=\lvert{E}\rvert/2$ from our toric code double enumerator derivation (\ref{eq:toricdoubleH}), the Hamiltonian can be written more clearly:
\begin{equation}
    H = \frac12 \sum_{\langle i,j\rangle} (1 - \sigma_i \sigma_j). \label{eq:Htoricdoublerewritten}
\end{equation}
Therefore, for each bond, the term in our Hamiltonian is the projector:
\begin{equation}
    \frac12(1-\sigma_i\sigma_j)
=
\begin{cases}
0,& \sigma_i=\sigma_j,\\
1,& \sigma_i\neq\sigma_j,
\end{cases} \label{eq:Htoricdoubleprojector}
\end{equation}
so the Hamiltonian counts exactly, using the previously developed language, the number of unlike nearest-neighbor bonds. Since each unlike nearest-neighbor bond contributes one unit to the energy, the integer \(r\) may be interpreted as the total number of domain-wall bonds in a given spin configuration. The partition function therefore admits the form
\begin{equation}
    Z(K)
=
\sum_r m(r)e^{-2Kr}, \label{eq:lowtexpfromtoricdouble}
\end{equation}
where \(m(r)\) counts the number of spin configurations containing exactly \(r\) unlike nearest-neighbor pairs. Note, this physically explains the cancellation of the global factor from before and results exactly in the same expression obtained from the low-temperature expansion. 

Here the toroidal boundary conditions become essential. Because the lattice is periodic, domain walls cannot terminate and instead form closed loops on the dual lattice. As a consequence, the quantity $r$, which counts the total number of such bonds, is constrained to take even values, since each configuration is composed entirely of closed loops with no open endpoints. Using the notation from before then, we obtain the resultant partition function (\ref{eq:2disinglowtfinalsol})
where we use $e^{-4Kq} = (e^{-2K})^{2q} = z^{2q}$, since $K=-\log(z)/2$.
Thus, the coefficients \(g_q\) enumerate closed-loop domain-wall configurations of total length \(2q\), showing that the toric code double enumerator organizes itself as a low-temperature expansion of the 2d Ising model.

As an example, in \cite{beale} the $32 \times 32 $ Ising model expansion is provided:
\begin{equation}
    Z(K)=2+2048z^4+4096z^6+O(z^6).
\end{equation}
Then, in terms of the double enumerator polynomial, we simply take the product 
\begin{equation}
    A(x,z)=\frac{1}{4}Z(K_X)Z(K_Z)
\end{equation}
with $K_X=-\log(x)/2$ and $K_Z=-\log(z)/2$, subject to normalization (\ref{eq:wtenumnorm}). Similar to the repetition code (or $Z$ weights of the GHZ state), the global degeneracy factor of two prior to normalization can again be understood by the 2d Ising model's global $\mathbb{Z}_2$ symmetry for each of the decoupled Hamiltonians, resulting in the factor of $1/4$.  

\subsubsection{Complete and SL Enumerators}
\label{sec:completesltoric}

We now obtain the spin model for the complete enumerator. Much like we could derive the spin model for the GHZ state ultimately by visual inspection, we were able to derive the double enumerator spin model for the toric and rotated surface code in similar fashion once we had identified the symmetries of the tensor enumerator and solved the constraints. This is because when tracking $X$ and $Z$ weights independently, the number of constraints is drastically reduced (i.e., an activated plaquette is weight $4$ while a non-activated plaquette is weight $0$, and when two plaquettes overlap on a qubit we subtract weight $2$). However in dealing now with the complete enumerator distribution, we would like a more systematic approach since we can no longer independently track $Z$ and $X$ type stabilizers leading to more complicated constraints; it is easiest to see why this is the case visually by the lattice $A \cup B$ in Figure \ref{surftor}. When writing the double enumerator spin model for the $Z$ ($X$) weights, this consists of the red (blue) checkerboard of $Z$ ($X$) face operators positioned such that there is always an identity plaquette positioned horizontally and vertically adjacent to the face operators; in turn, this leads to a $Z$ ($X$) plaquette centered about four neighboring plaquettes of the same type connected on the corner of the center plaquette. This is what we refer to as sublattice $A$ ($B$). As such, the interactions and hence constraints are quite limited. However for the complete enumerator, these sublattices are overlaid $A \cup B$ leading to a more complicated mapping. 

To begin the construction, we first outline the motivation and general argument. For the double enumerator which occurs on sublattice $A$ or $B$, not both, it was advantageous to attribute a spin to each plaquette and depending on whether it was activated or not, it will produce weight four or zero. Moreover, when we had an interaction, we would subtract off weight $2$ since $Z^2=X^2=I$. In contrast, for the complete enumerator where we are on lattice $A \cup B$, we see not only that interactions now dominate but they seem to go beyond the parity argument we saw before since now we can obtain $Y$ acting on qubits (shared corners). This suggests an updated picture where we place a spin on each qubit (node) and use the fact that all spins on a given plaquette are the same. The implication of this is that rather than summing over plaquettes and subtracting off interactions, we instead sum purely over nodes. Before generalizing this approach, we first explore a simple example and motivate some constructions.

\begin{figure}[H]
    \centering
    \includegraphics[width=0.55\textwidth]{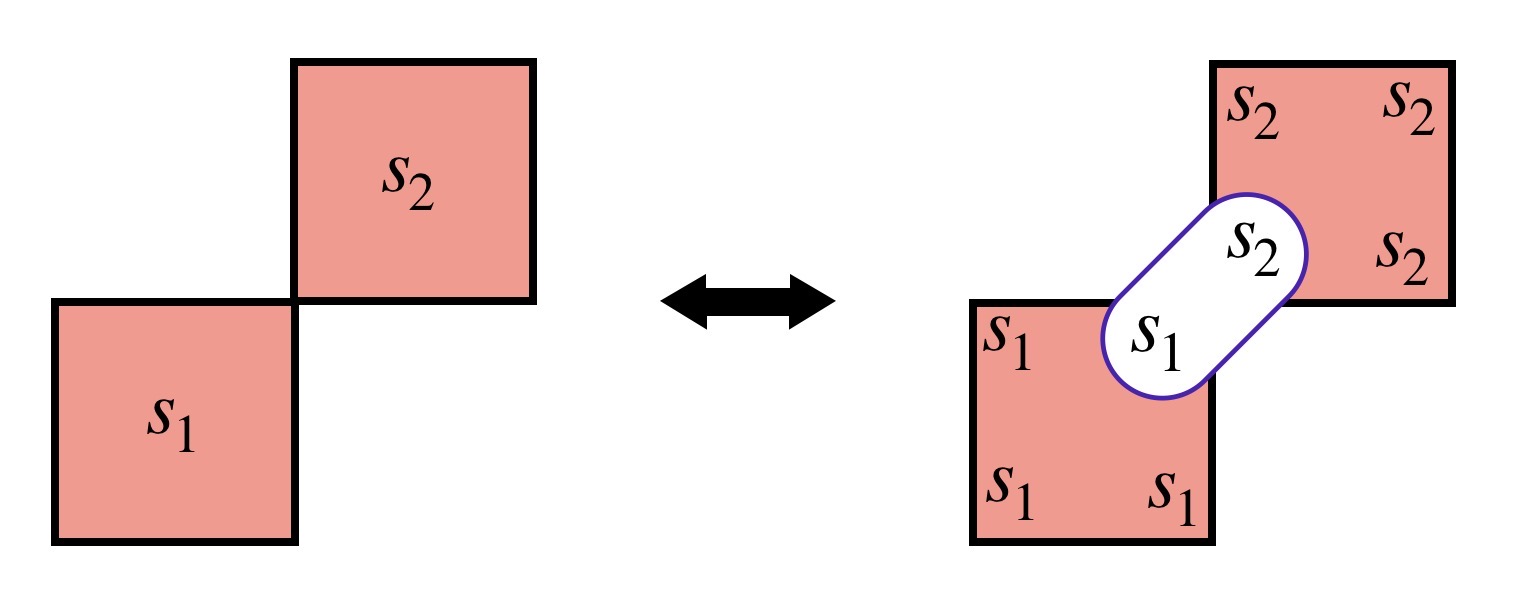}
    \caption{Spins living on plaquettes versus corners.  }
    \label{qubitspins}
\end{figure}

To demonstrate the compatibility of both viewpoints, that is the double enumerator and proposed complete enumerator view, consider two activated plaquettes of the same species, so we are either located solely on $A$ or $B$, overlapped diagonally on one edge, say for example the center and top right tiled plaquettes shown in the diagrams in Figure \ref{qubitspins}.  In the initial picture, this corresponds to $s_{1}=s_{2}=-1$; then the weight distribution, recalling the general form $H_{Z}$, decomposes in the following manner:
$$
4 \cdot \frac{1}{2}(1-(-1)) + 4 \cdot \frac{1}{2}(1-(-1)) - 2 \cdot \frac{1}{2}(1-(-1)) \frac{1}{2}(1-(-1))=4+4-2=6.
$$

In the new picture on the right-hand side of Figure \ref{qubitspins}, we have eight spins on the activated corners; that is, $s_1=s_2=s_3=s_4:=s_1=-1$ on the bottom plaquette and $s_5=s_6=s_7=s_8:=s_2=-1$ on the top plaquette, along with an additional six spins on the non-activated plaquette edges (not drawn) that are adjacent to the corners of the activated plaquettes.
Before proceeding let us make it explicit whether a qubit is activated (acted on by $Z$ or $X$) in this new setting. To do so, we consider the following projectors, shown in purple in Figure \ref{qubitspins}, which depending on whether the spins are $Z$ or $X$ type, are defined as follows:
\begin{align}
     \frac{1}{2}(1- s_{i} s_{j}) & \in \boxminus_A,    \\ 
      \frac{1}{2}(1- t_{\ell} t_{m}) & \in \boxminus_B , \label{eq:sijtlmtilde}
\end{align}
where the $s_{i}, s_{j}$ and $t_{\ell}, t_{m}$ are adjacent spins on the corners of neighboring $Z$ and $X$ plaquettes which we denote $\boxminus_A$ and $ \boxminus_B$, respectively.  Also, we take $s, t=-1  \leftrightarrow Z,X$ and $s,t=1 \leftrightarrow I$. Ultimately, this construction just formalizes the parity constraint that we saw in the double enumerators but now with added degrees of freedom to account for the two different spin species for the $Z$ and $X$ type plaquettes which we point out will soon aid our complete enumerator analysis. Without further digression, the weight decomposes as follows:
$$ \frac{1}{2}(1-(-1)(-1)) +   \left [ \frac{1}{2}(1-(1)(-1)) +...+ \frac{1}{2}(1-(1)(-1)) \right ] =0+[1+...+1]=6,$$
producing the same result as before. Now, the zero contribution comes from the two activated plaquettes meeting at the same corner, whereas the rest come from the other six corners where the surrounding spins, which are not drawn, are taken to be non-activated plaquettes. In this example, we have demonstrated that by summing over interactions with spins living on corners, we obtain the same weight distribution as when we summed over plaquettes and subtracted off interactions.

Now, we will extend this observation. To do so, without loss of generality consider the sum over all edges for the $Z$ weight distribution (the argument for $X$ is the same):
\begin{equation}
    H_{Z} = \sum_{\langle i, j \rangle \in \boxminus_A} \frac{1}{2}(1-s_{i} s_{j}). \label{eq:Hznewapproach}
\end{equation}
Now, notice we can rewrite the expression in the summation as follows:
\begin{equation}
    1-s_{i} s_{j}=(1-s_{i})+(1-s_{j})-(1-s_{i})(1-s_{j}). \label{eq:spinfactor}
\end{equation}
Hence, expanding out the sum and multiplying the second term, we obtain
\begin{equation}
     \sum_{\langle i, j \rangle \in \boxminus_A} \frac{1}{2}(1-s_{i} s_{j}) = \sum_{\langle i, j \rangle \in \boxminus_A} \frac{1}{2} \left [(1-s_{i})+(1-s_{j}) \right ] - 2 \sum_{\langle i, j \rangle \in \boxminus_A} \frac{1}{2}(1-s_{i}) \frac{1}{2}(1-s_{j}). \label{eq:sijedgesum}
\end{equation}
We already can identify the second summation as the interaction term from before so all that remains is to further simplify the first summation. However, we can again use the degree sum formula from when we first derived the result for the toric and rotated surface code above, hence
\begin{equation}
    \sum_{\langle i, j \rangle \in \boxminus_A}  \left [(1-s_{i})+(1-s_{j}) \right ] =\sum_{i} \eta_{i}^{A} (1-s_{i}) \label{eq:nbhsumA}
\end{equation}
where $\eta_{i}$ is the neighboring number of spins adjacent to $s_{i}$. Hence, we have obtained:
\begin{equation}
    H_{Z} =\ \sum_{i} \eta_{i}^{A} \frac{1}{2}(1-s_{i})-2 \sum_{\langle i, j \rangle \in \boxminus_A} \frac{1}{2}(1-s_{i}) \frac{1}{2}(1-s_{j}). \label{eq:Hzcompleteapproach}
\end{equation}
As mentioned, the $X$ weight distribution for the double enumerator is the same:
\begin{equation}
    H_{X} = \sum_{\ell} \eta_{\ell}^{B} \frac{1}{2}(1-t_{\ell})-2 \sum_{\langle \ell , m  \rangle \in \boxminus_B} \frac{1}{2}(1-t_{\ell}) \frac{1}{2}(1-t_{m}) \label{eq:Hxcompleteapproach}.
\end{equation}
Thus, summing over interactions with qubits on corners recovers the double enumerator and provides another derivation that generalizes to the complete enumerator as we now show. 

Now, we transition to the complete enumerator problem. At first glance, the most apparent new feature of $A \cup B$ is the presence of a four-body interaction since each qubit touches four plaquettes. To account for this, let us imagine all possible spin combinations acting on a qubit touched by four plaquettes. This leads to the following constraints:
\begin{align}
    X & \leftrightarrow x^{\frac{1}{2}(1+s_{i} s_{j}) \frac{1}{2}(1-t_{\ell} t_{m})}, \\
    Y & \leftrightarrow   y^{\frac{1}{2}(1-s_{i} s_{j}) \frac{1}{2}(1-t_{\ell} t_{m})}, \\
    Z & \leftrightarrow  z^{\frac{1}{2}(1-s_{i} s_{j}) \frac{1}{2}(1+t_{\ell} t_{m})}. \label{eq:topcodecompleteconstraints}
\end{align}
Taking the product of all these, we obtain an expression with all constraints:
\begin{equation}
    x^{\frac{1}{2}(1+s_{i} s_{j}) \frac{1}{2}(1-t_{\ell} t_{m})}y^{\frac{1}{2}(1-s_{i} s_{j}) \frac{1}{2}(1-t_{\ell} t_{m})}  z^{\frac{1}{2}(1-s_{i} s_{j}) \frac{1}{2}(1+t_{\ell} t_{m})}. \label{eq:completeconstraintscomb}
\end{equation}
Thus, we can write the spin model for the complete enumerator up to $\log(xyz)^{N/4}$ with $\beta:=1$:
\begin{equation}
    H \cong - \sum_{n} [J_{1} s_i s_j +J_2 t_\ell t_m+ J_3 s_i s_j t_\ell t_m ], \label{eq:topcodeHcompl}
\end{equation}
where we sum over nodes on the lattice and each of the coupling constants is defined:
\begin{align}
    J_{1}&=\frac{1}{4}\log(x/yz), \\
    J_{2} &= \frac{1}{4}\log(z/xy), \\
    J_{3} &= \frac{1}{4} \log(y/xz). \label{eq:Jscomplete}
 \end{align}
Notably, this Hamiltonian is equivalent to the symmetric eight-vertex model \cite{Baxter:1982zz}. In part III, we return to it when we study the physics of spin mapped codes, revealing interesting connections between coding theory, quantum weight enumerators, and conformal field theory arising from spin-mapped codes.

While this provides us with the complete enumerator, by setting $x=y=z$, we recover the SL enumerator where now our couplings collapse to one
$
J_{1}=J_{2}=J_{3}=-\log(z)/4
$
with additive constant $\log(z)^{3N/4}$. To write the spin model in a form that is easier to compare with the double enumerator case, the most direct approach is to expand out the product of the $x,y,z$ factors above after setting $x=y=z$ and analyzing the power of $z$, then summing over nodes:
\begin{align}
      H &= \frac{1}{4} \sum_{n }
 \left [ (1+s_{i} s_{j})(1-t_{\ell} t_{m})+(1-s_{i} s_{j})(1-t_{\ell} t_{m}) + (1-s_{i} s_{j})(1+t_{\ell} t_{m}) \right ]. \label{eq:topcodeHslnumsum}
\end{align} 
Expanding terms inside the summation and writing the sum over edges:
\begin{align}
    H &= \frac{1}{2}  \left [ \sum_{\langle i, j \rangle \in \boxminus_A}\frac{1}{2}(1-s_{i} s_{j})+\sum_{\langle \ell, m \rangle \in\boxminus_B}\frac{1}{2}(1 - t_{\ell} t_{m})+\sum_{\langle i, j, \ell, m \rangle \in \boxtimes_{AB} }\frac{1}{2}(1- s_{i} s_{j} t_{\ell} t_{m}) \right ], \label{eq:Hslsumoveredges}
\end{align}
where $\boxtimes_{AB} $ denotes the four spin interaction site, mathematically taking the form
\begin{equation}
    \frac{1}{2}(1-s_i s_j t_{\ell} t_{m}) \in \boxtimes_{AB},
\end{equation} and shown below extending on the example from Figure \ref{qubitspins}. 
\begin{figure}[H]
    \centering
    \includegraphics[width=0.3\textwidth]{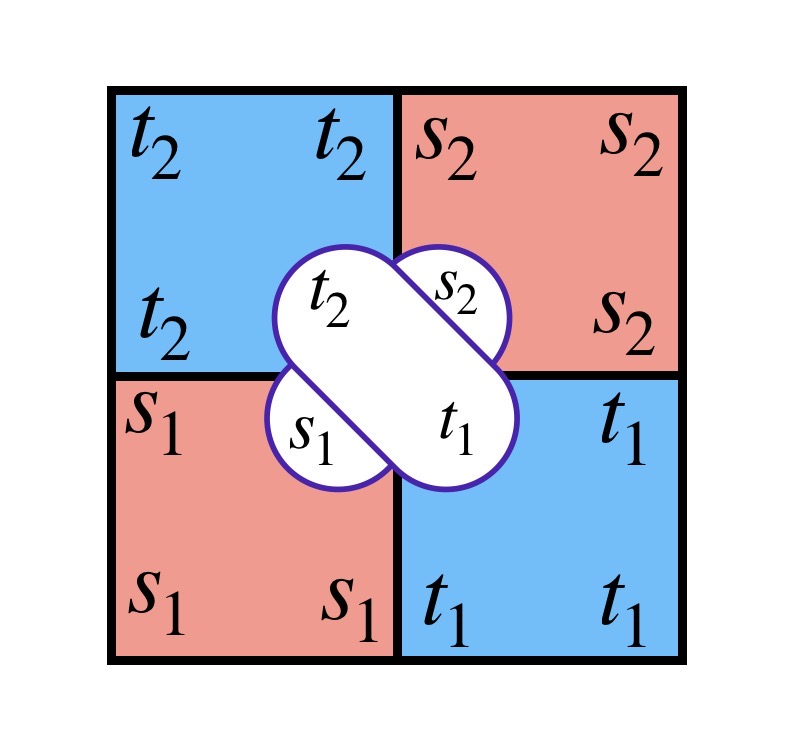}
    \caption{Four spin interaction $\boxtimes_{AB}$ occurs where both $\boxminus_A$ and $\boxminus_B$ meet.}
    \label{qubitspins2}
\end{figure}

We identify $H_{Z}$ and $H_{X}$ from the double enumerator and define $H_{I}$ as the coupling part of the Hamiltonian between both spin species, responsible for the four-body coupling given by 
\begin{equation}
    H_{I}=\sum_{{\langle i, j, \ell, m\rangle \in \boxtimes_{AB} }} \frac{1}{2} (1- s_{i} s_{j} t_{\ell} t_{m}). \label{eq:Hinttopcodes}
\end{equation}
Hence, the relationship between the SL and double enumerator spin models can be summarized:
\begin{align}
    H_{SL}  &\propto  H_{Z}+H_{X} +H_{I}, \label{eq:HslproptoHdouble}
\end{align}
recalling the form of the double enumerators, when summing over edges: 
\begin{align}
    H_{Z} &=\sum_{\langle i,j \rangle \in \boxminus_A  } \frac{1}{2}(1- s_{i} s_{j}), \\
    H_{X} &=\sum_{\langle \ell, m \rangle \in \boxminus_B}\frac{1}{2}(1- t_\ell t_{m}). \label{eq:HdoubleedgesumXZ}
\end{align}

\subsection{2d Cluster State}
\begin{figure}[h]
    \centering
    \includegraphics[width=0.95\textwidth]{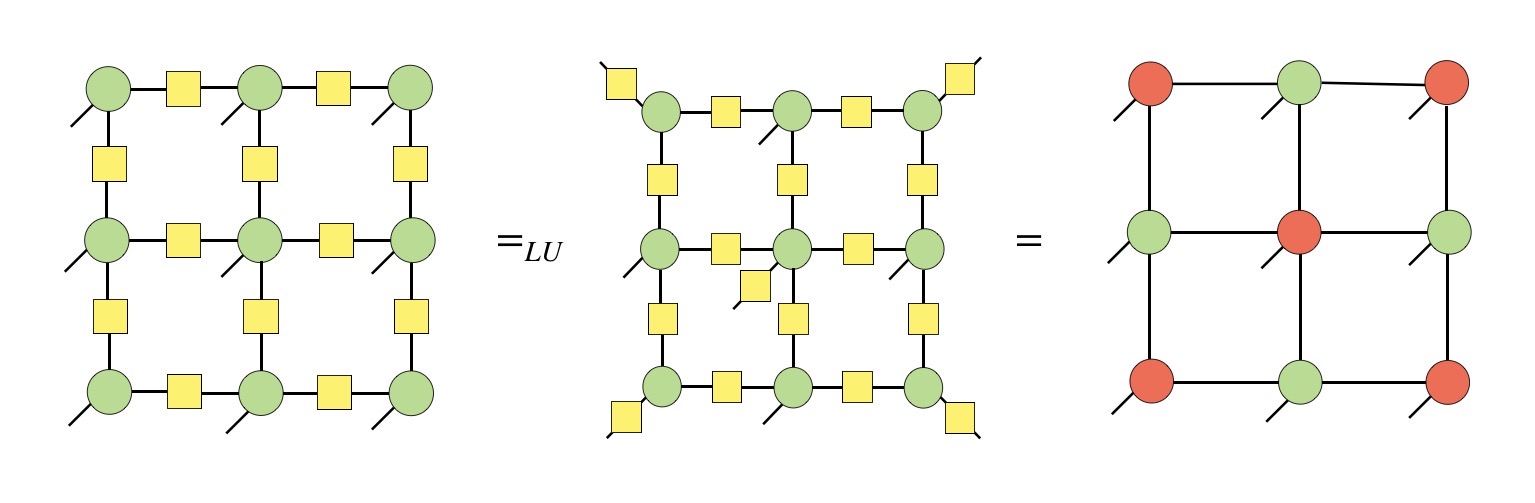}
    \caption{Since SL enumerators are invariant under LU transformations, we consider the deformed 2d cluster state allowing stabilizers to be purely $Z$-type and $X$-type.  }
    \label{deformgraph}
\end{figure}

We now derive the spin model corresponding to the 2d cluster state, an extension of the 1d problem in Section \ref{sec:1dcluster} with the important distinction now  that PEPS networks are generally not efficiently contractible. To perform the mapping, it is conceptually cleaner to begin with a local Clifford deformed version of the state where we apply a Hadamard on every other physical qubit, which is shown in Figure~\ref{deformgraph}. First, we will compute its double enumerator, which will turn out to be given by the partition function of two decoupled 4-spin Ising models with external field, where they are describing the $X$ and $Z$ weight distributions. Then we derive the spin model for the SL enumerators. Similar to the toric code enumerator partition functions, additional interactions that couple the two models will enter. Moreover, we remark that since SL enumerators are invariant under local unitary (LU) transformations $U$,
\begin{equation}
    A(w,z;U|\psi\rangle\langle\psi|U^\dagger)=A(w,z;|\psi\rangle\langle\psi|),
\end{equation} 
the Clifford deformation will not change the outcome of the SL enumerator computation. It does generally produce a different double enumerator as the Hadamards exchange $X \leftrightarrow Z$.

We first notice that a Clifford deformed version of the 2d cluster state is a CSS state where stabilizer generators can be separated into purely $X$-type and $Z$-type as shown in Figure \ref{deformgraph}. Its stabilizer group can be generated as
\begin{equation}
    \mathcal{S}=\langle \{X^s_i; i\in A\}, \{Z^s_j; j\in B\}\rangle
\end{equation}
where $A$ and $ B$ are the sublattices centered on the green and red nodes respectively:
\begin{align}
    X^s_i &= X_i\prod_{k\in N(i)} X_k, \\ 
    Z^s_j & = Z_j\prod_{k\in N(j)} Z_k. \label{eq:Zstabgen2dcluster}
\end{align}
Here, $N(i)$ denotes the set of neighbors of site $i$ in the lattice $A \cup B$. 

\begin{figure}[h]
    \centering
    \includegraphics[width=0.4\textwidth]{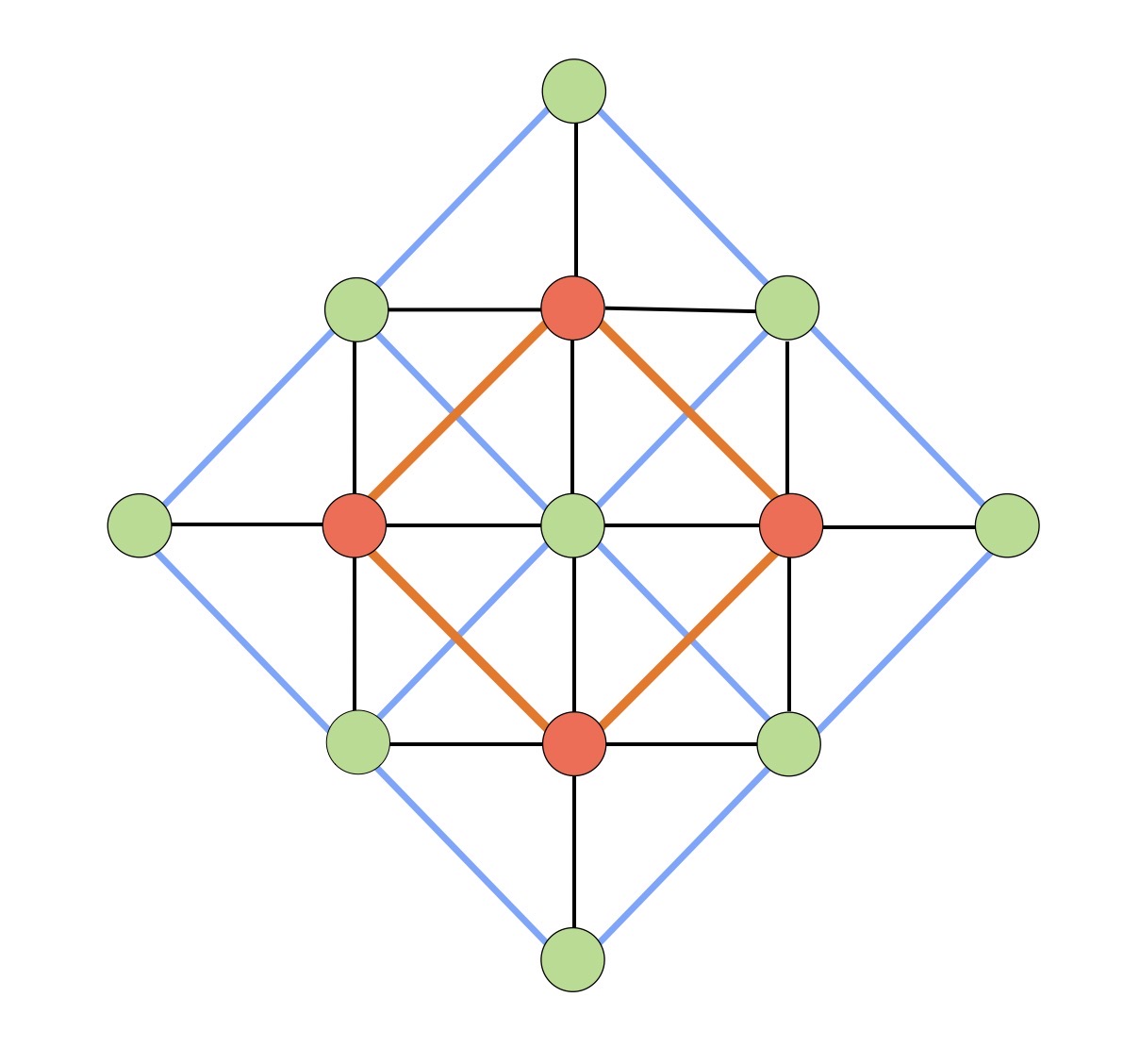}
    \caption{$X$-type (orange) and $Z$-type (blue) stabilizers shown on lattices $A$ and $B$ centered on green and red nodes, respectively. Note, the downward leg has been suppressed in the figure. }
    \label{2dclusterstabs}
\end{figure}

 In other words, the stabilizer generators in the bulk have weight five, consisting of a single $X$ (or $Z$) operator acting on the central lattice site $i$ (or $j$), together with four additional operators acting on its nearest neighbors as shown in Figure \ref{2dclusterstabs} where the downward leg of each tensor has been suppressed.
At the boundary, the number of neighbors is reduced, and so the stabilizer generators have lower weight. For a 2d cluster state defined on a lattice of size $N = |A \cup B|$, there are exactly $N$ independent stabilizer generators, with one generator associated to each lattice site. This implies that the stabilizer group is full rank, and thus all generators in this representation have been identified. 

\subsubsection{Double Enumerators}
The CSS nature of the state means that we can treat the $Z$ and $X$ weights separately, just as we did for the toric code double enumerator. This also implies that the spin model will be given by two decoupled Hamiltonians, one describing the $X$ weight, and the other, the $Z$ weight. 

Let $\tilde s_i, \tilde u_j$ correspond to spin $s_i  \in \{\pm 1 \}$ placed on each green node and spin $ u_j \in \{\pm 1\}$ on each red node. We will work with the former variables before transforming to the latter in the end. Instead of following the mapping procedure, where one first introduces the edge spins and then solves for the constraints imposed by the tensor nodes, we notice a shortcut in this model which is equivalent to the procedure if one walks it through; we leave this as an exercise for the reader. For the shortcut, we derive the model for $Z$-type, but $X$-type follows similarly. First assign two types of spins $\tilde{s}, \tilde{u}$, that are to soon be specified, to the green and red nodes respectively, and assign a local energy contribution of the following form:
\begin{equation}
    H = -\left(\sum_i \tilde s_i + \sum_j \tilde u_j \right) \label{eq:2dclusterdoubleH},
\end{equation}
where the sum runs over the spins situated on green and red nodes. We now must take into account that whether a $Z$ acts on these sites is not independent, but constrained; this constraint is precisely generated by the stabilizer generators in (\ref{eq:Zstabgen2dcluster}), which we restate below:
\begin{align*}
    Z^s_j = Z_j\prod_{k\in N(j)} Z_k.
\end{align*} This means that whenever there is a $Z$ acting on some green node in the $B$ lattice, the neighboring sites in the red nodes are also acted upon by $Z$. By observation, one can check that if we impose this constraint for all green spins, we obtain the following constraint:
\begin{equation}
    \tilde u_j = \prod_{i \in N(j)} \tilde s_i\label{eq:constraint2dclusterdouble}.
\end{equation}
This can be understood from the rightmost diagram in Figure \ref{deformgraph} where the centermost red spin is eliminated in terms of the four neighboring green spin plaquettes (e.g., orange plaquettes such as in Figure \ref{2dclusterstabs}) which overlap on the red center spin. In words, this constraint implies that the degree of freedom on a red node is excited when an odd number of its neighboring green spins are in the activated, $Z$, state.
Substituting (\ref{eq:constraint2dclusterdouble}) into (\ref{eq:2dclusterdoubleH}), we obtain 
\begin{equation}
    H = -\sum_i \tilde s_i \;-\; \sum_{j}  \prod_{i \in N(j)} \tilde s_i. \label{eq:2dclusterdoubleHconst}
\end{equation}
Note that the external field term corresponds to whether a particular stabilizer generator is used in producing the stabilizer of interest, and the plaquette term enforces the local constraints that reduce the check weight if generators have overlapping support. To express this in a form so as to directly compute the enumerator from $Z[H]$, one inserts the following projectors into (\ref{eq:2dclusterdoubleHconst}):
\begin{equation}
    \tilde s_{i} := \frac{1}{2}(1-s_i) \quad,   \prod_{i \in N(j)} \tilde s_i := \frac{1}{2}(1-\prod_{i \in N(j)}  s_i).
\end{equation}
A similar trick applies to $X$ weights captured by $H_X$ but with $s\rightarrow u$ while also taking into account the sublattice shifts, especially when treating the boundary conditions. 

To summarize, we have derived the spin model introducing the spins $\tilde s, \tilde u $ corresponding to $s_i, u_j \in \{ \pm 1\}$, before then expressing the Hamiltonian purely in terms of the latter Ising spin variables defining the former by constrained weights taking values $\{0,1\}$. While the tilde spins make the Hamiltonian structure explicit, the non-tilde spins restore the normalization factors to cleanly recover the enumerator upon evaluating the partition function. While the Hamiltonian consisting only of the plaquette terms is exactly solvable \cite{Mueller_2017}, no exact solution has been found for (\ref{eq:2dclusterdoubleHconst}) as a result of the external field terms. Despite this, one can pursue numerical approaches using sampling based methods, which we highlight next for the SL enumerator.

\subsubsection{Shor-Laflamme Enumerator}

For the SL enumerator, we need to double the spins to represent the powers of $X$ and $Z$. Let the $x$ spin on $A$ (green nodes) be $s$ and $z$ spin on $A$ be $ t$, while the $x$ spin on $B$ (red nodes) be $ u$ and $z$ spin on $B$ be $ v$. Then, we have the following constraints:

\begin{align}
     v_{i\in B} &= \prod_{j\in\Box_i\subset A}    t_j, \label{ec1}\\
      s_{i\in A} &= \prod_{j\in \Box_i \subset B }    u_j \label{ec2},
\end{align}
where $  v,  t,   s,   u \in \{\pm 1\}$ and $\Box_i$ denotes the four spins in the neighborhood of $i$. We then need to modify the energy contributions to the Hamiltonian. Since we only get energy when the stabilizer has higher weight, if a site has $x$, $z$ or $y\in \{0,1\}$ then it adds weight 1; that is, 
\begin{equation}
     w(x,z)=1-(1-x)(1-z) \in \{0,1\}.
\end{equation}
Converting weights, $x,z \in \{0,1\} $, to spins, $s \in \{\pm 1\}$, we substitute $x = (1-s_x)/2$ and  $z = (1-s_z)/2$ into $w(x,z)$ to obtain $w(s_x, s_z)$, then the Hamiltonian in terms of spins becomes
\begin{equation}
    H = \sum_{i\in A} ( 1+w(s_x,s_z))_i+\sum_{j\in B}( 1+w(s_x,s_z))_j.
\end{equation} 
On lattice $A$, we have $(  s_x,   s_z) \mapsto ( s,  t)$, while on lattice $B$ we have $(  s_x,   s_z) \mapsto (  u,  v)$, and the factor of $1$ simply counts all spins. Intuitively, this last contribution can be understood by imagining that we have only lattice $A$ which consists of the green nodes and only the center green spin, $t$, as shown in Figure \ref{2dclusterstabs}, is activated. Then, this corresponds to $w(t=-1)=1$ but to produce the stabilizer $Z^{\otimes 5}$, we must sum over the attached green nodes regardless of the nearby $t$-spin values; this term accounts for this. Substituting all constraints and simplifying, we obtain:
\begin{equation}
\begin{split}
H &= \sum_{i \in A} \left[1+\frac{1}{4}\left(3-t_i-\prod_{j \in \Box_i \subset B}u_j
-t_i\prod_{j \in \Box_i \subset B}u_j\right)\right] \\
\quad &+ \sum_{i \in B} \left[1+\frac{1}{4}\left(3-u_i-\prod_{j \in \Box_i \subset A}t_j
-u_i\prod_{j \in \Box_i \subset A}t_j\right)\right].
\end{split} \label{eq:H2dclusterising}
\end{equation}

This form of the Hamiltonian is useful computationally, however it provides little insight into the stabilizer structure. To rewrite this in a more geometrically intuitive manner, it is helpful to perform a change of variables to express the spin model in terms of the tilde variables introduced previously; the motivation here is the same. To do so, we let the $x$ spin on $A$ (green nodes) be $\tilde s$ and $z$ spin on $A$ be $\tilde t$, while the $x$ spin on $B$ (red nodes) be $\tilde u$ and $z$ spin on $B$ be $\tilde v$. The constraints (\ref{ec1}) and (\ref{ec2}) then take the same form but now expressed in terms of the new tilde variables, which are related to the old variables as follows. On lattice $A$,  
\begin{align}
    \tilde t_i &:=\frac{1}{2}(1-t_i),  \\
  \prod_{j\in \Box_i \subset B }  \tilde  u_j &:=\frac{1}{2}(1-\prod_{j \in \Box_i \subset B} u_j) ,
\end{align}
so that we can make the following substitutions: 
\begin{align}
     t_i &=1-2\tilde t_i, \\
      \prod_{j \in \Box_i \subset B} u_j &=1-2\prod_{j\in \Box_i \subset B }  \tilde  u_j.
\end{align} 
Similarly on lattice $B$, these conditions become
\begin{align}
    u_i&=1-2\tilde u_i, \\
    \prod_{j \in \Box_i \subset A} t_j &=1-2\prod_{j\in\Box_i\subset A}   \tilde t_j.
\end{align}
Hence, with these substitutions, the Hamiltonian (\ref{eq:H2dclusterising}) can be written in the clearer form:
\begin{equation}
\begin{split}
H&=\left ( N_{A}+\sum_{i \in A} \prod _{j \in \Box_{i} \subset B}  \tilde u_{j} +\sum_{i \in A}  \tilde t_{i}-\sum_{i \in A}  \tilde t_{i} \prod_{j \in \Box_{i} \subset B}  \tilde u_{j} \right ) \\
& + \left ( N_{B}+\sum_{i \in B} \prod _{j \in \Box_{i} \subset A}  \tilde t_{j} +\sum_{i \in B}  \tilde u_{i}-\sum_{i \in B} \tilde  u_{i} \prod_{j \in \Box_{i} \subset A}  \tilde t_{j} \right ),
\end{split}
\end{equation}
where $N=N_{A}+N_{B}$ is the total number of spins. This expression can be understood more clearly from Figure \ref{2dclusterstabs} where imagine we restrict focus to the center green spin $\tilde t$, then locally its neighbors are the four $\tilde u$ spins surrounding it, to which it is coupled which explains the second, third and fourth terms in the first line above. All that remains is the global constant term $N_A$ from the total number of spins on this sublattice since a spin is placed on each green node. The same argument applies from focusing instead on sublattice $B$, which produces the second line of the above spin model, hence combining the results on both lattices we obtain $H$.

\begin{figure}[H]
    \centering
    \includegraphics[width=.6\textwidth]{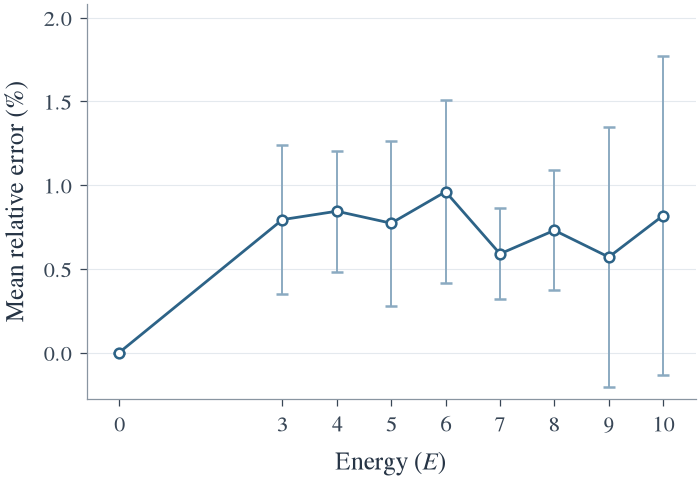}
    \caption{Through low-weight sampling, the 2d cluster state enumerator coefficients are obtained for $N=10\times 10$; the percent error per weight across all energies is shown.}
    \label{clusterstateswl}
\end{figure}

Although the 2d partition functions do not admit any known closed form solution, it is possible to obtain approximations of the low-weight distribution through standard sampling techniques in statistical mechanics. Here, we use the Wang-Landau algorithm \cite{Wang_2001} to obtain the spin partition functions of interest for the 2d cluster state SL enumerator in the low weight regime. Running the algorithm for five independent trials results in Figure \ref{clusterstateswl}, where each simulation takes $\sim$ 5 minutes to run on a laptop for each independent trial without parallelization. The details of the sampling algorithm for enumerators will be discussed in future work. 

A full tensor enumerator contraction is also used to obtain the full enumerator for $N=10\times 10$, where the low weight distribution is provided:
\begin{equation}
    A(z) = 1 + 4z^3 + 40z^4 + 148z^5 + 272z^6 + 748z^7 + 2998z^8 + 11360z^9 + 34238z^{10} + O(z^{11}),
\end{equation}
and the full enumerator data will be made available on GitHub. For practical purposes, it is sufficient to focus on the low-weight spectrum by truncating the higher degree terms in the polynomial. This allows us to access the weight distribution data at larger $N$ while maintaining moderate computational costs. At $N=20\times 20$, the truncated tensor enumerator contraction yields 
\begin{equation}
    A(z) = 1 + 4z^3 + 80z^4 + 488z^5 + 912z^6 + 1868z^7 + 9698z^8 + 56700z^9 + 229766z^{10} + O(z^{11}).
\end{equation}
Using exact tensor contractions, the compute time is $\sim$ 10 minutes on a laptop for both instances. 

\section{Logical Error Rates and Coset Enumerators}
\label{sec6}
Through a simple derivation,  \cite{cao2024quantumlegoexpansionpack} shows that the homogenized weight enumerator polynomials return the analytical expression of coset error rates. For example, $p_I=A(z=p, w=1-3p)$ is the logical identity error of a code $\Pi_{\mathcal{C}}$ under i.i.d. depolarizing error channel 
\begin{equation}
    \mathcal{N}(\rho) = (1-3p) \rho + pX\rho X+ pY\rho Y+ p Z\rho Z,
\end{equation}
acting on all physical qubits of the code $\mathcal C$. That is, it returns the probability that the random physical Pauli errors together conspire to be a stabilizer element. In other words, $A(z)$ enumerates the logical identity coset weight distributions.

More generally, we are also interested in the weight distributions $A_E(z,w)$ of other cosets $E\mathcal{S}$ where $E$ is a Pauli operator that lives in the coset. These are known as coset weight enumerators \cite{cao2024quantumlegoexpansionpack}. For example, the Shor-Laflamme type coset enumerator for the error coset $E\mathcal{S}$ is given by 
\begin{equation}
A_E(z,w) = A(z,w; E\Pi_{\mathcal{C}}).   
\end{equation}
Typically, $E$ corresponds to Pauli errors, and all Pauli operators in this coset have the same error syndrome as $E$. 

For code characterization such as logical error rate computation and decoding, it is of interest to compute the coset error probabilities. The coset error probability also follows simply from the coset enumerator where 
\begin{equation}
    p_E = A_E(z=p, w=1-3p).
\end{equation}
For small $p$, it is clear that all the large weight contributions from the enumerators are suppressed and hence only the low-weight distributions are important for a good approximation of $p_E$. This corresponds to a truncated enumerator tensor contraction or the low temperature sampling of the statistical mechanics model. Such problems are relevant for determining the logical error rates of a code, especially at very small $p$, where naive Monte Carlo methods for logical error estimation are no longer sufficient for some $p_L\lesssim 10^{-12}$. However, they do not present an obstacle for our enumerator-based techniques as the logical error rate can be computed for arbitrarily small $p$ once $A_E(z)$ is computed. 

The coset enumerators can similarly be mapped to statistical mechanics models, though  at the cost of introducing disorder into an otherwise homogeneous system on locations where the error $E$ is supported. One can arrive at the coset enumerator using the same general procedure given in Section~\ref{sec:genprocedure} where the local constraint is given by a coset tensor enumerator \cite{cao2024quantumlegoexpansionpack} instead of a normal one associated with the stabilizer group (the coset containing the identity element). In an otherwise homogeneous system like a topological code, this coset enumerator introduces a different constraint at $supp(E)$ and hence often results in different local Hamiltonian couplings. 
\subsection{Introducing Disorder and Errors}
We now demonstrate this for two examples. First, consider the GHZ state where we introduce the error $E_2=IXI$; the subscript denotes nontrivial support on said qubit. The left coset then takes the form:
\begin{equation}
    E_2\mathcal{S}=\{IXI, XIX, -iZYI, -iIYZ, -iYZX, -iXZY, ZXZ, -YIY\}.
\end{equation}
Taking the shorter approach using the MPS tensor structure, one computes the rank two tensor enumerator and expresses it in the $\{I,Z,X,Y\}$ basis in order to write in block diagonal form:
\begin{equation}
    M_{E_2}(z)=
\begin{pmatrix}
z & z & 0 & 0 \\
z & z & 0 & 0 \\
0 & 0 & 1 & z \\
0 & 0 & z & 1 
\end{pmatrix}. 
\end{equation}
Now, recall from (\ref{ghz4x4spinmodel}) the original (trivial element coset) Hamiltonian:
\begin{equation}
    H \cong -\sum_{i=1}^N[ h_{s_i} s+J_{\sigma_i} \sigma_i\sigma_{i+1}+J_{s_{i}}  s \sigma_i \sigma_{i+1}] \label{ghz4x4spinmodelindex}
\end{equation}
having written in the standard form up to additive constant $3N/4$ where $h_{s_i}=J_{\sigma_{i}}=J_{s_{i}} =1/4$ and $\beta=-\log(z)$. We have introduced indices on the effective field and coupling constants for the following reason. Introducing some localized error, $E_i$, on the $N$-qubit GHZ state:
\begin{equation}
    E_i=I^{\otimes(i-1)}XI^{\otimes(N-i)},
\end{equation}
 one performs the spin mapping for $M_{E_{i}}(z)$. Note, $E_i$ can be visualized using the left-hand side of Figure \ref{fig:ghzmps} where identity operators, $I$, act on the $N-1$ downward legs, except for the one $i$-th leg which is acted on by $X$. The result is the local defect Hamiltonian term:
 \begin{equation}
    h_{E_i} \cong -[ h_{s_i} s+J_{\sigma_i} \sigma_i\sigma_{i+1}+J_{s_{i}}  \sigma_i s_i \sigma_{i+1}], \label{ghz4x4spinmodellocalEi}
\end{equation}
again having written in the standard form up to additive constant $3/4$. However, while $J_{\sigma_{i}}=1/4$, now $h_{s_i}=J_{s_i} =-1/4$. This is in contrast to the initial $i$-th Hamiltonian term, $h_i$, where $h_{s_i}=J_{\sigma_i}=J_{s_i}=1/4$. As a result, the full Hamiltonian for the coset enumerator is
\begin{equation}
    H_{E_i} = (H-h_i)+h_{E_i}, \label{eq:Hdefect}
\end{equation}
where $E_i$ introduced a defect into the Hamiltonian, resulting in $H_{E_i}$ instead of $H$ (\ref{ghz4x4spinmodel}). 

Now, we revisit the double enumerator toric code, focusing on the $Z$ weights. We again introduce an error (defect) $E_i=Z_i$ acting on the $i$-th qubit in the lattice. As such, we will compute the local term in the Hamiltonian due to the defect, $h_{E_i}$. We will describe it through three cases. Visually, this will correspond to the left hand side of Figure \ref{qubitspins} where $(s_1,s_2)$ there are labeled $(s_i,s_j)$ here; recall this denotes whether the plaquette is activated or not, that is
\begin{equation}
    z^{h_i}=\begin{cases}
        z^{0} &; \text{ } (+1,+1), \\
        z^{4} &;  \text{ } (-1,+1), (+1,-1), \\
        z^{6} &; \text{ } (-1,-1).
    \end{cases}
\end{equation}
To review, the first case is when neither plaquette is activated and hence the weight (energy) equals zero. The second corresponds to one plaquette activated and so the weight equals four corresponding to the stabilizer, $Z^{\otimes 4}$. The third corresponds to when both plaquettes are activated where since $Z^2=1$ on the shared qubit, the weight is reduced by two, $z^{8-2}$; this results in the weight six operator: $Z^{\otimes 6}$. This is all contained in the $Z$-type double enumerator Hamiltonian, $H_Z$, as discussed previously, where here we have simply described the local interactions in more detail which are characterized by the local Hamiltonian term, $h_i$:
\begin{equation}
    h_i=\frac{7}{2}-\frac{3}{2} s_i -\frac{3}{2} s_j -\frac{1}{2} s_i s_j.
\end{equation}
We use this language here since when introducing the error $Z_i$ on the $i$-th qubit, all that changes is that we now have an additional $Z$ operator acting where the two plaquettes meet. Now, in the case of two nearest neighbor active plaquettes with the error acting on the shared corner, what was weight $z^{4+4-2}$ becomes $z^{4+4-1}$ since rather than $Z^2=I$, the $Z$ error results in $Z^{3}=Z$ understood to be acting on the shared $i$-th corner qubit. Likewise, if only one plaquette is activated, then instead of $z^4$ one obtains $z^{4-1}$ by $Z^2=I $ on the same said qubit. In the case that neither two plaquettes are activated, before this is trivially $z^0$ but now from the lone $Z$ error, the weight is $z^1$. Hence, the defect leads to a slightly different local term:
\begin{equation}
    h_{E_i}=\frac{7}{2}-\frac{3}{2} s_i -\frac{3}{2} s_j +\frac{1}{2} s_i s_j =
    \begin{cases}
        1 &; \text{ } (+1,+1), \\
        3 &;  \text{ } (-1,+1), (+1,-1), \\
        7 &; \text{ } (-1,-1),
    \end{cases}
\end{equation}
as seen by the sign flip on the two body term. The defect Hamiltonian then can be written such that one replaces the non-defect local term with the defect induced term, as shown in (\ref{eq:Hdefect}):
\begin{equation}
     H_{E_i} = (H_Z-h_i)+h_{E_i},
\end{equation}
where $H_Z$ was obtained for the toric code in (\ref{eq:toricdoubleH}).
Similar exercises can be repeated for complete enumerator polynomials as well as for other codes or errors $E$, but for the sake of brevity, we will not describe them here. 

From the above, we see that if the enumerator polynomial (trivial syndrome coset) corresponds to the partition function of a Hamiltonian with uniform coupling, the non-trivial syndrome cosets then introduce disorder by changing those couplings locally near the support of the error $E$. This is precisely what we expect from \cite{Chubb_2021} where different syndromes are mapped to statistical mechanics models of various types of disorder. Indeed, since $p_E=A_E(z=p, w=1-3p) = Z_E(\beta(p))$, we recover the fact that the partition function of the disordered spin system computes the coset error probability.

\subsection{Toric Code Exact Coset Enumerators}
In Section \ref{sec:doubleenumtc}, we found the toric code double enumerator maps to two decoupled Ising models corresponding to the $X$ and $Z$ stabilizers, leading to an exact closed form solution of the partition function \cite{beale}. Now, we extend this analysis to compute coset enumerators with nontrivial syndromes using a Pfaffian-dimer approach \cite{hurst1960new,kasteleyn1963dimer,fisher1966dimer}. We first review this technique for the 2d Ising model, before transitioning to nontrivial syndrome coset enumerators. 

\subsubsection{Pfaffian-Dimer Approach}

Recall that in a dimer covering, each vertex must touch exactly one chosen edge (dimer). Given this one-to-one pairing, the Pfaffian provides a natural way to keep track of all pairings. That is, for a $2m \times 2m$ antisymmetric matrix $A$, the Pfaffian takes the form:
\begin{equation}
    \text{Pf}(A)=\sum_{\text{pairings} } \pm \prod_{(i,j)} A_{ij}  \quad , \quad \text{Pf}(A)^2=\det{A}.
\end{equation}
This is a signed sum over all ways of pairing up the indices, with $A_{ij} \neq 0$ only when $i$ and $j$ are joined by an edge. The main obstacle is that the signs $\pm$ can cause different coverings to cancel. To control this, each edge is assigned an orientation and
\begin{equation} \label{eqAedges}
    A_{ij}=\begin{cases}
    +1 \text{ ; } i \rightarrow j, \\
    -1 \text{ ; } j \rightarrow i,
\end{cases}
\end{equation}
with $A_{ij}=0$ if there is no edge for the pair $(i,j)$. 

\begin{figure}[H]
    \centering
    \includegraphics[width=.4\textwidth]{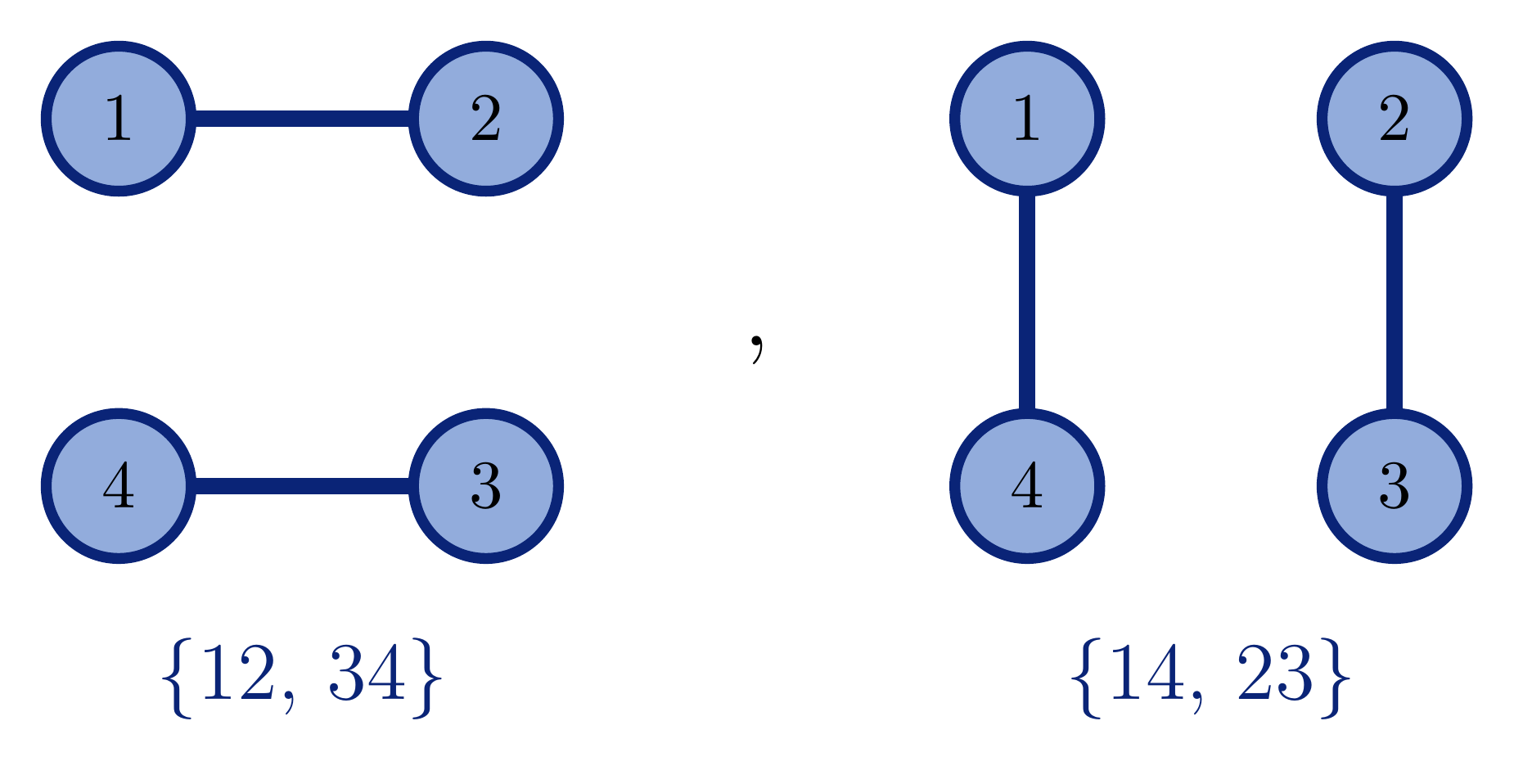}
    \caption{$2\times 2$ lattice with horizontal, $\{12,34\}$, and vertical, $\{14,23\}$, dimer coverings.}
    \label{pairings}
\end{figure}

For example, consider the $2 \times 2$ lattice shown in Figure \ref{pairings} which has two dimer coverings, horizontal $\{12,34\}$ and vertical $\{14,23\}$. Now, we must orient the edges to determine the sign. To do so, we assign $i \rightarrow j$ to correspond to $1\to 2$, $2\to 3$, $3\to 4$, $1\to 4$. This results in the $4 \times 4$ antisymmetric matrix $A$ in the $\{1,2,3,4\}$ basis with matrix elements (\ref{eqAedges}): 
\begin{equation}
    A=\begin{pmatrix}
    0 & 1 & 0 & 1 \\
    -1 & 0 & 1 & 0 \\
    0 & -1 & 0 & 1 \\
    -1 & 0 & -1 & 0
    \end{pmatrix}.
\end{equation}
Its Pfaffian correctly counts the two dimer coverings $\{12,34\}$ and $\{14,23\}$:
\begin{equation}
    \text{Pf}(A) = A_{12}A_{34} -A_{13} A_{24}+ A_{14}A_{23}  = 1-0+1=2.
\end{equation}
If we instead chose a fully clockwise orientation, changing only $1 \rightarrow 4$ to $4\rightarrow 1$, then $\text{Pf}(A)=0$ since $A_{14}=-1$. This difference  can be captured by the fact that in the correct orientation, an odd number of edges (three) point clockwise as opposed to the incorrect orientation (four).  

Although we have considered a simple example, this observation generalizes and was made rigorous by Kasteleyn when he showed that the edges of any planar graph can be oriented so that every interior face has an odd number of clockwise edges \cite{kasteleyn1961statistics,kasteleyn1963dimer}. The consequence is that with such an orientation, every dimer covering enters the Pfaffian with the same sign, so that $|\text{Pf}(A)|$ is the number of dimer coverings, or their weighted sum when the edges carry weights.

To apply this to the 2d Ising model, consider the high-temperature expansion, which writes the partition function as a sum over loops on the original lattice (dual to the low-temperature expansion, which counts loops on the dual lattice):
\begin{equation} \label{eqZhighT}
    Z = 2^{N_s} (\cosh K)^{N_b} \sum_{G \subseteq E} t^{|G|}, \qquad t = \tanh K,
\end{equation}
where $N_s$ is the number of spins, $N_b$ the number of bonds, and the sum runs over even subgraphs $G$ of the edge set $E$, i.e.\ subsets of bonds in which every vertex has even degree, so that $G$ is a collection of closed loops, with $|G|$ the number of bonds in $G$. To employ the Pfaffian method, we decorate the lattice so that loop configurations correspond one-to-one with dimer coverings.

\begin{figure}[H]
    \centering
    \includegraphics[width=.95\textwidth]{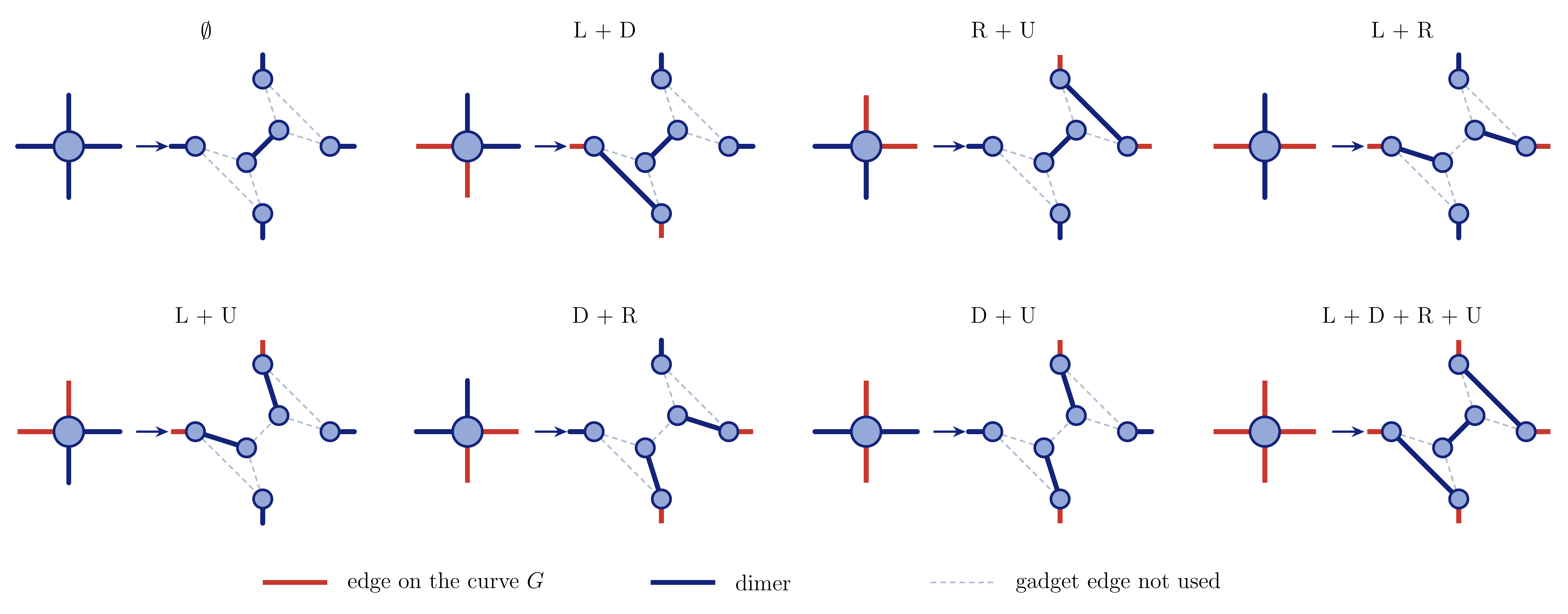}
    \caption{The eight even-degree local configurations and the unique matching of the Fisher gadget for each.}
    \label{fig:gadget}
\end{figure}

Following Fisher~\cite{fisher1966dimer}, we replace each vertex by a gadget, as shown in Figure \ref{fig:gadget}. Each vertex is first split into two nodes joined by a new edge: one node keeps the left (L) and down (D) bonds, the other the right (R) and up (U) bonds. Each of these degree-3 nodes is then
replaced by a triangle, so every vertex becomes a gadget of six nodes: a lower-left triangle $\{\ell, d, f\}$ attached to L and D, an upper-right triangle $\{r, u, f'\}$ attached to R and U, and the internal edge $ff'$ joining them. 

In this setup, a lattice bond carries a dimer exactly when it is not in $G$. When $G$ has even degree at a vertex, the gadget can be completed to a perfect matching in exactly one way, as shown for all eight local configurations in Figure \ref{fig:gadget}. Hence, loop configurations $G$ and dimer coverings $D$ of the decorated graph are in bijection. We assign the corresponding weights
\begin{equation}
    w_b = \begin{cases} 1/t, & b \text{ a lattice bond},\\ 1, & b \text{ a gadget edge}. \end{cases}
\end{equation}
A covering $D$ contains the $N_b-|G|$ lattice bonds not in $G$ and so has weight 
\begin{equation}
    \prod_{b\in D} w_b = t^{-(N_b-|G|)}.
\end{equation}
The partition function (\ref{eqZhighT}) then becomes a sum over dimer coverings $D$:
\begin{equation} \label{eq:Zdimerform}
    Z = 2^{N_s}(\cosh K)^{N_b}\, t^{N_b} \sum_D \prod_{b\in D} w_b .
\end{equation}
On a planar graph, a Kasteleyn orientation gives every term of the Pfaffian of the weighted adjacency matrix $A$ the same sign, so $\sum_D \prod_{b\in D} w_b = \vert \mathrm{Pf}\,(A)\vert $ and as a result,
\begin{equation} \label{Zisingplanarpf}
    Z = 2^{N_s}(\cosh K)^{N_b}\, t^{N_b}\, \vert \mathrm{Pf}\,(A) \vert .
\end{equation}

\begin{figure}[H]
    \centering
    \includegraphics[width=.7\textwidth]{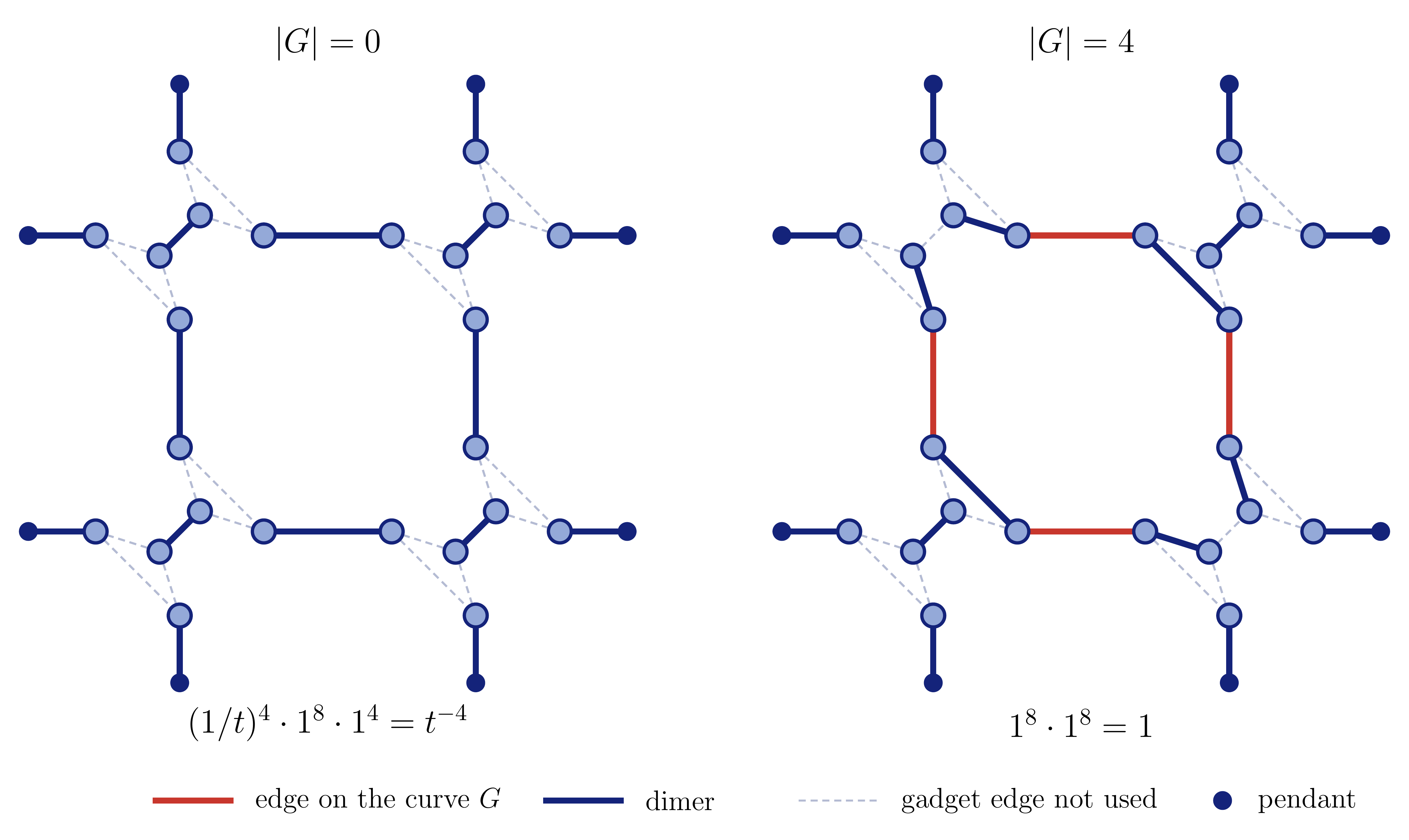}
    \caption{The two dimer coverings for the $2\times 2$ Ising high-temperature expansion.}
    \label{fig:2x2}
\end{figure}

As an example, consider the open $2\times2$ lattice ($N_s=4$, $N_b=4$). Its only even subgraphs are $G=\emptyset$ and the square loop. To make every gadget have
degree four, attach a pendant node to each dangling arm by a weight-$1$ edge; these are not Ising bonds. Figure \ref{fig:2x2} shows the two corresponding dimer coverings: with no loop, all four lattice bonds carry dimers, giving weight $(1/t)^4$; with the square loop, no lattice bond does, giving weight $1$. In this example, $A$ is a $32\times32$ antisymmetric matrix whose rows and columns are labelled by the nodes of the decorated graph: the six nodes $(\ell, d, f, r, u, f')$ of each of the four gadgets, taken in turn (bottom-left, bottom-right, top-left, top-right), followed by the $8$ pendants.  With a Kasteleyn orientation, namely $d\to\ell$, $d\to f$, $f\to\ell$, $u\to r$, $u\to f'$, $f'\to r$, $f\to f'$ , both coverings enter $\mathrm{Pf}\,(A)$ with the same sign, $\mathrm{Pf}\,(A) = \pm\left(t^{-4}+1\right)$, hence
\begin{equation}
    Z = 2^{4}(\cosh K)^{4}\, t^{4}\left(t^{-4} + 1\right)
      = 2^{4}(\cosh K)^{4}\left(1 + t^{4}\right),
\end{equation}
in agreement with the high-temperature expansion. 

\subsubsection{Arbitrary Errors}
Transitioning to coset double enumerators for the toric code on an $L\times L$ torus with $n=2L^2$ bonds, much of the previous section carries over naturally. Without loss of generality, we consider $Z$ stabilizers and suppose $e$ is any $Z$ error consistent with the observed syndrome. Since every other error with the same syndrome differs from $e$ by an operator that commutes with all $X$ checks, i.e.\ by a loop configuration $G$, the errors compatible with the syndrome and lying in logical class $(r,c)$ relative to $e$ are then $e\oplus G$ with $[G]=(r,c)$.  We therefore sort loop configurations by their homology class
$(r,c)\in H_1(T^2;\mathbb Z_2)\cong\mathbb Z_2^2$, where $r$ and $c$ are the parities
of the number of times $G$ winds around the row and column directions. Hence, the total weight is the coset enumerator
\begin{equation} \label{eq:Ztcsynpart}
    Z_{e,rc}(z) = \sum_{[G]=(r,c)} z^{|e\oplus G|}.
\end{equation}
Counting the bonds of $e$ and $G$ and subtracting the overlap twice gives
\begin{equation}
    |e\oplus G| = |e| + |G| - 2|e\cap G|.
\end{equation} From this, it is clear that a bond of $G$ that is not on the error adds one to the count while a bond of $G$ that lies on the error removes the error bond instead, subtracting one. That is,
\begin{equation}
    z^{|e\oplus G|} = z^{|e|}\prod_{q\in G} t_q ,
    \qquad
    t_q = \begin{cases} z, & q\notin e,\\ 1/z, & q\in e. \end{cases}
\end{equation}
Substituting this into the coset enumerator (\ref{eq:Ztcsynpart}), we obtain 
\begin{equation}
    Z_{e,rc}(z) = z^{|e|}\sum_{[G]=(r,c)}\,\prod_{q\in G} t_q .
    \label{eq:errorweights}
\end{equation}
Since we have a separate weight $t_q$ on
every bond, the sum over $G$ can be rewritten as a sum over dimer coverings exactly as before. Each bond now carries the dimer weight $w_q = 1/t_q$, and a covering places a dimer on precisely the bonds not in $G$, so that
\begin{equation}
    \prod_{q\in G} t_q = \Bigl(\prod_{q} t_q\Bigr)\prod_{q\notin G} w_q .
\end{equation}
The prefactor follows from the definition of $t_q$ meaning the $|e|$ error bonds
contribute $(1/z)^{|e|}$ and the remaining $n-|e|$ bonds contribute $z^{\,n-|e|}$,
so $\prod_q t_q = z^{\,n-2|e|}$. Hence in all, 
\begin{equation}
    Z_{e,rc}(z) 
    = z^{\,n-|e|}\sum_{[G]=(r,c)}\,\prod_{q\notin G} w_q ,
    \qquad
    w_q = \begin{cases} z, & q\in e,\\ 1/z, & q\notin e. \end{cases}
    \label{eq:cosetdimer}
\end{equation}
Comparing with before, the sum on the right is the weighted sum over dimer coverings in class $(r,c)$; the error only changes the dimer weight on its own bonds, from $1/z$ to $z$. 

Now, we must account for periodic boundary conditions. To do so, let $A_{ab}$ with $a,b\in\{0,1\}$ be the Kasteleyn matrices with periodic ($0$) or antiperiodic ($1$) boundary conditions along the two directions. Each dimer covering $D$ enters $\mathrm{Pf}\,(A_{ab})$ with a sign that depends only on the homology class of its loop configuration $G$. Writing $W_{rc}=\sum_{[G]=(r,c)}\prod_{q\notin G} w_q$ for the sum in (\ref{eq:cosetdimer}), Kasteleyn's identities
\cite{kasteleyn1961statistics,Bleher_2018} read $\mathrm{Pf}(A_{ab})=\sum_{r,c}(-1)^{rc+(1-a)r+(1-b)c}\,W_{rc}$. Inverting them gives
\begin{equation}
    Z_{e,rc}(z) = \tfrac14\, z^{\,n-|e|}\sum_{a,b}(-1)^{\,rc+(1-a)r+(1-b)c}\;
    \mathrm{Pf}(A_{ab}).\label{eq:cosetpf}
\end{equation}
In practice though, we need explicit matrices whose Pfaffians satisfy the conventions of Kasteleyn's identities; namely, $(a,b)$ labels the boundary conditions and $G=\emptyset$ enters with sign $+1$. On the torus, the latter cannot be imposed by an absolute value since $\mathrm{Pf}(A_{ab})$ is a signed sum over classes. We let $K_{ab}$ be the Kasteleyn matrix of Fisher's graph on the $L\times L$ torus, with entries $\pm w_q$ on lattice bonds and $\pm1$ on gadget edges, again oriented as $d\to\ell$, $d\to f$, $f\to\ell$, $u\to r$, $u\to f'$, $f'\to r$, $f\to f'$ within each gadget and $r\to\ell$, $u\to d$ along the bonds. Moreover, the $L$ bonds crossing the seam in each direction are multiplied by $(-1)^{a}$ and $(-1)^{b}$, respectively, with $r$ ($c$) counting crossings of the seam that carries $(-1)^a$ ($(-1)^b$). For even $L$, these satisfy both conventions directly, $\mathrm{Pf}(A_{ab})=\mathrm{Pf}(K_{ab})$, so that (\ref{eq:cosetpf}) becomes
\begin{equation}
    Z_{e,rc}(z) = \tfrac14\, z^{\,2L^2-|e|}\sum_{a,b}(-1)^{\,rc+(1-a)r+(1-b)c}\,
    \mathrm{Pf}\bigl(K_{ab}(\{w_q\})\bigr),
    \label{eq:cosetfinal}
\end{equation}
where $n=2L^2$ bonds on the torus. Note, the odd $L$ case requires a different sign assignment, which we do not pursue here. To summarize, given an error $e$ consistent with the syndrome, one sets $w_q=z$ on $e$ and $1/z$ elsewhere and computes four Pfaffians of $6L^2\times 6L^2$ matrices, each in $O(n^3)$ operations, yielding all four coset enumerators. We have verified (\ref{eq:cosetfinal}) against direct enumeration for $L=2$ and $L=4$ for several errors $e$ of different weight, verifying the coset enumerators $Z_{e,rc}(z)$ obtained from the four Pfaffians agree in all four classes $(r,c)$ with those found by summing $z^{|e\oplus G|}$ over every cycle $G$ of the torus.

\section{Discussion}
\label{sec7}
In this work, we have established a bridge between quantum weight enumerator polynomials and the partition functions of classical statistical mechanics through the lens of tensor networks. Within this framework, the problem of computing weight enumerators is recast as evaluating partition functions, allowing us to leverage the extensive toolkit of statistical mechanics. This perspective not only offers new computational methods, but also provides a diagnostic for analytic tractability. Particularly, the statistical mechanics mapping clarifies when evaluation of weight enumerators admits closed form solutions or whether it can be computed efficiently using alternative means, as demonstrated in the case of double enumerators for the toric code and rotated surface code, respectively. Furthermore, we demonstrated that by mapping a quantum code to a classical spin model, one can approximate quantum weight enumerators with high accuracy using sampling techniques. 

This connection further sharpens the standard statistical mechanics mapping in quantum error correction, where each coset enumerator corresponds to the regime with one quenched disorder realization by fixing a set of couplings based on the syndrome of the coset. This simplification reveals a rich physical interpretation of quantum codes. For example, the enumerator polynomials corresponding to the disorder-free configurations generally satisfy the MacWilliams identity: a duality relation that relates two potentially distinct enumerators. Through our connection, it points towards a rich network of dualities among classical statistical mechanics models which we will explain in depth in part II of this series. Then in part III, the final part of the series, we address the role of the MacWilliams identity when studying critical behavior in several of the derived code based statistical mechanics systems. This will serve to bridge the two dimensional statistical mechanics of quantum weight enumerator polynomials with conformal field theories and topological phases of matter, hence completing the series.

We have also left open some problems which we are unable to solve in our current work. In particular, conventional statistical mechanics focuses on the thermodynamic limit as opposed to a finite $N$ partition function, which is often more relevant for quantum enumerators. Although decoders can still benefit from these solutions, the ones with non-uniform coupling strengths are often lacking in the literature. For example, the eight-vertex model  still lacks a closed form solution for finite-size low temperature expansion unlike the Ising model. The same appears to be true for systems with non-uniform coupling that correspond to coset enumerators of non-trivial syndromes. In the same vein, we were unable to locate a solution for the coupled plaquette model from the 2d cluster state. Although the free plaquette model is exactly solvable, its more complicated cousin is needed even for the double enumerator where no solution is known to the best of our knowledge. 

Finally, the bridge between enumerators and statistical mechanics is not bidirectional. Given any partition function, it is much harder to identify a code that can produce such an enumerator using our method. It is also unclear whether such inverse mappings are possible in general. We leave these problems to future work.

\section*{Acknowledgments}
We thank Steve Flammia for helpful comments and discussions. C.C. acknowledges Claude AI use on code conversion and optimization, especially on the implementation of parallelization and GPU accelerated tensor enumerator contractions. P.W. acknowledges Claude AI for assisting with numerics for the 2d cluster state low weight sampling and the arbitrary error coset enumerator analysis. C.C. and P.W. acknowledge support by the National Science Foundation award number 2542568, DOE Genesis Mission Award Number DE-SC0026692, and the Dean's Discovery Fund at Virginia Tech. P.W. acknowledges the travel fund made available by Commonwealth Cyber Initiative Southwest Virginia.  

\appendix 
\section{Open Boundary Conditions}
\label{sec:openbcs}
Throughout the examples in the main text, we largely considered periodic boundary conditions; here, we revisit the GHZ and 1d cluster state examples with open boundary conditions. Performing the mapping follows the same procedure except now, vector enumerators are placed on the boundaries just as we saw in the $[[5,1,2]]$ string example from Section \ref{sec512}. While this is a straightforward extension, care must be taken to account for non-monomial vector components. 

Recall the SL tensor enumerator in the $\{I,Z,X,Y\}$ basis for the GHZ state from (\ref{eq:GHZtensordecomp}):
\begin{equation*}
M(z)=\begin{pmatrix}
1 & z \\
z & 1 
\end{pmatrix}
\oplus
\begin{pmatrix}
z & z \\
z & z
\end{pmatrix} = M_1\oplus M_2.
\end{equation*}
We now consider non-periodic boundary conditions; that is, on the left and right endpoints we will need vector enumerators $v_{s_{1}}$ and $v_{s_{n}}$, respectively, while all middle terms will remain matrices.  The approach here is the same except now, we have binomial terms. To deal with this, we simply introduce an additional spin species. Proceeding for $Z_{1}$ and $Z_{2}$, corresponding to $M_1$ and $M_2$ respectively, we compute the vector enumerators on the two ends of the tensor network, in the designated basis, which are the vector components we computed in (\ref{eq:GHZrank1tensor}):
\begin{align}
v^{(1)}_{s_{1}} &=
\begin{pmatrix}
1+z^2 \\
2z
\end{pmatrix}
=v^{(1)}_{s_{n}}\text{ and }
v^{(2)}_{s_{1}} =
\begin{pmatrix}
2z^2 \\
2z^2
\end{pmatrix}
=v^{(2)}_{s_{n}}. \label{eq:ghzopenbc}
\end{align}
We now introduce an additional spin species, $\sigma=\{ \pm 1\}$, to account for the binomial vector components. Using the convention where the vector components are $v_{s_i}(s_i=1,s_i=-1)$ and 
\begin{equation}
  v_{s_i}=\sum_{\{\sigma \}}z^{f(s_i, \sigma_i)} , \label{eq:ghzvec1}  
\end{equation}
then the function $f(s_{i}, \sigma_{i})$ for $Z_{1}$ takes the following form:
\begin{equation}
    f(s_{i}, \sigma_{i})=1-\frac{1}{2}\sigma_{i} (1+s_{i}). \label{ghzvecenummappingfnc}
\end{equation}
One can verify this recovers $v^{(1)}_{s_i}$ with components $(s_{i}=1, s_{i}=-1)$.   Including this contribution on the left and right endpoints results in the boundary Hamiltonian:
\begin{equation}
H_{\partial}^{(1)}=f(s_{1},\sigma_{1})+f(s_{n}, \sigma_{n}) \label{eqn:Hboundaryghz}.
\end{equation}
Summing bulk and boundary spins, the total Hamiltonian is  
\begin{equation}
    H^{(1)}=H_{B}^{(1)}+H_{\partial}^{(1)}. \label{eqn: H1ghz}
\end{equation}

For $Z_{2}$, the approach is similar in that we introduce another spin but the mapping is trivial by $v^{(2)} (s=\pm 1)=2z^2$ since the mapping is independent of $s_{i}$ and  $\sigma_{i}$ by the vector components and binomial sum being identical. Hence, the boundary Hamiltonian is $2+2$ so in all,
\begin{equation}
    H^{(2)}=(N-1)+4=N+3 \label{eqn: H2ghz}.
\end{equation}
Note in all mappings here, we once again have $\beta=-\log(z)$. 

Now that we have the Hamiltonians, all that is left is to evaluate the partition function; we will accomplish this by again using the transfer matrix method, but this time of course with fixed boundary conditions:
\begin{align}
    Z_{1} & = \sum_{\{ s_{i} \}} \left [ \sum_{\{ \sigma_{1} \}} e^{-\beta f(s_{1}, \sigma_{1}) } \right ] 
    \left [ \prod_{i=1}^{n-1} \ e^{-\frac{\beta}{2}(1-s_{i} s_{i+1})} \right]
    \left [ \sum_{\{ \sigma_{n} \}} e^{-\beta f(s_{n}, \sigma_{n}) } \right ] = v^{1}_{s_1} T^{N-1}_{s_{1}, s_{n}} v^{1}_{s_n}. \label{eq:Z1ghznpbc}
\end{align}
To further evaluate, we decompose our boundary sums in terms of the orthonormal basis derived from the eigenvalues of the transfer matrix, which takes the form:
\begin{align}
    T &= \begin{pmatrix}
1 & e^{-\beta} \\
e^{-\beta} & 1
\end{pmatrix}
=\begin{pmatrix}
1 & z \\
z & 1
\end{pmatrix}. \label{eq:ghztranfermatrix}
\end{align}
Computing the eigenvectors and eigenvalues, we obtain
\begin{align}
    \lambda_+ &= 1 + z \text{ , } \ket{\lambda_+} = \frac{1}{\sqrt{2}}\begin{pmatrix}1 \\ 1\end{pmatrix}, \\
    \lambda_- &= 1 - z \text{ , } \ket{\lambda_-} = \frac{1}{\sqrt{2}}\begin{pmatrix}1 \\ -1\end{pmatrix}.\label{eq:pnegeigenvalghznpbc} 
\end{align}
Hence, writing $v^{(1)}_{s_1}=v^{(1)}_{s_n}=c_{+} \ket{\lambda_{+}}+c_{-} \ket{\lambda_{-}}$ where we insert the vector enumerator and eigenvectors and solve for the coefficients, we obtain the following:
\begin{equation}
    c_{+}=\frac{1}{\sqrt{2}}(1+z)^2, c_{-}=\frac{1}{\sqrt{2}}(1-z)^2. \label{eq:cpluscminus}
\end{equation}
Then, evaluating the partition function simply becomes 
\begin{align}
    Z_{1} &= v^{1}_{s_1} T^{N-1}_{s_{1}, s_{n}} v^{1}_{s_n} = c_{-}^2\lambda_{-}^{N-1}+c_{+}^2\lambda_{+}^{N-1} = \frac{1}{2} \left [ (1-z)^{N+3}+(1+z)^{N+3} \right] \label{eq:Z1GHZNPBC}.
\end{align}
Similarly, we evaluate $Z_{2}$ which again is simpler due to the Hamiltonian being a constant:
\begin{align}
    Z_{2} &=  \sum_{\{s_{i},\sigma_{i} \}} e^{-\beta (N+3)} = (4 \cdot 2^{n-2} \cdot 4)z^{N+3} = 2^{N+2} z^{N+3}.
\end{align}
Bringing both results together, we obtain
\begin{equation}
    Z_{NPBC}^{SL}=\frac{1}{2} \left [ (1-z)^{N+3}+(1+z)^{N+3} \right]+2^{N+2} z^{N+3} \label{eq:Z2GHZNPBC}.
\end{equation}
This matches the periodic boundary condition result except now, the vector enumerators provide additional physical qubits: $2+(N-1)+2=N+3$, as opposed to $N$ from the periodic case. 

In the main text, we also computed the complete enumerator (\ref{eq:Zpbcghzcomplete}) with periodic boundary conditions. Repeating a similar exercise here with open boundaries for the complete enumerator, one can again use the transfer matrix to obtain the following result:
\begin{align}
    Z_{NPBC}^C &=\frac{1}{2} \left [ (1-z)^{N+3}+(1+z)^{N+3} +(x+y)^{N+3}+(x-y)^{N+3}\right] \label{eq:Znpbcghzcomplete}.
\end{align}

We now summarize all four cases we have considered starting with the complete enumerators:
\begin{align*}
    Z_{PBC}^C& =\frac{1}{2} \left [ (1+z)^N+(1-z)^N+(x+y)^N+(x-y)^N \right], \\ 
    Z_{NPBC}^C& =\frac{1}{2} \left [ (1-z)^{N+3}+(1+z)^{N+3} +(x+y)^{N+3}+(x-y)^{N+3}\right].
\end{align*}
By setting $x=y=z$, we recover the SL enumerator polynomials:
\begin{align*}
    Z_{PBC}^{SL}& =\frac{1}{2} \left [ (1+z)^N+(1-z)^N\right] +2^{N-1}z^{N}, \\
    Z_{NPBC}^{SL}& =\frac{1}{2} \left [ (1-z)^{N+3}+(1+z)^{N+3} \right]+2^{N+2} z^{N+3},
\end{align*}
demonstrating the expected agreement between both approaches. 

\begin{figure}[H]
    \centering
    \includegraphics[width=0.6 \textwidth]{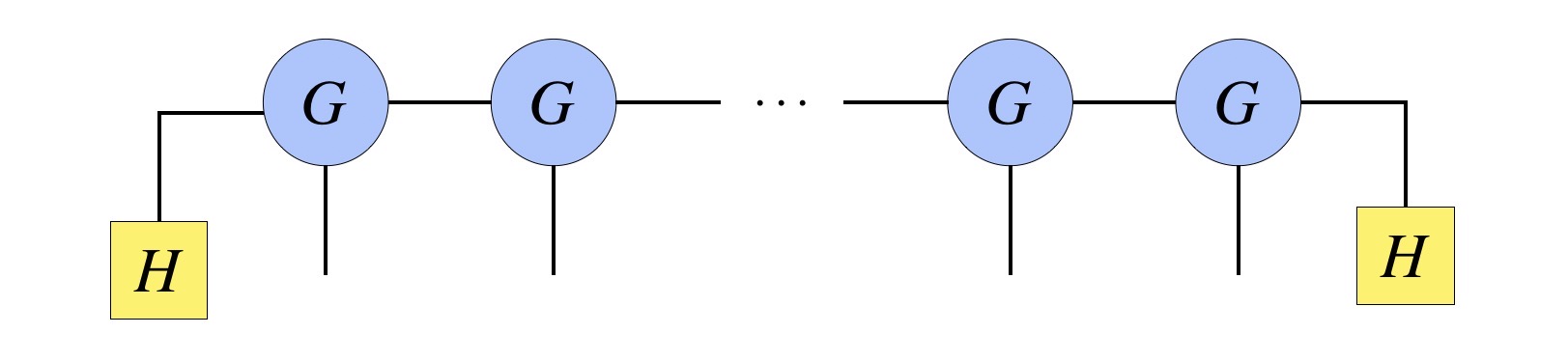}
    \caption{1d cluster state with non-periodic boundary conditions.}
    \label{fig:1dclusternpbc}
\end{figure}

For 1d cluster states, extending to the non-periodic boundary condition case is straightforward but requires a bit more care and is shown in Figure \ref{fig:1dclusternpbc}. Specifically, the vector enumerators at the endpoints of the contraction are Hadamard tensors where $v_{G}=(1,z,y,x)$ which is in the $\{I,X,Y,Z \}$ basis. Also, like before, when we switch to the spin model using the transfer matrix, this amounts to a change of basis: $ G \mapsto T$ and $v_{G} \mapsto v_{T}$ taking us to the $\{I,Z,X,Y \}$ basis and as a result, $v_{T}=P v_{G}=(1,x,z,y)$. Performing the mapping, we index our four-component vector $v_{T}$ by spins $\{s,\sigma \}$  so $v_{T}=v(s,\sigma) $ where $v(1,1)=1, v(1,-1)=x, v(-1,1)=z,$ and $ v(-1,-1)=y$ which results in the $H_{\partial}$ mapping:
\begin{equation}
    v(s,\sigma)=x^{\frac{1}{4}(1+s)(1-\sigma)}y^{\frac{1}{4}(1-s)(1-\sigma)}z^{\frac{1}{4}(1-s)(1+\sigma)}.
\end{equation}
From here, one can read off $H_{\partial}$ and compute $Z_{NPBC}$ similar to the analysis for the GHZ state. 

\newpage

\bibliographystyle{unsrt}  % or apsrev4-2
\bibliography{references2}   % do NOT add .bib

\end{document}